\documentclass[a4paper,11pt]{article}
\pdfoutput=1 
\usepackage{subcaption}
\usepackage{jcappub} 
\usepackage{aas_macros}
\setcitestyle{authoryear,round}

\usepackage[T1]{fontenc} 

\usepackage{placeins}
\usepackage{float}
\usepackage{multirow}
\usepackage{pdflscape}

\usepackage[colorlinks=true,
            citecolor=blue,
            linkcolor=blue,
            urlcolor=blue]{hyperref}

\title{\boldmath Following the Tracks: A Priority Sample of Via Machinae Stellar Stream Candidates}

\author[1]{Rafael W. Porto,}
\author[1]{David Shih,}
\author[1]{Matthew R. Buckley,}
\author[2]{and Anna Hallin}
\affiliation[1]{NHETC, Department of Physics and Astronomy, Rutgers University,\\Piscataway, NJ 08854, USA}
\affiliation[2]{Institute for Experimental Physics, University of Hamburg, Luruper Chaussee 149, 22761 Hamburg, Germany}

\emailAdd{rafael.porto@rutgers.edu}
\emailAdd{shih@physics.rutgers.edu}

\abstract{We build upon the results of the \textsc{Via Machinae} stream-finding algorithm, which uses the \textsc{ANODE} neural density estimator method for resonant anomaly detection to search for stellar streams in \textit{Gaia} data, by employing new tests to identify the stream candidates most likely to represent real stellar streams. For each candidate, we measure the consistency of its significance score across multiple retrainings of \textsc{ANODE} and use a novel orbit-fitting algorithm to test whether it aligns with an orbit integrated in a model of the Milky Way gravitational potential. We present a longlist of candidates that satisfy our robustness requirements, and identify a primary shortlist whose orbit-fitting results make them especially promising targets for follow-up observations.}

\begin{document}
\maketitle
\clearpage
\flushbottom

\section{Introduction}
\label{sec:intro}

Stellar streams, originating from the tidal disruption of globular clusters and dwarf galaxies, are unique and potentially powerful probes of the merger history of the Milky Way \citep{Johnston1998,HelmiWhite1999,Belokurov2006,Shipp2018,Belokurov2018} and the Galactic gravitational potential \citep{Johnston1999,Ibata2001,Koposov2010,SandersBinney2013,Bonaca2014,Kupper2015,Bovy2016,Malhan2019,Ibata2024}.
As the stars remain coherent and clustered in phase space over many orbital periods, the
coldest and thinnest streams are also particularly interesting as astrophysical probes of dark matter substructure:
encounters with subhalos can produce gaps and spurs in a stream, even when the subhalo is too small to host stars; and measurements of these perturbations across a population of streams can constrain the subhalo mass function on scales inaccessible to other probes \citep{Carlberg2012,2016MNRAS.457.3817S,Erkal2017,Bonaca2019,BanikBovy2019,2020ApJ...892L..37B,DelosSchmidt2022}. At present, the limited number of known streams is a major obstacle to all of these measurements \citep[see][for recent reviews]{Mateu2023,BonacaPriceWhelan2024}.

Before the launch of the \textit{Gaia} space telescope \citep{Gaia2016}, most streams were discovered as stellar overdensities in deep photometric surveys, typically using matched filters in color--magnitude space \citep{Rockosi2002,GrillmairDionatos2006,Bernard2014,Shipp2018}. The proper motions provided by \textit{Gaia} \citep{Gaia2018,Gaia2023} changed the search substantially: streams that are difficult to distinguish from the field in star counts alone can be identified through their kinematics. This also made automated searches over the full sky possible. One of the most productive of these has been \textsc{Streamfinder} \citep{MalhanIbata2018}, which searches for an excess of stars along orbits in an assumed Galactic potential, subject to consistency with a given isochrone. Applications to DR2, EDR3, and DR3 \citep{Malhan2018a,Ibata2019,Ibata2021,Malhan2021} culminated in the DR3 atlas \citep{Ibata2024}, which contains 87 thin streams, including dozens of new streams that were discovered by the various iterations of \textsc{Streamfinder}. Other searches have looked for clustering in integrals of motion and related phase-space coordinates \citep[e.g.][]{Yuan2018,MeingastAlves2019,Borsato2020}, also finding new structures. A different approach was taken by \textsc{StarStream} \citep{Chen2025}, which fits a mixture model to stars around known globular clusters, using a particle-spray model to describe the stream component. Its application to DR3 roughly doubles the number of globular clusters with detected streams \citep{Chen2026}. Many of the streams identified by \textsc{StarStream} are short or broad, or do not follow their progenitors' orbits, which may explain why they were missed by searches favoring long, thin, orbit-aligned structures.

The methods described above generally use some prior physical information about the stream, either an assumed orbit and Galactic potential or an identified progenitor, as well as an isochrone. \textsc{Via Machinae} \citep[hereafter VM]{Shih2022} takes a more model-agnostic approach by treating stream finding as a \textit {resonant anomaly detection} problem. This idea comes from model-agnostic searches for new physics at the Large Hadron Collider (LHC) \citep{Kasieczka2021,Aarrestad2022,Karagiorgi2022,Belis2024}. VM exploits the relatively narrow proper-motion distribution of a cold stream by defining a {\it signal region} in one proper-motion coordinate and using the adjacent sidebands to estimate the background distribution of the remaining features: sky position, the other proper motion, color and magnitude. The background density in the signal region is obtained by interpolating between the sidebands, and stars with a large ratio of observed to predicted density are identified as anomalous. \textsc{Via Machinae~1.0} used the \textsc{ANODE} density estimator \citep{NachmanShih2020} and recovered GD-1 \citep{GrillmairDionatos2006} without any prior information about the stream. In version 2.0 \citep[hereafter VM2]{Shih2024}, a Hough-transform line finder was added and detections from overlapping sky patches were combined, yielding more than 100 stream candidates in DR2. \textsc{Via Machinae~3.0} \citep[hereafter VM3]{Hallin2025} added \textsc{CATHODE} \citep{Hallin2022}, another weakly supervised density-estimation method that performs better than ANODE on LHC benchmarks. We refer to its re-optimized \textsc{ANODE} catalog as VM3-A and its \textsc{CATHODE} catalog as VM3-C. This addition increased the number of high-confidence candidates by about 10\%. Combining the \textsc{CATHODE} and re-optimized \textsc{ANODE} searches gave 93 new candidates, 17 of which were found by both methods. Other weakly supervised approaches to stream finding include \textsc{GaiaCWola} \citep{Pettee2023} and \textsc{SkyCURTAINs} \citep{Sengupta2024}. Both were demonstrated on GD-1, with \textsc{SkyCURTAINS} reporting higher purity than earlier ML-based methods at comparable efficiency.

While \textsc{Via Machinae} has discovered a sizable number of stream candidates, they require further confirmation by astronomical follow-up measurements to determine which are most likely to represent real stellar structures. Radial-velocity measurements that agree with our orbit predictions, or metallicities that point to a common origin of the stream candidate stars, would constitute convincing evidence that these structures are real. In this work, we perform computational studies of the \textsc{Via Machinae} candidates to identify a priority sample for observational follow-up. This study began with the candidate catalog produced by the ANODE-based VM2 all-sky search. After the release of VM3, we updated the analysis to use VM3-A, the direct ANODE-based successor to the VM2 search. Extending the same analysis to VM3-C would substantially expand the computational resources required for the study and is therefore left for future work, although we use recovery by VM3-C as additional supporting evidence where the two catalogs overlap. Here we analyze the 87 VM3-A candidates that satisfy its adopted stream-level significance requirement.

To identify those VM3-A candidates most suitable for observational follow-up, we apply two additional tests.
First, we retrain the \textsc{ANODE} density estimators nine times in the search regions contributing to the original candidates and measure how consistently the candidates' constituent structures are recovered. We expect real streams to be recovered more consistently across reruns than false positives produced by stochastic variation in the density-estimation procedure. In Section~\ref{sec:reruns}, we define a consistency score to quantify this robustness. 
Overall, 44 stream candidates that score sufficiently high on the consistency score are selected for a ``longlist'' of stellar substructures that are likely to be truly anomalous in phase space and photometry.

The second test we perform is to fit each robustness-selected candidate with an orbit integrated in a model of the Milky Way potential. We evaluate each fit both qualitatively and quantitatively using the procedure described in Section~\ref{sec:orbitfitting}. This provides a test independent of the original detection procedure because the \textsc{Via Machinae} pipeline has no knowledge of the Galactic gravitational potential. We use the robustness and orbit-fitting results together to define a priority sample (``shortlist'') of 13 new stream candidates for observational follow-up.

It is important to emphasize that we view a stream candidate following a physically plausible orbit fit as sufficient for inclusion in the priority sample, but not as a necessary condition for a candidate to represent a real structure.
Stellar streams do not necessarily trace single orbits exactly, and an unsuccessful fit may also result from contaminated line-star membership or limitations of the adopted Milky Way potential. 



The outline of our paper is as follows. Section~\ref{sec:background} reviews the data and the \textsc{Via Machinae} pipeline. Section~\ref{sec:reruns} introduces the robustness analysis, Section~\ref{sec:orbitfitting} describe the orbit-fitting method and validation, and Section~\ref{sec:results} presents the resulting stream candidates.


\section{Background on \textsc{Via Machinae}}
\label{sec:background}

\subsection{Datasets}
\subsubsection{\textit{Gaia} data}

The \textit{Gaia} space telescope was launched by the European Space Agency (ESA) in December 2013 \citep{Gaia2016} and operated in an orbit around the Sun--Earth L2 Lagrange point until science observations ceased in January 2025. \textit{Gaia} measured, among other quantities, the angular positions, parallaxes, and proper motions of stars brighter than magnitude $\sim20$, producing the most comprehensive kinematic catalog of Milky Way stars to date.

As the purpose of this study is to follow up on the stream candidates reported in the VM3-A catalog and to build further evidence of their nature as real dynamical structures, the data used here are from \textit{Gaia} Data Release 2 (DR2; \citealt{Gaia2018}) as in that work. \textit{Gaia} DR2 contains positions and $G$-band photometry for approximately 1.7 billion sources, including parallaxes and proper motions for approximately 1.3 billion sources \citep{Gaia2018}. The DR2 astrometric and photometric processing are described by \citet{Lindegren2018} and \citet{Evans2018}, respectively.

\begin{figure}[ht!]
\centering
\includegraphics[width=0.9\textwidth]{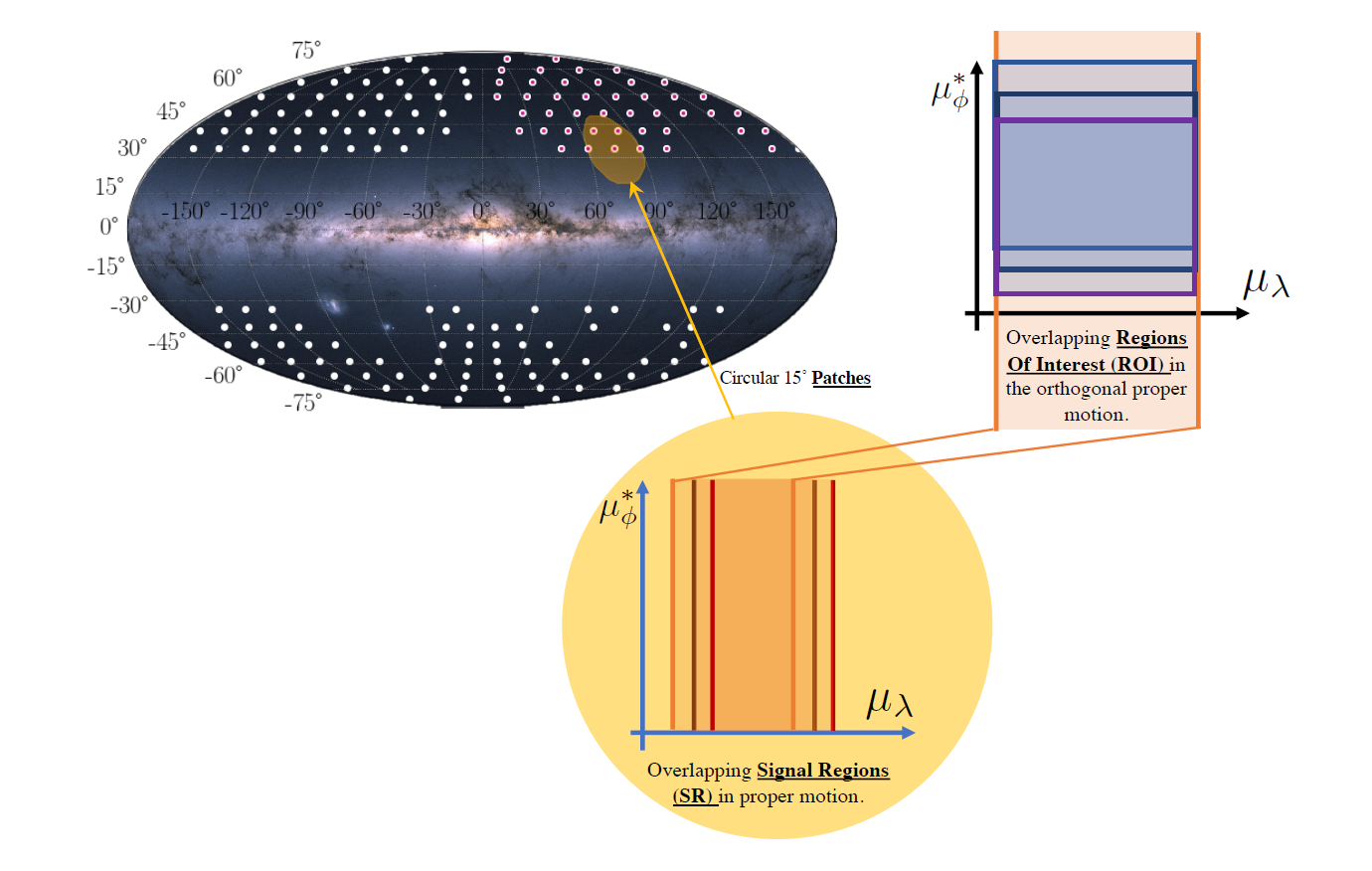}
\caption{\label{fig:patches}We divide the sky into overlapping circular patches of radius $15^{\circ}$ whose centers are marked by circles in the upper left image. We exclude patches in regions containing the Galactic disk, the Large Magellanic Cloud, or high amounts of dust. We then subdivide patches into overlapping signal regions in proper motion to which we apply the \textsc{ANODE} resonant anomaly detection method. Signal regions are in turn divided along the orthogonal proper motion coordinate into regions of interest. The colored circles indicate the positions of the 44 patches used to construct the \textit{Gaia-Mock} stream catalog described in Section~\ref{sec:galaxia}. Figure reproduced from \citet{Shih2024}.}
\end{figure}

We use the same data preprocessing procedure as VM3. The sky is first divided into overlapping circular patches of radius $15^{\circ}$, avoiding the disk and other regions of high dust extinction. The resulting dataset consists of 163 patches and is depicted in Figure~\ref{fig:patches}. Spatial distortions, which are especially relevant near the poles, are reduced by defining a local angular coordinate system centered on the patch. Each star's angular position $(\alpha, \delta)$ is transformed to a longitude $\phi$ and latitude $\lambda$ centered in its patch. The corresponding proper motions $(\mu_{\alpha}^*, \mu_{\delta})$ are also transformed to the new coordinate system, $\mu_{\phi}\cos{\lambda}\equiv\mu_{\phi}^*$ and $\mu_{\lambda}$. The \textit{Gaia} $G$-band magnitude $g$ and color $b-r$, defined as the difference between the blue and red passband magnitudes $G_{\rm BP}$ and $G_{\rm RP}$, are also included, so each data point is in the format $(\phi, \lambda, \mu_{\phi}^*, \mu_{\lambda}, g, b-r)$.


\subsubsection{\textit{Gaia-Mock}}
\label{sec:galaxia}

To have a controlled test of our algorithm with a known absence of streams, a second, simulated dataset \citep{Rybizki2018}, generated using the \textsc{Galaxia} code \citep{Sharma2011} and which we refer to as \textit{Gaia-Mock}, is used to estimate a baseline false positive rate for VM. \textit{Gaia-Mock} consists of smooth distributions of the Milky Way halo, thick disk, and bulge, all of which contain no stellar streams or other substructure. A catalog of \textit{Gaia-Mock} candidate detections produced by running VM on 44 of the 163 simulated patches is used as a point of comparison to estimate the fraction of false-positive stream candidates in the stream catalog produced using DR2. Any stream detections by VM in \textit{Gaia-Mock} are false positives.

\subsection{\textsc{Via Machinae}}

\subsubsection{The \textsc{ANODE} Method for Resonant Anomaly Detection}

Resonant anomaly detection is a class of unsupervised methods for uncovering signals that are localized within a \textit{resonant feature} $m$. In the context of VM, we let $m$ be a proper motion coordinate given that we can generally assume stellar streams to be localized in proper motion. The additional features $x$ are called \textit{anomaly features} and in VM are taken to be angular position, color, magnitude, and the proper motion coordinate orthogonal to $m$. 

We define continuous ranges called signal regions (SRs) in the resonant feature $m$ and call the complementary regions to each SR sidebands (SBs). The SBs are assumed to be signal-poor so that $p_{\mathrm{data}}(x|m \in \mathrm{SB}) = p_{\mathrm{bg}}(x|m \in \mathrm{SB})$. For a given SR and corresponding SBs, we train two conditional normalizing flows: one in the SR and one in the SBs. The density learned in the SBs is then interpolated into the SR so that we can compute both $p_{\mathrm{data}}(x|m)$ and $p_{\mathrm{bg}}(x|m)$ for each data point in the SR. Then the likelihood ratio 
\begin{equation}
\label{eq:likelihoodratio}
\begin{split}
R(x|m) = \frac{p_{\mathrm{data}}(x|m)}{p_{\mathrm{bg}}(x|m)}
\end{split}
\end{equation}
is the optimal test statistic for distinguishing signal from background \citep{Neyman1933}.

If a signal is localized within the SR, the signal data will be more likely to have $R(x|m) \gg 1$ whereas the background data will have $R(x|m)  \approx 1$. We therefore choose an application-specific cut on $R(x|m)$ and consider any data above this threshold to be anomalous. We can subsequently apply additional cuts to select for more specific types of anomalies.

\subsubsection{The \textsc{Via Machinae} Pipeline}
\label{sec:pipeline}

The stars composing cold stellar streams have highly correlated velocities, and we assume that they are localized in both proper motion coordinates. We therefore define overlapping SRs in one proper motion coordinate (either $\mu_\phi^*$ or $\mu_\lambda$) spanning the data in each patch with widths of $6~\mathrm{mas\,yr^{-1}}$ and center spacing of $1~\mathrm{mas\,yr^{-1}}$. The SR width is chosen to be large enough to detect most previously discovered stellar streams. SRs are independently defined in $\mu_\phi^*$ and $\mu_\lambda$, and we discard those containing less than 20,000 stars, for which the density estimation becomes unreliable, or more than 1,000,000 stars, for which ANODE training becomes prohibitively expensive.

We apply the \textsc{ANODE} method to each SR and its corresponding SBs so that an anomaly score $R$ is assigned to every star. Each SR is subdivided using the orthogonal proper motion coordinate into $6~\mathrm{mas\,yr^{-1}}$ by $6~\mathrm{mas\,yr^{-1}}$ square regions of interest (ROIs). Note that a single star may belong to multiple SRs or ROIs. This is by design and ensures that any stars classified as anomalous in more than one ROI contribute more to their final stream candidate's significance. ROIs containing known globular clusters or dwarf galaxies are removed, and a set of fiducial cuts are applied to the data, requiring
\begin{equation}
\begin{split}
    g<20.2,~ |\rho|<10^{\circ},~ b-r\in[0.5,1],~ |z_{95}|>2~\mathrm{kpc},
\end{split}
\end{equation}
where $\rho$ is the angular distance from the center of the patch and $|{z}_{95}|$ is the Galactocentric altitude. The magnitude, color, and altitude cuts are designed to keep stars similar to those found in known streams while avoiding disk stars. The cut on $|\rho|$ is intended to avoid edge effects that may arise during the density estimation. As the patches are overlapping, the stars cut from the edge of one patch are included in another.

The 100 stars with the highest $R$ values are selected from the remaining data in each ROI. A Hough transform \citep{Hough1962, Duda1972} is then applied in order to find the best-fit line to those 100 stars along with its statistical significance $\sigma_{\mathrm{line}}$. The line width is set to $\Delta\rho=1^{\circ}$ and $\Delta\theta=0.09~\mathrm{rad}$ so as to capture most thin streams. The subset of the 100 highest $R$ stars that lie within the best-fit line are called line stars.

We expect most streams to span multiple ROIs, so ROIs are iteratively combined into protoclusters (PCs) if doing so increases $\sigma_{\mathrm{line}}$ and if they meet a proper motion distance requirement specified in VM2. We then discard any PCs with $\sigma_{\mathrm{line}}<8$. In VM2, the \textit{Gaia} and \textit{Gaia-Mock} PC significance distributions began to diverge above this threshold, indicating that the lower-significance PCs are dominated by false positives. Visual inspection likewise found no clear stream-like features below this threshold.

Because \textsc{ANODE} is trained independently in each SR, ROIs drawn from different SRs correspond to independent runs of the anomaly detector. We therefore include at most one ROI from any given SR when constructing a PC. A single SR may contain several nearby ROIs that trace the same underlying structure. Different combinations of ROIs from each of the same set of SRs can therefore produce multiple PCs representing essentially the same feature. We define PCs as duplicates if they share more than 40\% of their line stars. Duplicate PCs are joined into protostreams (PSs) and we assign each PS a significance $\sigma_{\mathrm{PS}}$ equal to the greatest $\sigma_\mathrm{line}$ of its constituent PCs.

We merge PSs across adjacent patches into a final stream candidate if any pair of PCs from the two PSs are aligned in proper motion and line direction, as described in VM3. We define the stream candidate's significance $\sigma_{\mathrm{stream}}$ as the sum in quadrature of the significances of its constituent PSs. The maximum significance of any \textit{Gaia-Mock} stream is 8.86, so we discard any candidates with $\sigma_{\mathrm{stream}}\leq8.86$ in order to reduce the expected false positive rate. The VM3-A catalog contains 202 candidates, with 87 satisfying this stricter significance cut. This includes 13 candidates corresponding to previously known streams: GD-1 (VM3-A 1), Gaia-1 (VM3-A 2), Leiptr (VM3-A 3), Jhelum (VM3-A 4), Fj\"orm (VM3-A 5), Ylgr (VM3-A 6), Sagittarius (VM3-A 9, 17, 41), Gaia-8 (VM3-A 10, 11, 16) and Gaia-9 (VM3-A 45).


\section{Robustness Test: \textsc{Via Machinae} Reruns}
\label{sec:reruns}

The VM3-A catalog described above is the starting point for our analysis. To improve the purity of the sample beyond that achieved by the stream-level significance cut alone, we introduce an additional robustness criterion $N_8$. This criterion is meant to be solely restrictive -- it is not 
used to recover candidates that fail the adopted stream-level significance cut.
To measure this robustness, we rerun the density-estimation stage of the VM3-A pipeline using independent retrainings of the \textsc{ANODE} density estimators.




While we could in principle rerun the VM3-A pipeline on the entirety of \textit{Gaia} DR2, the size of the dataset and the large number of density estimators employed by the VM algorithm make this approach computationally infeasible. The full VM2 search contains 10,617 SRs, whereas the 202 VM3-A candidates with $\sigma_{\mathrm{stream}}>8$ draw from only 1,883 unique SRs. We therefore restrict the analysis to these SRs and retrain their inner and outer \textsc{ANODE} density estimators nine times.\footnote{The number of reruns was set by the availability of computational resources.} Assuming a comparable computational cost per SR, this reduces the cost of each rerun by approximately 82\%. The nine restricted reruns together require roughly the same computation as 1.6 full-sky reruns.

Because the restricted analysis does not include every SR in the dataset, we bypass the global clustering procedure and instead combine the retrained SR outputs into PCs and subsequently into PSs using the same groupings identified by the original VM3-A clustering. This allows us to test whether each PS is recovered consistently across independent retrainings. If a PS corresponds to part of a real stellar stream, rerunning the density estimation in the same SRs should again produce a highly significant PS. If it was instead produced by stochastic variation in the density estimation procedure, including the random initialization of the network weights, we would not expect the same combination of SRs to repeatedly produce a high-significance PS.

\begin{figure}[tbp]
\centering
\includegraphics[width=0.8\textwidth]{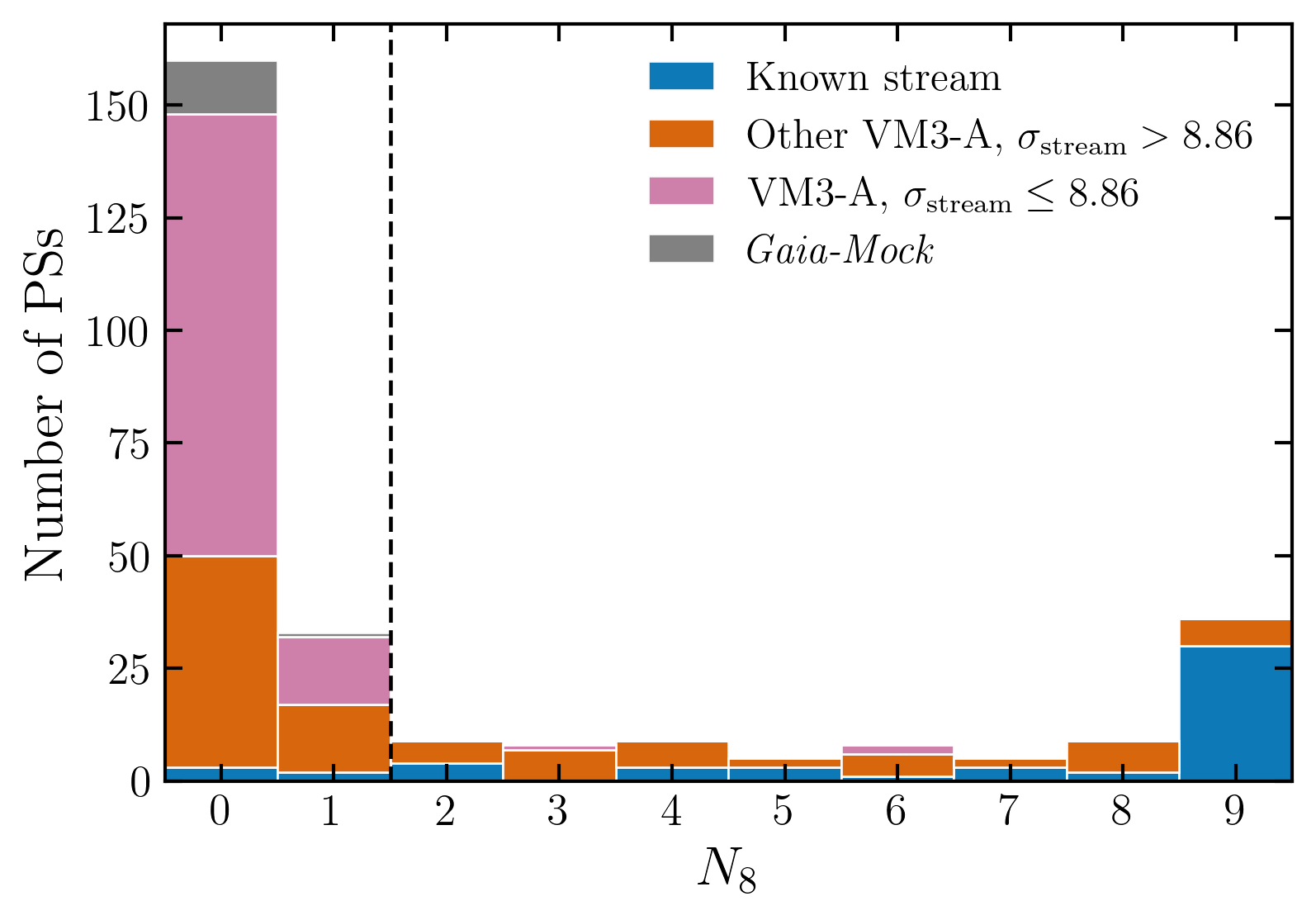}
\caption{\label{fig:sigma8count}Histogram of robustness across reruns, $N_8$, for PSs associated with previously known streams, other VM3-A candidates, and \textit{Gaia-Mock} candidates. $N_8$ is the number of reruns in which a given PS has $\sigma_{\mathrm{PS}}>8$. The dashed line shows the threshold above which no \textit{Gaia-Mock} PSs remain. PSs which are associated with stream candidates above and below the $\sigma_{\rm stream}>8.86$ significance cut are shown separately in orange and pink.}
\end{figure}

We define the PS-level consistency score $N_8$ as the number of the nine reruns in which a given PS is recovered with $\sigma_{\mathrm{PS}}>8$. Figure~\ref{fig:sigma8count} compares the resulting $N_8$ distribution of PSs from the 202 VM3-A candidates with $\sigma_{\mathrm{stream}}>8$ to that of the \textit{Gaia-Mock} candidate PSs. We show separately the $N_8$ distributions for PSs belonging to stream candidates passing and failing the stricter $\sigma_{\mathrm{stream}}>8.86$ significance cut. PSs associated with VM3-A candidates span a broad range of $N_8$, with some recovered in all nine reruns. We find that none of the \textit{Gaia-Mock} stream candidates, and nearly none of the stream candidates with $\sigma_{\mathrm{stream}}<8.86$, contain any PSs with $N_8>1$. 

The final VM3-A candidate-level selection applies $\sigma_{\mathrm{stream}}>8.86$, yielding 87 candidates. We retain this stream-level requirement and additionally impose $N_8>1$ at the PS level, motivated by the distributions shown in Figure~\ref{fig:sigma8count}. These criteria target complementary sources of false positives: the cut on $N_8$ suppresses detections due to stochastic variation in training, while the $\sigma_{\mathrm{stream}}$ threshold calibrated using the \textit{Gaia-Mock} catalog targets false positives that persist across retrainings because of systematic effects such as background mismodeling. Each cut independently excludes all \textit{Gaia-Mock} candidates.

\begin{figure}[ht!]
\centering
\includegraphics[width=0.9\textwidth]{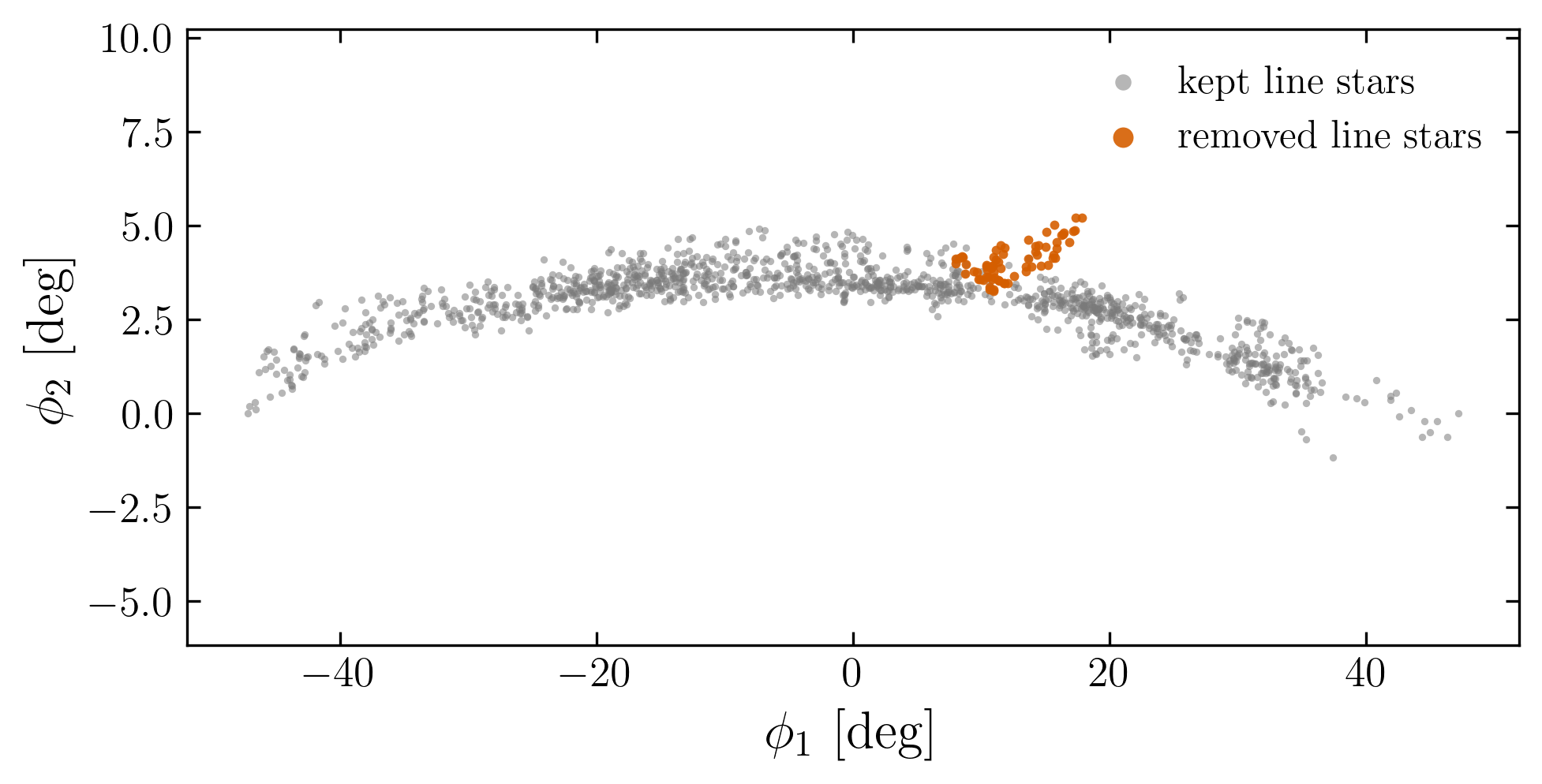}
\caption{\label{fig:removedPSs}GD-1 is the largest stream candidate, consisting of 17 PSs. The PS plotted in orange is the only PS that does not have $N_8>1$ and is therefore excluded from the candidate.}
\end{figure}

We illustrate the removal of individual PSs in Figure~\ref{fig:removedPSs} using GD-1 as an example. Removing the one PS from GD-1 that does not satisfy $N_8>1$ produces a more morphologically stream-like candidate, supporting the utility of $N_8$ as a filter for removing spurious PSs. In addition to cleaning up larger candidates like GD-1, this trimming allows smaller candidates to be evaluated using only their robust PSs, rather than having their properties disproportionately affected by a single potential false positive.

For each PS, we rank the significances obtained across the nine reruns from highest to lowest and denote them by 
\begin{equation} 
\sigma_{\mathrm{PS},1} \geq \sigma_{\mathrm{PS},2} \geq \cdots \geq \sigma_{\mathrm{PS},9}.
\end{equation} 
These ranked values include only the nine reruns, not the original VM3-A run. With this notation, imposing $N_8>1$ is equivalent to requiring $\sigma_{\mathrm{PS},2}>8$. This allows us to express the consistency requirement using a continuous variable.

\begin{figure*}[ht!]
    \centering
    \centering
    \includegraphics[width=\textwidth]{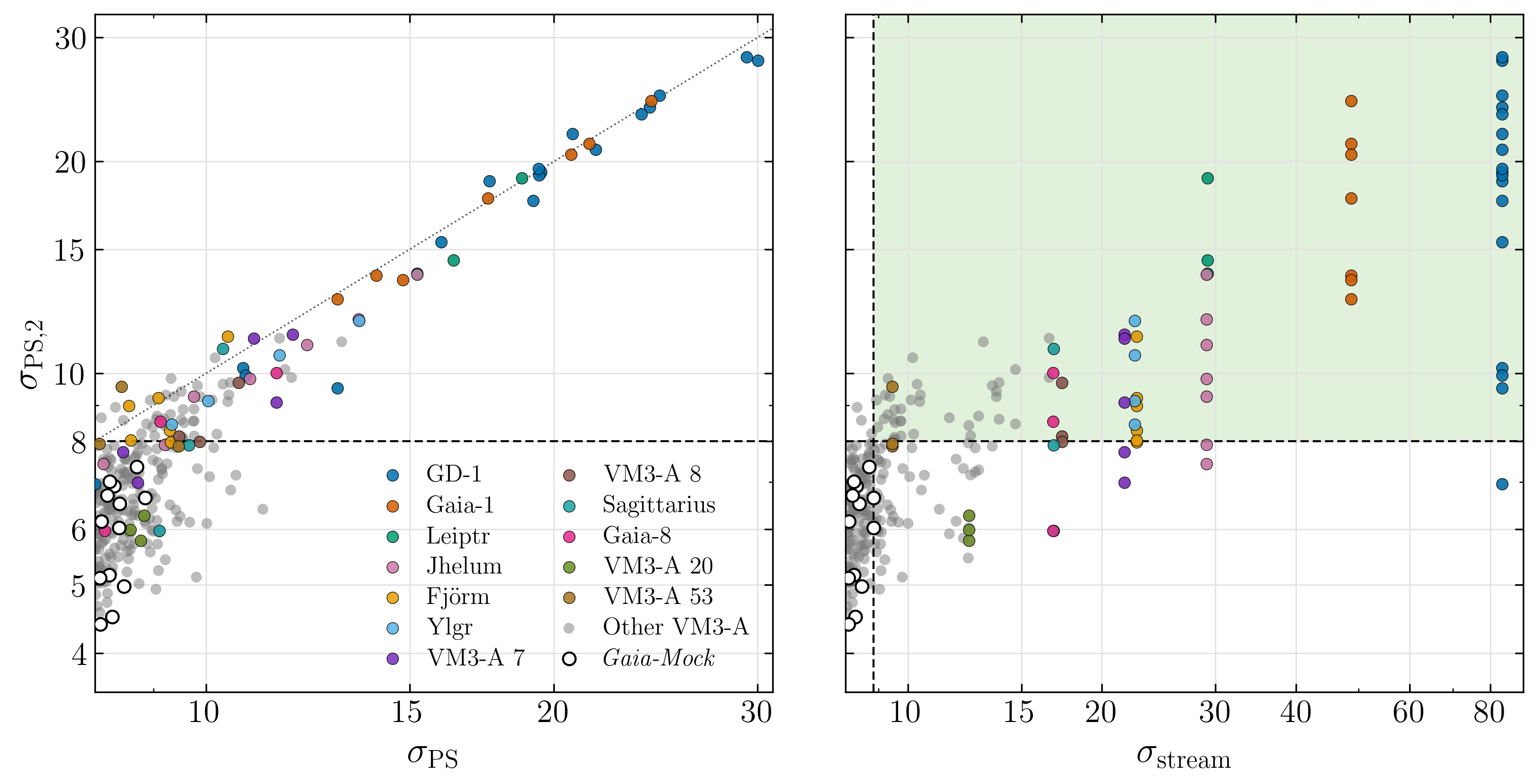}

    \caption{Left: Distribution of the second-greatest rerun significance of each PS $\sigma_{\mathrm{PS},2}$ as a function of original VM PS significance. The dotted diagonal shows where the two significance values are equal. Right: Distribution of $\sigma_{\mathrm{PS},2}$ as a function of original VM parent stream significance. The PSs within the highlighted region yield the 44 candidates which we keep for orbit-fitting analysis in Section~\ref{sec:orbitfitting}. The labeled stream candidates are those that contain more than a single PS. 
    }
    \label{fig:cuts}
\end{figure*}

Figure~\ref{fig:cuts} shows $\sigma_{\mathrm{PS},2}$ against the original PS significance, $\sigma_{\mathrm{PS}}$, and the significance of its parent stream, $\sigma_{\mathrm{stream}}$, respectively. The stream-level requirement $\sigma_{\mathrm{stream}}>8.86$ reduces the original 202 VM3-A candidates to 87. Requiring these candidates to contain at least one PS with $N_8>1$ further reduces the sample to 44 stream candidates. This list includes all 13 candidates associated with previously known streams present in the original 202 candidates. Applying either threshold independently excludes all detections in the \textit{Gaia-Mock} catalog.



Of an initial 119 candidates in the northern hemisphere, 30 remain in this selection ($\sim 25.2\%$). This is in contrast to the $14/83 \approx 16.9\%$ of candidates that remain in the southern hemisphere, indicating that candidates with $b > 0^\circ$ are slightly more likely to have high significance and consistency. Interestingly, this north-south asymmetry is also observed in VM3-C.

\FloatBarrier

\section{Orbit-Fitting Test}
\label{sec:orbitfitting}

Although the 44 candidates that pass our cuts on $\sigma_{\mathrm{stream}}$ and $N_8$ are morphologically stream-like and robust across reruns, the sample may still contain false-positive detections. Moreover, testing their membership through high-resolution spectroscopic follow-up would require significant observational resources. We therefore introduce an orbit-fitting algorithm that attempts to find a Galactic orbit aligned with each candidate in sky position and proper motion. Stellar streams do not necessarily trace a single orbit exactly because tidal stripping produces a spread in orbital properties, and interactions with Galactic structure or external perturbers can alter their trajectories \citep{SandersBinney2013}. Nevertheless, dynamically cold streams occupy a narrow region of phase space and therefore often remain close to an orbit over a limited angular extent. Finding such an orbit shows that the candidate's sky positions and proper motions are consistent with motion in the adopted Galactic potential. Because VM uses no information about the Galactic potential, this provides a test independent of the original detection procedure. We also report the candidates that do not satisfy our orbit-fitting criteria, since a poor fit to a single orbit does not necessarily imply that a robust VM detection is false, and these objects may still be of interest for future study.

\subsection{Our Orbit-Fitting Method}
\label{sec:fittingalg}

Our orbit fitting algorithm integrates orbits in the MilkyWayPotential model implemented in the \textsc{Gala} Python package \citep{gala, gala_zenodo} and minimizes a goodness of fit parameter $\chi^2$ which measures the distance in sky position and proper motion between a stream candidate and an integrated orbit.

The main challenge in fitting orbits to the VM3-A candidates is that the line stars have measurements for only four of their six phase-space coordinates. \textit{Gaia} provides the angular position and proper motion of each star, $(\alpha,\delta,\mu_{\alpha*},\mu_\delta)$, while its distance, $d$, and radial velocity, $v_r$, are generally unknown. 
Because a full six-dimensional initial condition is required to integrate an orbit, we use each unique line star in turn as a ``seed.'' Its angular position and proper motion fix four initial conditions, while its distance and radial velocity are varied to minimize the orbit score over the remaining line stars. We adopt the seed and optimized values of $d$ and $v_r$ that produce the smallest $\chi^2$. This approach assumes that at least one line star lies sufficiently close to the true stream track for the optimization to find a satisfactory solution. The exact implementation is as follows:

For each of the 44 stream candidates selected in Section~\ref{sec:reruns}, we initially use all constituent PSs that satisfy $N_8>1$. We denote the collection of their associated line stars by $\mathcal{S}$ and use each distinct star in turn as an orbit seed.\footnote{A star associated with multiple PSs contributes once for each occurrence when evaluating the orbit score, but duplicate entries are removed from the list of possible seeds.}

Each line-star entry $s\in\mathcal{S}$ has four observed coordinates $s_i$, $i=1,\dots,4$ corresponding to $(\alpha,\delta,\mu_{\alpha*},\mu_\delta)$. Each star also has its own \textit{Gaia} DR2 measurement uncertainties $\sigma(s_i)$. \textit{Gaia} DR2 also provides pairwise correlation coefficients among these astrometric measurements \citep{Lindegren2018}. We use only the marginal uncertainties and neglect the corresponding off-diagonal covariance terms, treating the four measurement errors as independent. We denote the estimated intrinsic width of the PS containing star $s$ in coordinate $i$ by $w(s_i)$. To estimate these widths, we first rotate the angular coordinates so that the PS is oriented horizontally. We then take the smaller of the standard deviation and interquartile range in the perpendicular angular coordinate and in each proper-motion coordinate. The use of the interquartile range reduces the influence of outliers that would otherwise inflate the standard deviation. We project the perpendicular angular width back onto $\alpha$ and $\delta$, producing a four-dimensional width in $(\alpha,\delta,\mu_{\alpha*},\mu_\delta)$.

Numerically integrating a trial orbit at uniform time intervals produces a discrete set of orbit points, which we denote by $\mathcal{O}$. Each point $o\in\mathcal{O}$ has projected coordinates $o_i$ in the same four-dimensional observable space as the line stars.

We define the goodness-of-fit score of a trial orbit as

\begin{equation}
\label{eq:chi2}
    \chi^2 = \sum_{s\in\mathcal{S}} \min_{o\in\mathcal{O}} \sum_{i=1}^{4} \frac{\left(s_i-o_i\right)^2} {\sigma(s_i)^2+w(s_i)^2}.
\end{equation}

For each line star $s$, we identify the orbit point $o$ that minimizes its contribution to the score. The squared separation between the star and orbit point is normalized in each coordinate by the sum in quadrature of the star's measurement uncertainty and its PS's intrinsic width. The total orbit score is the sum of these minimum contributions over all entries in $\mathcal{S}$.

This construction assumes that the best-fit orbit passes exactly through one of the line stars, but greatly reduces the computational cost by fixing four of the six initial conditions.

For a given seed, we initialize the two missing coordinates, distance and radial velocity, at $15~\mathrm{kpc}$ and $0~\mathrm{km\,s^{-1}}$, respectively. We then vary these quantities iteratively to minimize the orbit score defined in Equation~\ref{eq:chi2}. At each iteration, we update the distance and radial velocity according to the 2D basin-hopping algorithm implemented in \textsc{SciPy} \citep{Virtanen2020} with L-BFGS-B as the local minimizer and then transform the 6D phase space position to Galactocentric Cartesian coordinates. We use these Cartesian coordinates as initial conditions from which to integrate an orbit in the Galactic potential model both forward and backward in time. The resulting orbit is represented by a set of discrete points at uniform time intervals, which we transform back to spherical coordinates. We compute the orbit score using the full integrated orbit. After determining the best-fit solution, we trim the orbit tracks shown in the figures to the angular extent of the candidate and exclude later passages that loop back into the same region. This trimming is used only for visualization and does not affect the orbit score or the distance and radial-velocity predictions.

We define the normalized orbit score
\begin{equation}
    \chi^2_\nu \equiv \frac{\chi^2}{4N-6},
\end{equation}
which approximates the reduced chi-square, $\chi^2/\mathrm{d.o.f.}$. We take the number of degrees of freedom to be $\nu=4N-6$, where $N$ is the number of line-star entries included in the fit, including duplicate stars belonging to multiple PSs. The factor $4N$ counts the four observed coordinates for each line star, while the subtraction of six accounts for the phase-space coordinates specifying the orbit's initial condition. Because our orbit score includes a minimization over discrete orbit points and incorporates empirically estimated PS widths, $\chi^2_\nu$ should be interpreted as a normalized goodness-of-fit diagnostic rather than as a formally distributed reduced chi-square statistic.

Although the initial distance and radial velocity do not appear explicitly in Equation~\ref{eq:chi2}, each $o_i$ depends implicitly on these two free parameters. Despite having a 6D orbit, there is no contribution to $\chi^2$ from the distance or radial velocity components because the line-star data are four-dimensional. This means that we are effectively searching for the orbit with the best-fit 4D projection to a given candidate.

Minimizing over all orbit points for every line star is a significant computational bottleneck. We therefore use a two-stage seed-selection procedure. In the first stage, we optimize the distance and radial velocity for every possible seed, but evaluate the orbit score using at most 100 randomly selected entries from $\mathcal{S}$ at a time. We then evaluate the resulting solutions using the full set of line-star entries and rank the seeds by their full-data scores. Beginning with the highest-ranked seed, we repeat the optimization using the full line-star set. If the resulting fit does not satisfy our orbit-alignment and physical-plausibility criteria, we continue through the ranked seed list until we find a satisfactory solution or exhaust all available seeds. This procedure substantially reduces the computational cost while preventing a candidate from being rejected solely because the approximate first-stage ranking favored an unsuitable seed.

For candidates whose fit remains unsatisfactory, we also perform a leave-one-PS-out ablation test. We remove each constituent PS in turn and repeat the seed selection and orbit optimization using the remaining line stars. This guards against rejecting a candidate because a single PS is contaminated or does not follow the same orbit as the rest of the structure. When an ablated fit substantially improves the orbit alignment and goodness of fit while yielding physically plausible initial conditions, we adopt that fit for the subsequent analysis. This procedure leads us to exclude one PS from the adopted fit to Gaia-1.

\subsection{Comparison with \textsc{Streamfinder}'s Orbit Fitting Method}

The \textsc{Streamfinder} algorithm
\citep{MalhanIbata2018}
is similar to our own in that it uses individual \textit{Gaia} stars as seeds from which trial orbits are integrated in an assumed model of the Galactic potential. Both methods account for the missing distance and radial velocity measurements of most \textit{Gaia} stars by exploring possible values of these quantities and evaluating the agreement between the resulting orbits and other stars in sky position and proper motion. 

The intent and scope of the two algorithms, however, are different. \textsc{Streamfinder} is itself a stream-detection algorithm: it searches the stellar catalog by integrating many trial orbits and identifying overdensities within phase-space ``hypertubes'' of prescribed physical width and velocity dispersion. Its likelihood combines a Gaussian stream model with an empirical model of the contaminating Milky Way population constructed from local stellar-density maps and Gaussian mixture models in photometric and astrometric space. This allows each star to be associated with either the stream or the field, while photometric information and stellar-population models provide additional discrimination. 

Our algorithm instead begins with a fixed set of line stars previously identified by \textsc{Via Machinae} and optimizes the distance and radial velocity of a seed star to find the orbit with the best four-dimensional projection onto that candidate. The widths used in our goodness-of-fit calculation are estimated separately for each constituent PS rather than fixed before the search. Our algorithm is therefore narrower in scope and less computationally involved than \textsc{Streamfinder}, but this makes it well suited to providing an independent test of existing \textsc{Via Machinae} candidates without introducing assumptions about their stellar populations. 

\subsection{Orbit Predictions and Uncertainties}
\label{sec:orbit_uncertainties}

To estimate $1\sigma$, $2\sigma$, and $3\sigma$ confidence regions on our best-fit orbit, we scan over a grid of distance and radial velocity values centered on the best-fit initial conditions, integrating an orbit using each grid point as initial conditions and computing the corresponding $\chi^2$. We then draw contours at the $\Delta \chi^2 = 2.3$, $6.17$, and $11.8$ levels. The resulting $1\sigma$ initial-condition contours for the fitted candidates are shown in Appendix~\ref{sec:orbitplots}.

Once we find a best-fit orbit, we estimate the distance and radial velocity of each line star by assigning it the corresponding values at the closest point on the orbit.
To propagate uncertainty in the optimized initial conditions to the radial-velocity predictions, we sample distance and radial velocity values from within the $\Delta\chi^2\leq2.3$ contour, weighting each grid point by $\exp(-\Delta\chi^2/2)$. We integrate an orbit from each sampled initial condition and recompute the radial velocity assigned to every line star. 
We report the median of the resulting prediction distribution, with the 16th--84th percentile interval shown as an error bar. These intervals account for uncertainty in the optimized initial conditions within the adopted potential, but not for uncertainty in stream membership or in the potential itself.

\subsection{Validation of Orbit Fitting Method with Previously Known Streams}
\label{sec:orbitpredictions}

\begin{figure}[t]
\centering
\includegraphics[width=\linewidth]{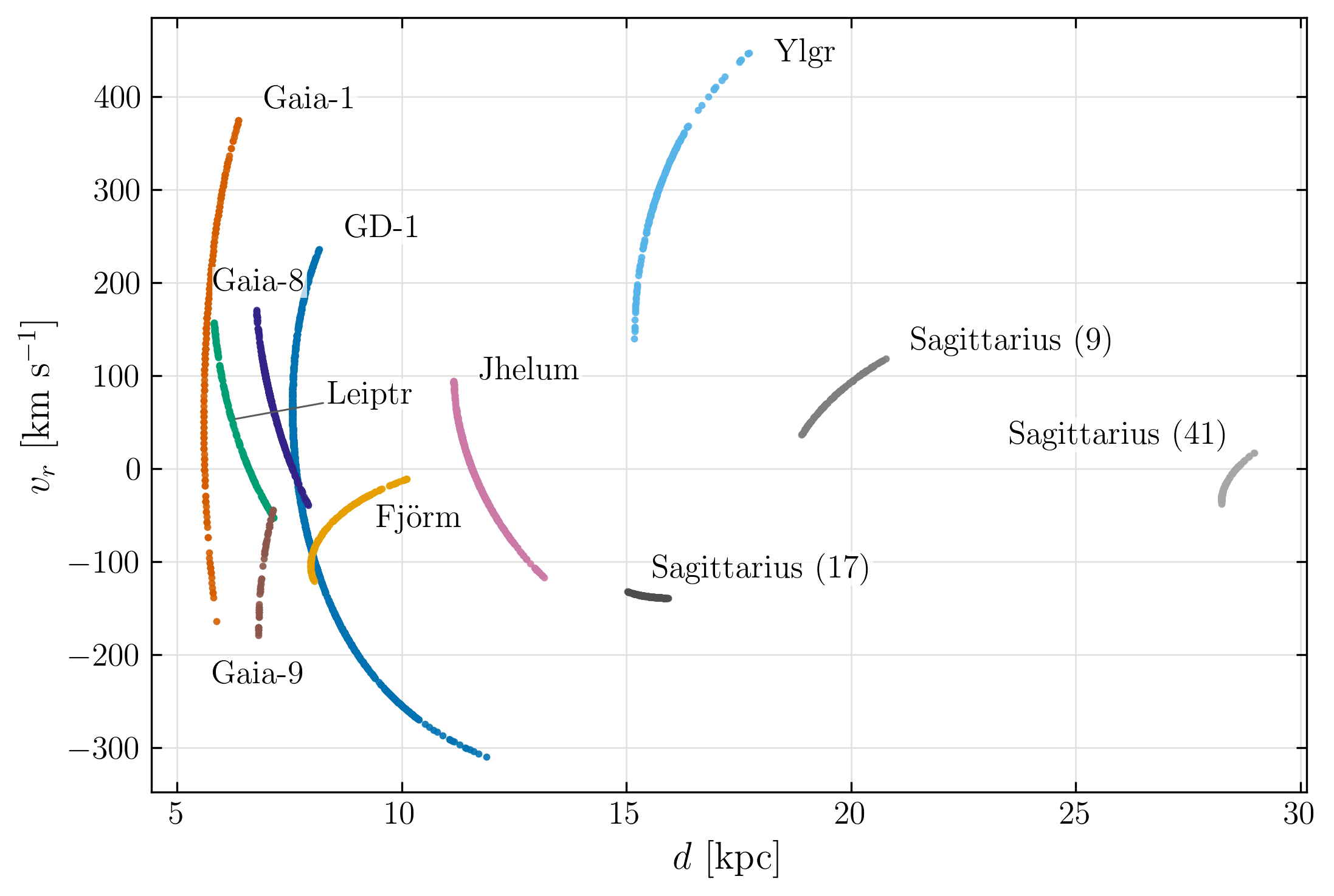}
\caption{\label{fig:known_stream_tracks}Heliocentric distance and radial-velocity tracks predicted by the adopted VM3-A orbit fits for the candidates associated with previously known streams. Candidates 10, 11, and 16 are represented by the adopted combined Gaia-8 fit, while the three Sagittarius components are shown separately and identified by their VM3-A candidate numbers.}
\end{figure}

In this section, we validate our orbit-fitting procedure using the VM3-A candidates associated with previously known streams by comparing their predicted distances and radial velocities with external measurements. Figure~\ref{fig:known_stream_tracks} provides an overview of the heliocentric distance and radial-velocity tracks predicted by the VM3-A fits for these known streams.\footnote{VM3-A Candidates 10, 11, and 16 trace adjacent portions of the same previously known stream Gaia-8. We therefore combine their retained line-star samples, repeat the orbit-fitting procedure, and adopt the resulting single orbit as our Gaia-8 solution. We retain separate fits for the Sagittarius candidates because they trace widely separated portions of a large and dynamically complex tidal structure.}  For much more detail about the individual orbit fits to these streams, see  Appendix~\ref{sec:known_stream_details}.

\begin{figure}[tbp]
\centering
\includegraphics[width=0.65\linewidth]{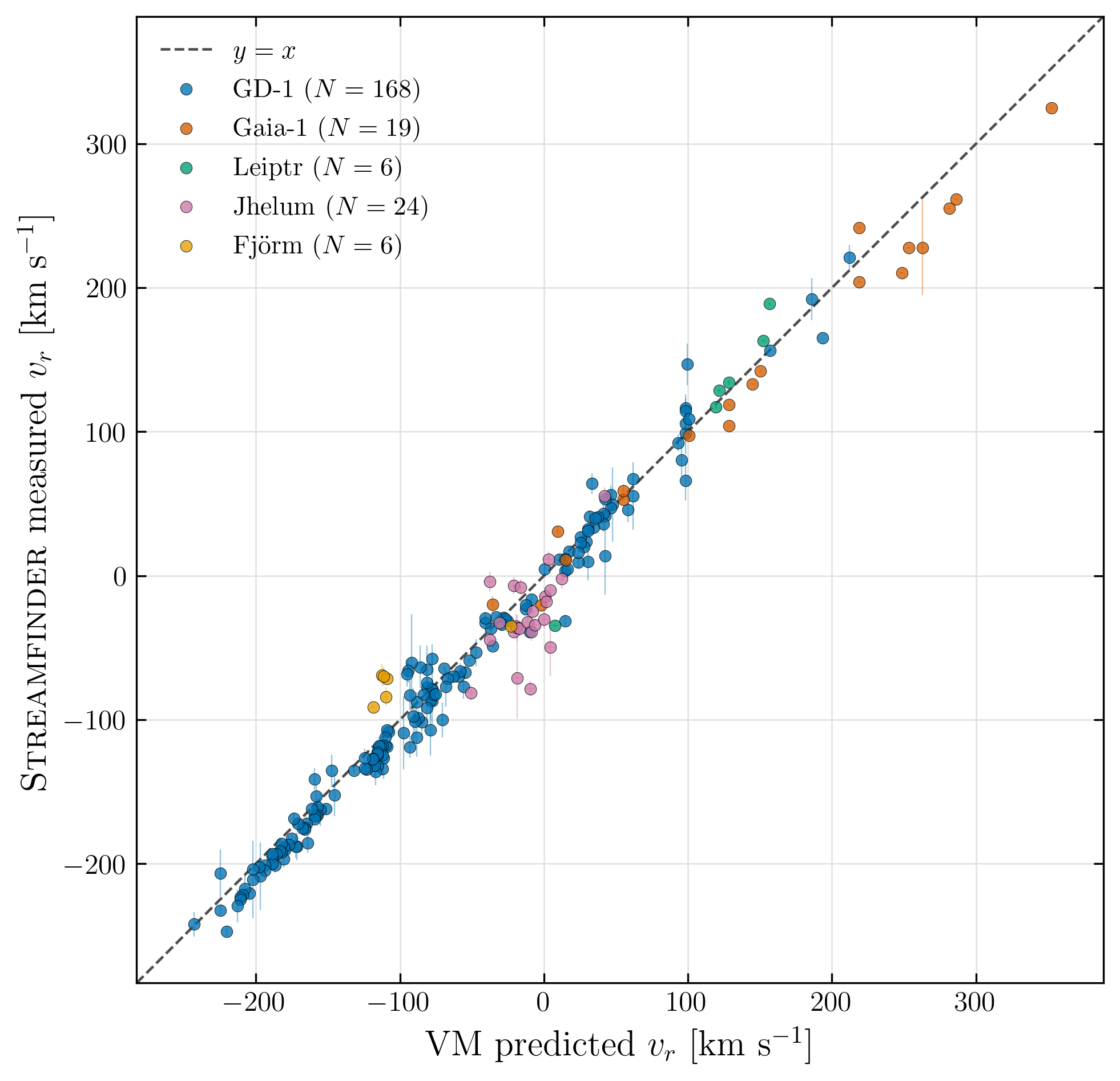}
\caption{\label{fig:known_stream_rv_scatter}Comparison of the VM radial-velocity predictions with \textsc{Streamfinder} measurements for matched stars in five known streams. Colors identify the associated stream, and the dashed line shows $y=x$. Horizontal error bars show the propagated 16th--84th percentile intervals on the VM predictions, while vertical error bars show the published \textsc{Streamfinder} measurement uncertainties.}
\end{figure}

We begin with a comparison of the radial velocities. 
Shown in Fig.~\ref{fig:known_stream_rv_scatter} are head-to-head comparisons of VM3-A orbit fit predictions for radial velocities vs.\  spectroscopic measurements of radial velocities from \textsc{Streamfinder}, 
for individual stars that are found in both the \textsc{Streamfinder} catalog and the VM3-A catalog. 
Because VM3-A uses \textit{Gaia} DR2 while the \textsc{Streamfinder} catalog uses DR3, we map the VM source identifiers to their DR3 counterparts using the official DR2--DR3 crossmatch table provided by the \textit{Gaia} Archive.\footnote{\url{https://gea.esac.esa.int/archive/documentation/GDR3/Gaia_archive/chap_datamodel/sec_dm_cross-matches/}} We then identify VM3-A--\textsc{Streamfinder} matches by equality of the resulting DR3 source identifiers. 
We see that the agreement between the two is excellent. These stars come from GD-1, Gaia-1, Leiptr, Jhelum, and Fj\"orm.

\begin{figure}[tbp]
\centering
\includegraphics[width=\linewidth]{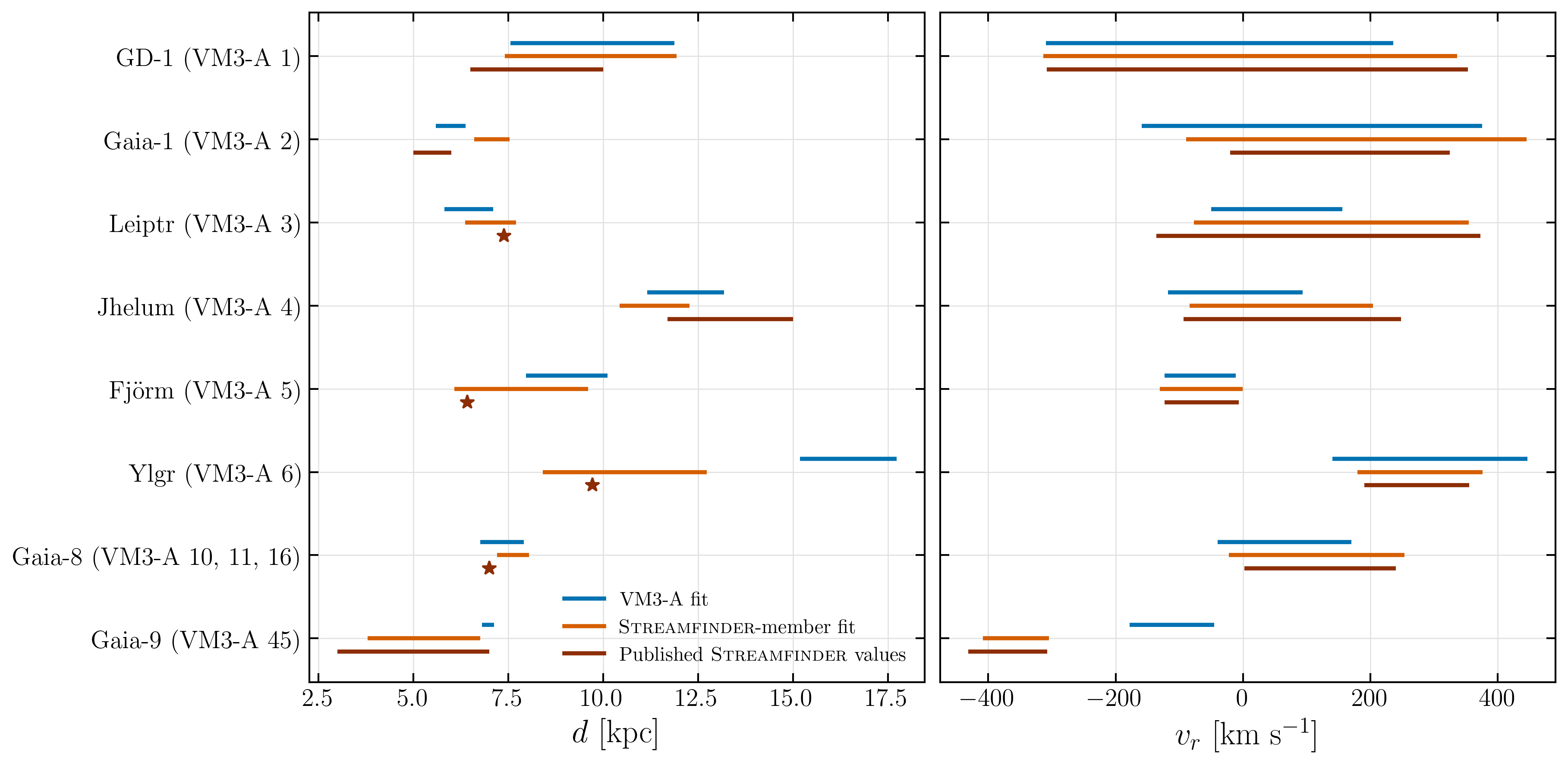}
\caption{\label{fig:knownstream_rvelpredictions}Distance ranges (left) and radial-velocity ranges (right) predicted by the VM3-A orbit fits and by applying our orbit-fitting procedure to the \textsc{Streamfinder} member stars, compared with the ranges of published \textsc{Streamfinder} measurements. For some \textsc{Streamfinder} streams only the distance to the anchor point is available. The ranges for Gaia-8 are obtained from the fit to the combined retained line stars of Candidates 10, 11, and 16. Sagittarius is not shown because its VM3-A components do not have corresponding entries in the \textsc{Streamfinder} sample used for this comparison.}
\end{figure}

For Ylgr, Gaia-8, and Gaia-9, none of the matched stars has a published radial-velocity measurement, preventing an equivalent direct comparison. Here we instead compare ranges of radial velocities from the VM3-A orbit fit vs.\ from \textsc{Streamfinder} measurements. These ranges are shown (for all the previously known streams) in Figure~\ref{fig:knownstream_rvelpredictions} (right). The VM3-A fits are generally in agreement with \textsc{Streamfinder} measurements, with Gaia-9 being the only exception. A deeper study of this discrepancy can be found in Appendix~\ref{sec:gaia9_known}. 




Next we turn to the comparison of distances between VM3-A and \textsc{Streamfinder}. We note that the comparison of distances is less complete than the radial-velocity comparison. The \textsc{Streamfinder} radial velocities are spectroscopic measurements for individual stars, whereas complete distance tracks or ranges are not available for every stream. Published distance ranges are available for only GD-1, Gaia-1, Jhelum, and Gaia-9, while the remaining streams are described in \textsc{Streamfinder} with a single ``anchor point.'' An anchor point gives the estimated distance at one reference position along the stream rather than its full distance gradient or range. The comparison of VM3-A distance ranges with \textsc{Streamfinder} reported values is shown in Figure~\ref{fig:knownstream_rvelpredictions} (left). We again see good agreement broadly, with the only notable discrepancy being Ylgr. This stream has a clumpier morphology than the other known streams, which may make its orbit fit less reliable than those of the more line-like candidates.

Finally, we also apply our orbit-fitting procedure to the full set of stars assigned to each stream by \textsc{Streamfinder}. These fits use only the stars' sky positions and proper motions. The measured radial velocities are withheld from the fit and used only for validation. These are therefore not the orbit solutions produced by the \textsc{Streamfinder} algorithm, but rather the results of applying our fitting procedure to its selected members. We find that the radial velocity and distance predictions from applying our orbit fit to \textsc{Streamfinder} member stars agrees well with \textsc{Streamfinder} measured values, which provides a further strong consistency check of our orbit fitting method. In the case of Gaia-9 and Ylgr, this also confirms that the discrepancy between VM3-A orbit fit and 
\textsc{Streamfinder} is driven by different stream membership. 



\section{Results}
\label{sec:results}

Having validated our orbit fitting procedure against \textsc{Streamfinder} results on previously known streams, we are now ready to define our priority sample of VM stream candidates.

We evaluate the orbit-fitting results for all 44 candidates that pass the stream-significance and PS-robustness requirements. We treat the orbit fit as a joint qualitative and quantitative diagnostic rather than imposing a single threshold on $\chi^2_\nu$. The numerical orbit score depends on the morphology, number of line stars, and estimated intrinsic widths of each candidate, so the same value of $\chi^2_\nu$ does not necessarily represent an equally convincing fit for every candidate.

\begin{figure*}[t!]
    \centering
    \begin{subfigure}[t]{0.49\textwidth}
        \centering
        \includegraphics[width=\textwidth]{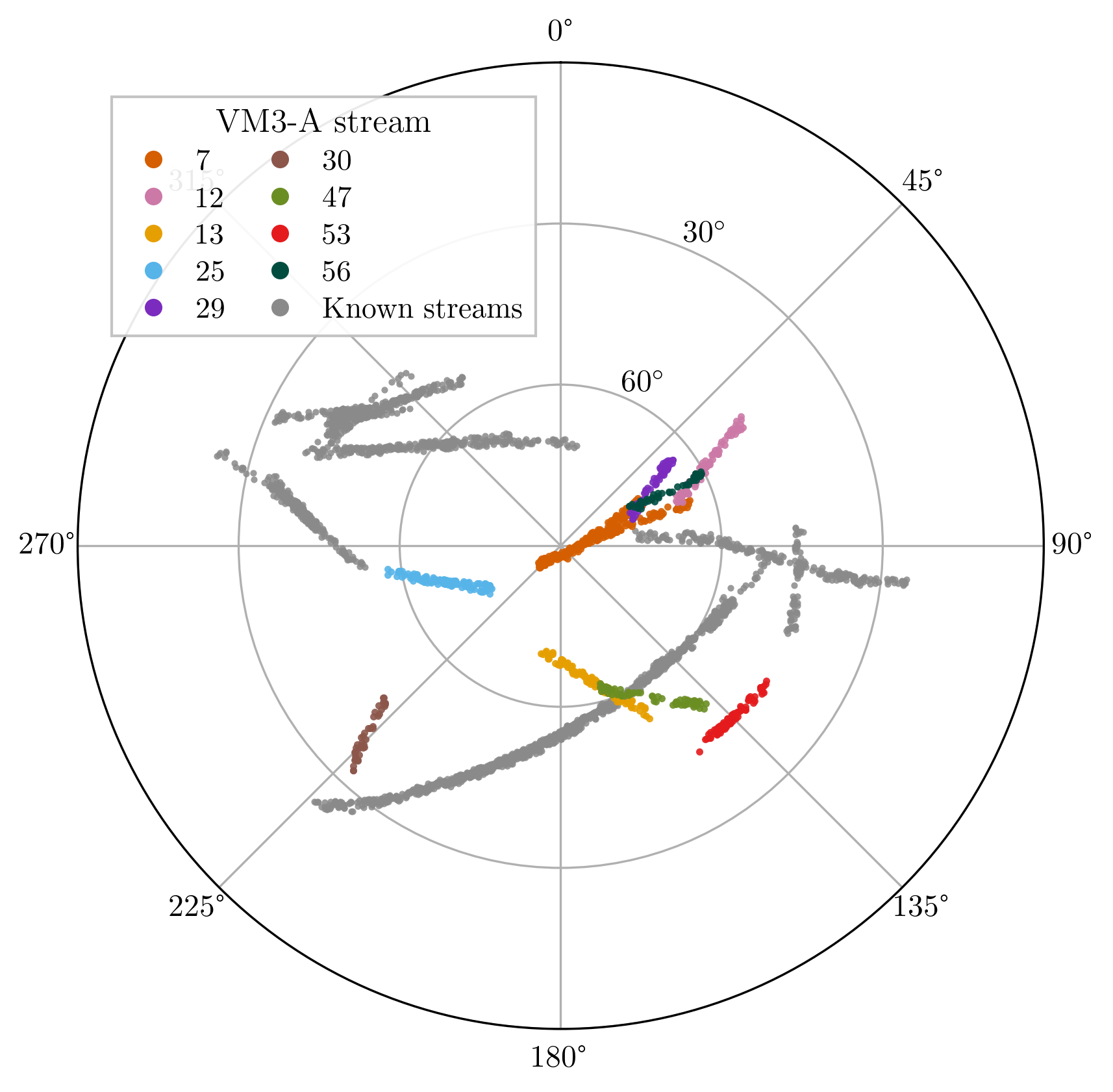}
    \end{subfigure}
    \hfill
    \begin{subfigure}[t]{0.49\textwidth}
        \centering
        \includegraphics[width=\textwidth]{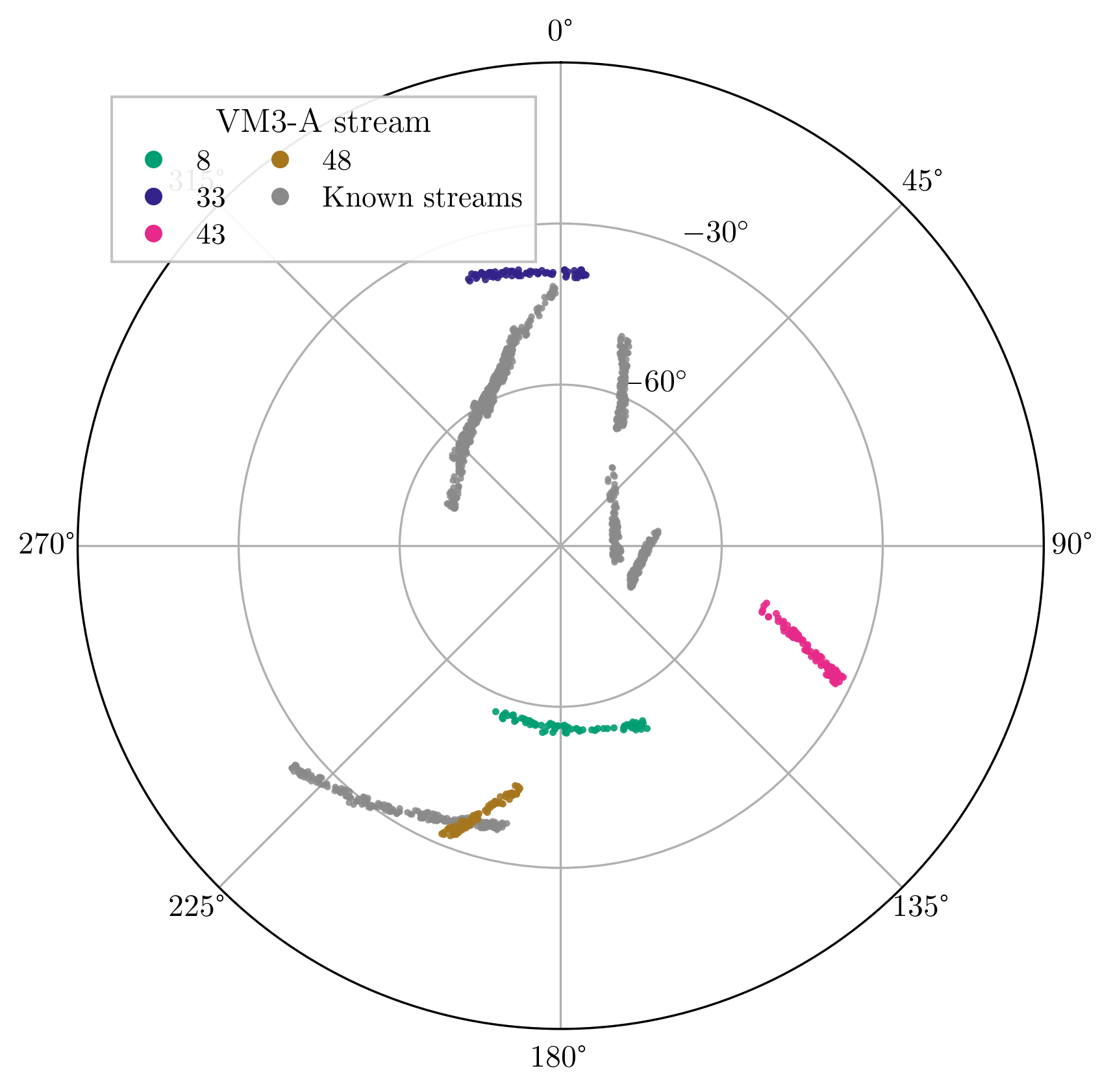}
    \end{subfigure}

    \caption{Galactic sky distribution of the 26 candidates in the priority sample. The 13 candidates associated with previously known streams are shown in gray, while the 13 new candidates are color-coded and labeled by their VM3-A stream numbers. Left: northern Galactic hemisphere. Right: southern Galactic hemisphere.}
    \label{fig:candidate_map}
\end{figure*}

Rather than applying a purely algorithmic selection, we manually curate the priority sample using the following criteria:

\begin{enumerate}
\item We visually require the fitted orbit to follow the line stars in both sky position and proper motion, without clear systematic departures from the candidate track.

\item We use $\chi^2_\nu$ as a quantitative goodness-of-fit diagnostic, giving preference to values near unity while interpreting them in the context of the candidate's morphology and fitted width.

\item We require the optimized initial conditions to be physically plausible in the context of our sample. We prioritize heliocentric distances between 3 and 30 kpc, an interval encompassing the previously known streams recovered by VM. We similarly prioritize radial velocities with magnitudes below approximately $500~\mathrm{km\,s^{-1}}$, a heuristic scale comparable to measurements of the local Galactic escape speed \citep{Deason2019}.
\end{enumerate}

We select candidates for which the qualitative orbit alignment, numerical fit quality, and physical plausibility of the optimized initial conditions jointly indicate a satisfactory solution. The previously known streams provide useful benchmarks for interpreting these diagnostics. This curated selection is intended to identify promising targets for follow-up rather than to produce a statistically complete stream catalog. Applying these criteria to all 44 orbit-fitted candidates yields a priority sample of 26 objects: 13 candidates associated with previously known streams and 13 new stream candidates. Their properties are summarized in Table~\ref{tab:orbit_fit_survivors}, and their sky distribution is shown in Figure~\ref{fig:candidate_map}. We discuss the new candidates in Section~\ref{sec:candidate_results} and present detailed results for the known streams in Appendix~\ref{sec:known_stream_details}. The remaining 18 candidates, which satisfy our robustness criterion but do not yield satisfactory orbit solutions, are summarized in Section~\ref{sec:additional_candidates}.


\begin{table}[p]
\centering
\scriptsize
\setlength{\tabcolsep}{3.5pt}
\renewcommand{\arraystretch}{0.84}

\resizebox{\linewidth}{!}{%
\begin{tabular}{|c|c|c|c|c|c|c|c|c|c|c|}
\hline
\multirow{2}{*}{\shortstack{\textbf{VM3-A}\\
\textbf{(Name)}}} &
\textbf{VM3-C} &
\multirow{2}{*}{\shortstack{\textbf{PSs}\\
\textbf{used}}}&
\multirow{2}{*}{\shortstack{$\boldsymbol{\sigma_{\mathrm{stream}}}$\\
\textbf{before $\rightarrow$ after}}} &
$\boldsymbol{\langle N_8\rangle}$ &
$\boldsymbol{\chi^2_\nu}$ &
\textbf{Orbit} &
$\boldsymbol{r_\mathrm{peri}}$ &
$\boldsymbol{r_\mathrm{apo}}$ &
$\boldsymbol{e}$ &
$\boldsymbol{z_\mathrm{max}}$ \\
&&&&&&&
\multicolumn{1}{c|}{kpc} &
\multicolumn{1}{c|}{kpc} &&
\multicolumn{1}{c|}{kpc} \\
\hline

\multicolumn{11}{|c|}{\textit{Known streams}} \\
\hline
1 (GD-1) & 1 & 16/17 & $83.43\rightarrow83.04$ & 8.25 & 1.813 & p & 14.00 & 21.15 & 0.20 & 13.53 \\
\hline
2 (Gaia-1) & 2 & 6/7 & $48.69\rightarrow46.92$ & 9.00 & 2.990 & p & 8.11 & 121.80 & 0.88 & 78.34 \\
\hline
3 (Leiptr) & 6 & 3/3 & $29.18\rightarrow29.18$ & 9.00 & 2.775 & p & 8.82 & 19.43 & 0.38 & 7.67 \\
\hline
4 (Jhelum) & 3 & 5/7 & $29.07\rightarrow27.91$ & 8.00 & 1.246 & r & 8.44 & 27.47 & 0.53 & 27.08 \\
\hline
5 (Fj\"orm) & 4 & 5/6 & $22.63\rightarrow20.62$ & 5.20 & 3.113 & r & 10.88 & 68.38 & 0.73 & 56.00 \\
\hline
6 (Ylgr) & 9 & 4/4 & $22.49\rightarrow22.49$ & 5.25 & 2.033 & p,u & 16.87 & -- & -- & -- \\
\hline
9 (Sagittarius) & \multirow{3}{*}{7, 19, 51} & 1/3 &
$16.83\rightarrow10.34$ & 8.00 & 0.290 & r &
16.92 & 235.72 & 0.87 & 185.76 \\
17 (Sagittarius) & & 1/2 &
$12.88\rightarrow9.07$ & 6.00 & 0.635 & r &
10.89 & 43.37 & 0.60 & 37.99 \\
41 (Sagittarius) & & 1/1 &
$9.76\rightarrow9.76$ & 3.00 & 1.299 & r &
27.71 & 94.53 & 0.55 & 83.64 \\
\hline
10 (Gaia-8) & \multirow{3}{*}{8, 55} & 2/3 &
$16.80\rightarrow14.68$ & 6.00 &
\multirow{3}{*}{4.522} &
\multirow{3}{*}{p} &
\multirow{3}{*}{7.12} &
\multirow{3}{*}{11.52} &
\multirow{3}{*}{0.24} &
\multirow{3}{*}{11.28} \\
11 (Gaia-8) & & 2/2 &
$16.56\rightarrow16.56$ & 8.00 &
& & & & & \\
16 (Gaia-8) & & 1/1 &
$13.10\rightarrow13.10$ & 9.00 &
& & & & & \\
\hline
45 (Gaia-9) & -- & 1/1 & $9.57\rightarrow9.57$ & 2.00 & 2.169 & p & 5.47 & 137.83 & 0.92 & 73.31 \\
\hline

\multicolumn{11}{|c|}{\textit{New stream candidates}} \\
\hline
7 (Raritan) & 10 & 3/5 & $21.69\rightarrow19.85$ & 8.67 & 1.502 & p,u & 9.25 & -- & -- & -- \\
12 (Raritan) & 50 & 2/2 & $14.69\rightarrow14.69$ & 5.00 & 1.643 & p & 3.19 & 12.18 & 0.58 & 8.58 \\
29 (Raritan) & -- & 1/1 & $10.46\rightarrow10.46$ & 6.00 & 1.799 & p & 1.44 & 9.40 & 0.73 & 4.15 \\
56 (Raritan) & 18 & 1/1 & $9.38\rightarrow9.38$ & 9.00 & 1.364 & p,u & 12.09 & -- & -- & -- \\
\hline
8 & 16 & 2/3 & $17.34\rightarrow14.27$ & 4.00 & 2.643 & r & 10.24 & 25.49 & 0.43 & 8.84 \\
\hline
13 & 14 & 2/2 & $13.86\rightarrow13.86$ & 5.50 & 2.603 & r,u & 24.15 & -- & -- & -- \\
47 & 14 & 1/1 & $9.55\rightarrow9.55$ & 3.00 & 3.231 & r & 10.64 & 79.28 & 0.76 & 41.30 \\
\hline
25 & -- & 1/2 & $11.60\rightarrow\mathbf{8.11}$ & 4.00 & 1.138 & p & 8.01 & 10.23 & 0.12 & 5.02 \\
\hline
30 & 54 & 1/1 & $10.44\rightarrow10.44$ & 8.00 & 1.278 & p & 15.02 & 242.17 & 0.88 & 234.49 \\
\hline
33 & -- & 1/1 & $10.18\rightarrow10.18$ & 8.00 & 3.122 & p & 5.20 & 68.23 & 0.86 & 37.76 \\
\hline
43 & 48 & 1/1 & $9.74\rightarrow9.74$ & 4.00 & 4.087 & p & 20.15 & 32.30 & 0.23 & 32.23 \\
\hline
48 & -- & 1/1 & $9.54\rightarrow9.54$ & 2.00 & 1.509 & r & 11.12 & 12.13 & 0.04 & 9.50 \\
\hline
53 & 27 & 1/3 & $9.47\rightarrow\mathbf{8.44}$ & 3.00 & 0.817 & p & 20.76 & 35.46 & 0.26 & 20.21 \\
\hline
\end{tabular}%
}

\caption{\label{tab:orbit_fit_survivors}
Properties of the 26-candidate priority sample selected from the 44 significance- and robustness-selected candidates. ``PSs used'' gives the fraction of PSs that we retain, while $\langle N_8\rangle$ is the mean consistency score of those PSs. PSs may be omitted because they fail $N_8>1$ or through the ablation procedure in Section~\ref{sec:fittingalg}. For Gaia-8, the merged orbital columns give the properties of the adopted fit to the combined line-star sample of candidates 10, 11, and 16. Orbit classifications p, r, and u denote prograde, retrograde, and unbound. Bold significance values fall below 8.86 after PS removal. For unbound fits, $r_\mathrm{apo}$, $e$, and $z_\mathrm{max}$ are omitted.
}
\end{table}








\subsection{New Priority Stream Candidates}
\label{sec:candidate_results}

\begin{figure}[H]
\centering
\includegraphics[width=\linewidth]{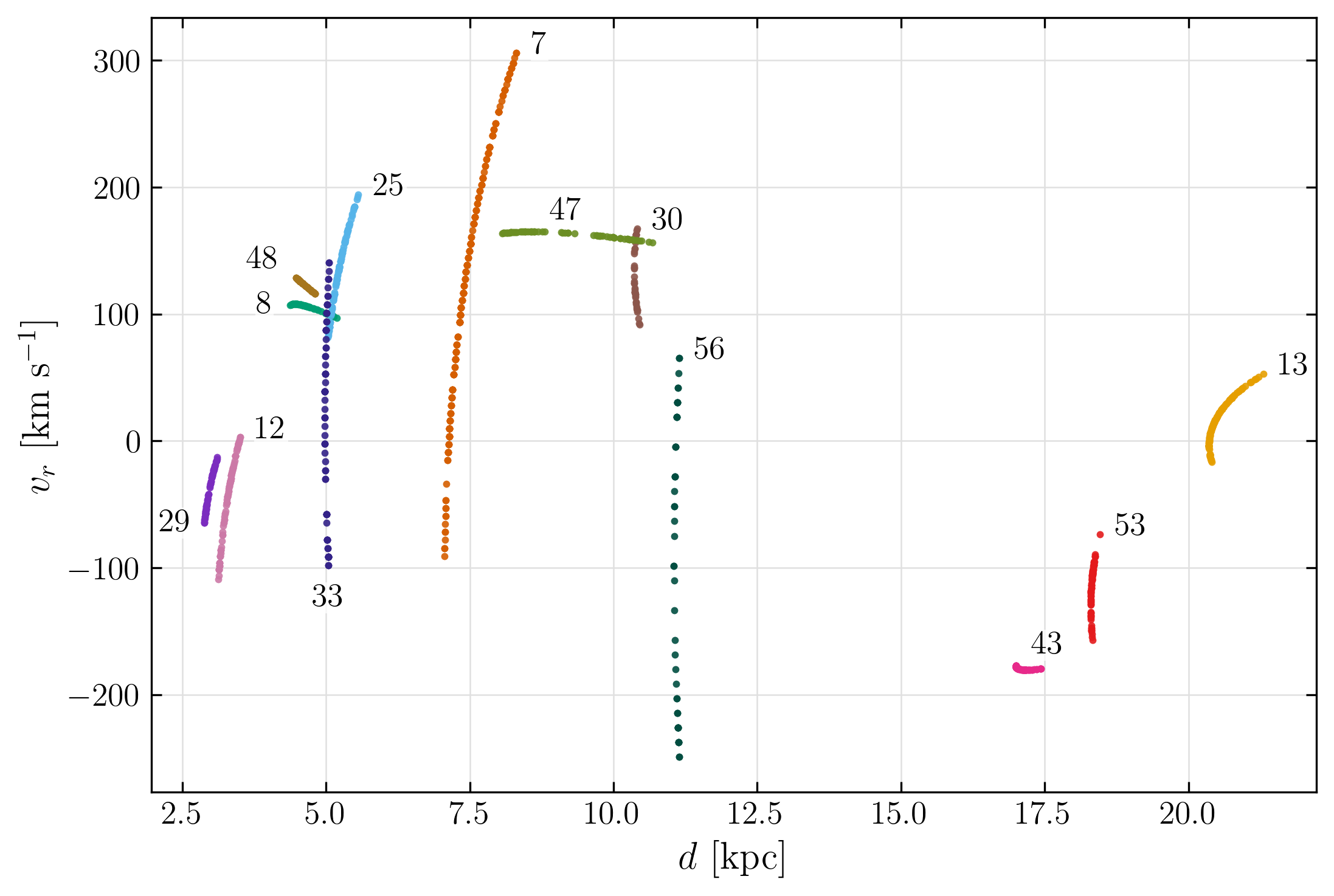}
\caption{\label{fig:candidate_stream_tracks}
Heliocentric distance and radial-velocity tracks predicted by the best-fit orbits for the 13 new stream candidates in our priority sample. Each track is labeled by its VM3-A stream number.
}
\end{figure}

Figure~\ref{fig:candidate_stream_tracks} summarizes the distance and radial-velocity tracks predicted by the adopted best-fit orbits for the 13 new candidates in the priority sample. The following subsections present these candidates individually.

\FloatBarrier

\subsubsection{Stream Candidates 7, 12, 29, \& 56 (Raritan)}
\label{sec:raritan}

\begin{figure}[H]
\centering
\includegraphics[width=\linewidth]{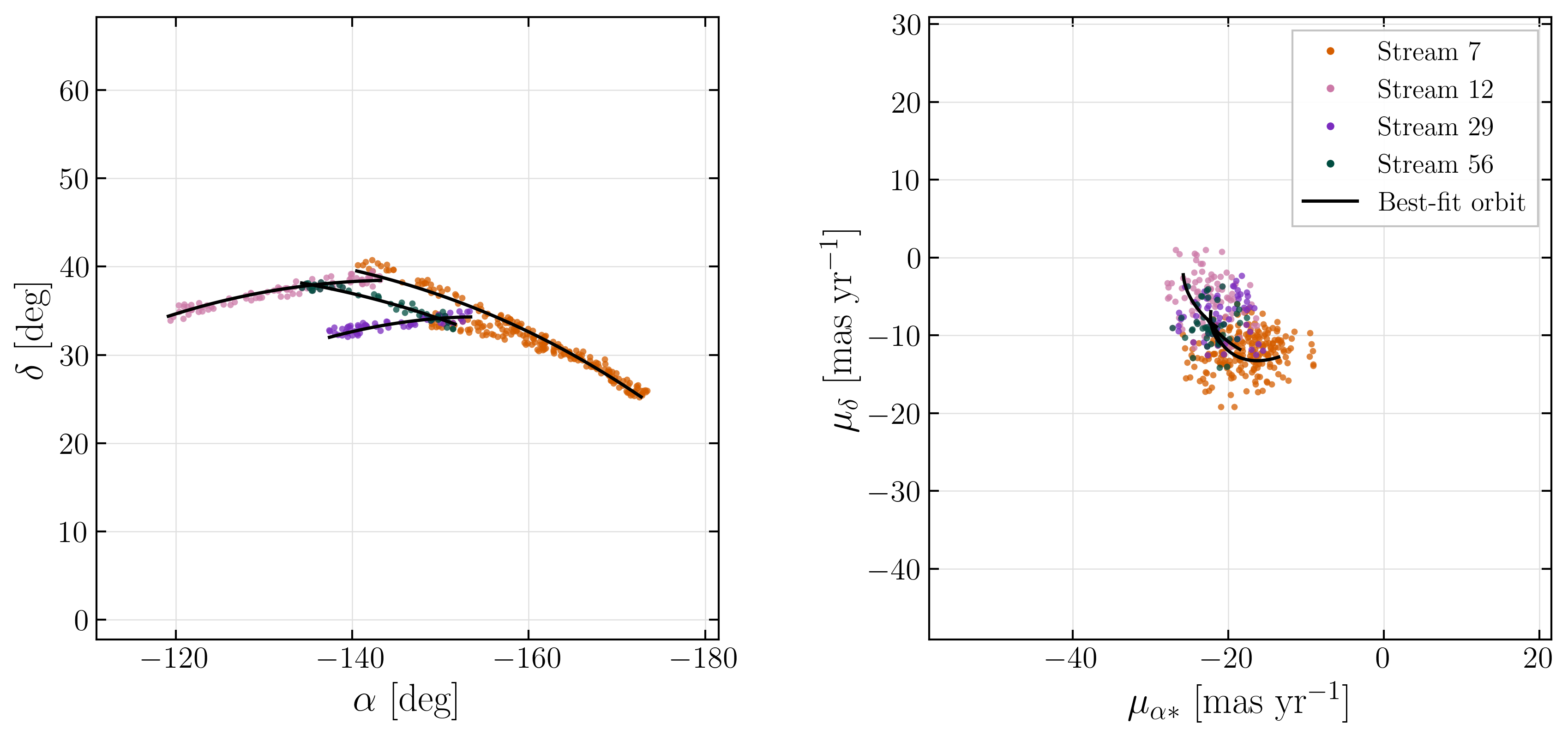}
\caption{\label{fig:raritan} Line stars of VM3-A Candidates 7, 12, 29, and 56 in sky position and proper motion with best-fit orbits overlaid. These four candidates, collectively identified as Raritan in VM3, occupy nearby and partially overlapping regions in both spaces.}
\end{figure}

VM3-A Candidates 7, 12, 29, and 56 were identified in VM3 as components of a single object named Raritan. Candidates 7, 12, and 56 are also recovered by VM3-C, providing additional support for the individual detections. Together with their strong consistency and orbit-fitting metrics, this makes the Raritan group one of the more promising new stream-like structures in our sample. Figure~\ref{fig:raritan} shows the proximity of these four candidates in both sky position and proper motion that informed their clustering in VM3.

The orbit fits for the Raritan components are useful primarily as local phase-space predictions rather than as evidence that all four candidates share a single global orbit. Streams 12 and 29 have bound prograde best-fit orbits in our adopted Milky Way potential. Their predicted distance and radial-velocity ranges are also similar, as shown in Figure~\ref{fig:candidate_stream_tracks}: Candidate 12 predicts distances from $3.13$ to $3.51$ kpc and radial velocities from $-108.98$ to $2.84~\mathrm{km~s^{-1}}$, while Candidate 29 predicts distances from $2.88$ to $3.11$ kpc and radial velocities from $-64.74$ to $-12.54~\mathrm{km~s^{-1}}$. Together with their similar orientations in sky position, visible in Figure~\ref{fig:raritan}, this supports the idea that Candidates 12 and 29 may trace nearby portions of the same structure.

By contrast, the best-fit orbits for Candidates 7 and 56 are unbound in the adopted potential. Their integrations reach very large Galactocentric radii over the full 5 Gyr two-sided integration, extending 2.5 Gyr in each direction. We therefore do not interpret these maximum radii as physical apoapses or treat the corresponding integrations as reliable descriptions of the candidates' long-term dynamics. The fitted tracks can still provide local, model-dependent predictions over the limited angular extent of the observed line stars, but these predictions should be regarded as less reliable than those for the bound candidates. Candidate 7 predicts distances from $7.06$ to $8.31$ kpc and radial velocities from $-90.81$ to $306.00~\mathrm{km~s^{-1}}$, while Candidate 56 predicts distances from $11.05$ to $11.14$ kpc and radial velocities from $-248.83$ to $65.14~\mathrm{km~s^{-1}}$.

\subsubsection{Stream Candidate 8}
\label{sec:candidate8}

VM3-A Candidate 8 is one of the higher-significance new candidates in our sample, with an original stream-level significance of $\sigma_{\mathrm{stream}}=17.34$. It is also recovered by VM3-C, providing additional support for the individual detection. Two of its three constituent PSs satisfy our robustness requirement, with $N_8=6$ and $2$. Although one of the retained PSs is recovered less consistently across reruns, the candidate remains compelling because of its relatively high stream-level significance.

\begin{figure}[H]
\centering
\includegraphics[width=\linewidth]{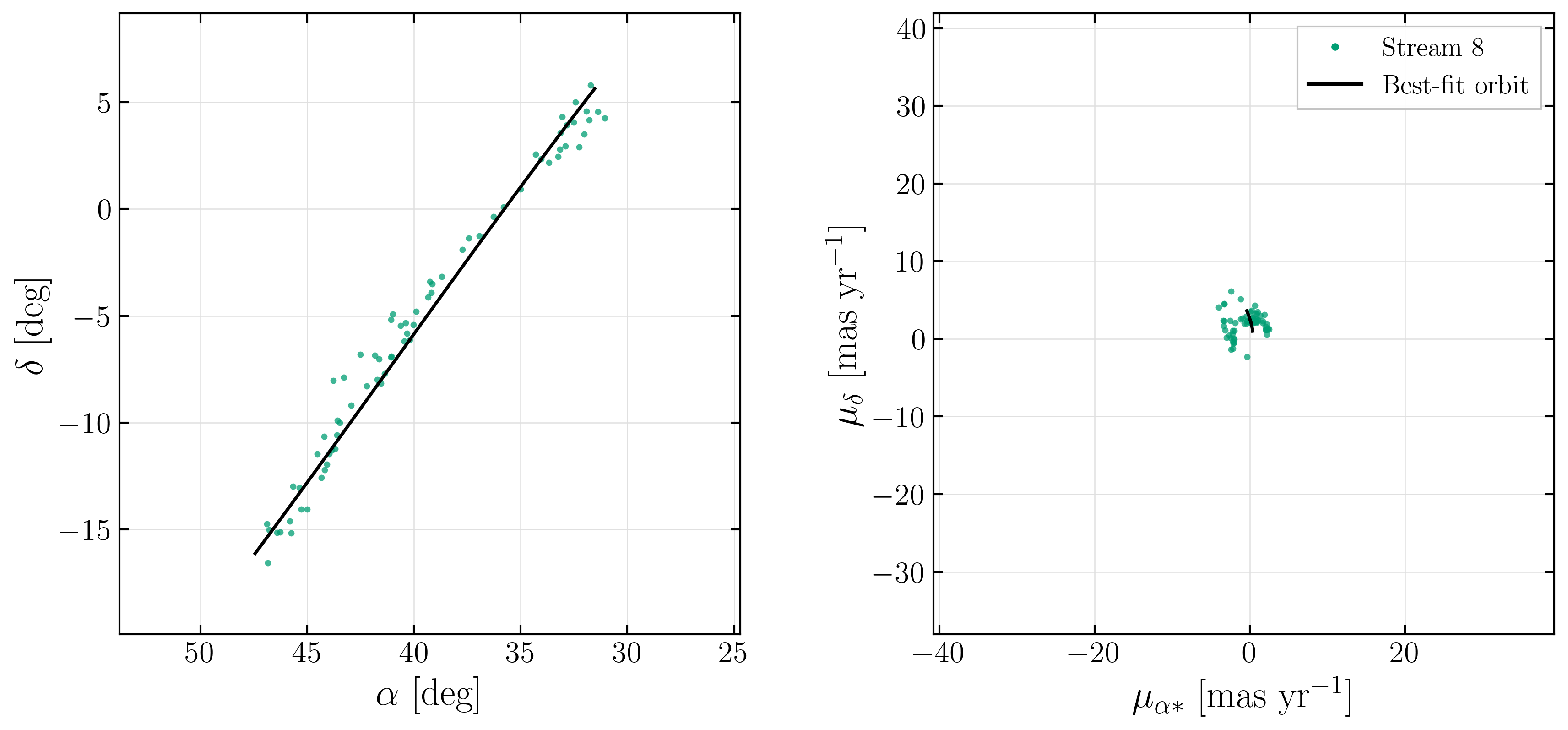}
\caption{\label{fig:stream_8} Line stars of VM3-A Candidate 8 in sky position and proper motion with best-fit orbit overlaid.}
\end{figure}

Its best-fit orbit, shown in Figure~\ref{fig:stream_8}, is bound and retrograde in our adopted Milky Way potential. Along the selected line stars, the orbit predicts a distance range of $4.38$ to $5.18$ kpc and a relatively narrow radial velocity range of $97.17$ to $107.94~\mathrm{km~s^{-1}}$. The narrow radial-velocity prediction makes Candidate 8 a useful target for spectroscopic follow-up.

\subsubsection{Stream Candidates 13 \& 47}
\label{sec:candidate13_47}

VM3-A Candidates 13 and 47 are identified in VM3 as components of the same larger stream candidate. Both candidates are also recovered by VM3-C, providing additional support for the individual detections. Candidate 13 is the more robust of the two, with a stream-level significance of $\sigma_{\mathrm{stream}}=13.86$ and two PSs having $N_8=9$ and $2$. Candidate 47 has a lower significance of $\sigma_{\mathrm{stream}}=9.55$ and consists of a single PS with $N_8=3$. However, the association of Candidate 47 with Candidate 13 in VM3, together with its recovery by VM3-C, makes it more compelling than its consistency score alone would suggest.

The best-fit orbit to Candidate 13 is retrograde and formally but only marginally unbound in our adopted Milky Way potential, with an energy corresponding to an excess velocity of only $\sim25~\mathrm{km~s^{-1}}$. We therefore avoid interpreting its large 5 Gyr maximum radius as a physical apoapsis. Locally, the orbit predicts a distance range from $20.36$ to $21.30$ kpc and a radial velocity range from $-16.64$ to $52.83~\mathrm{km~s^{-1}}$.

\begin{figure}[H]
\centering
\includegraphics[width=\linewidth]{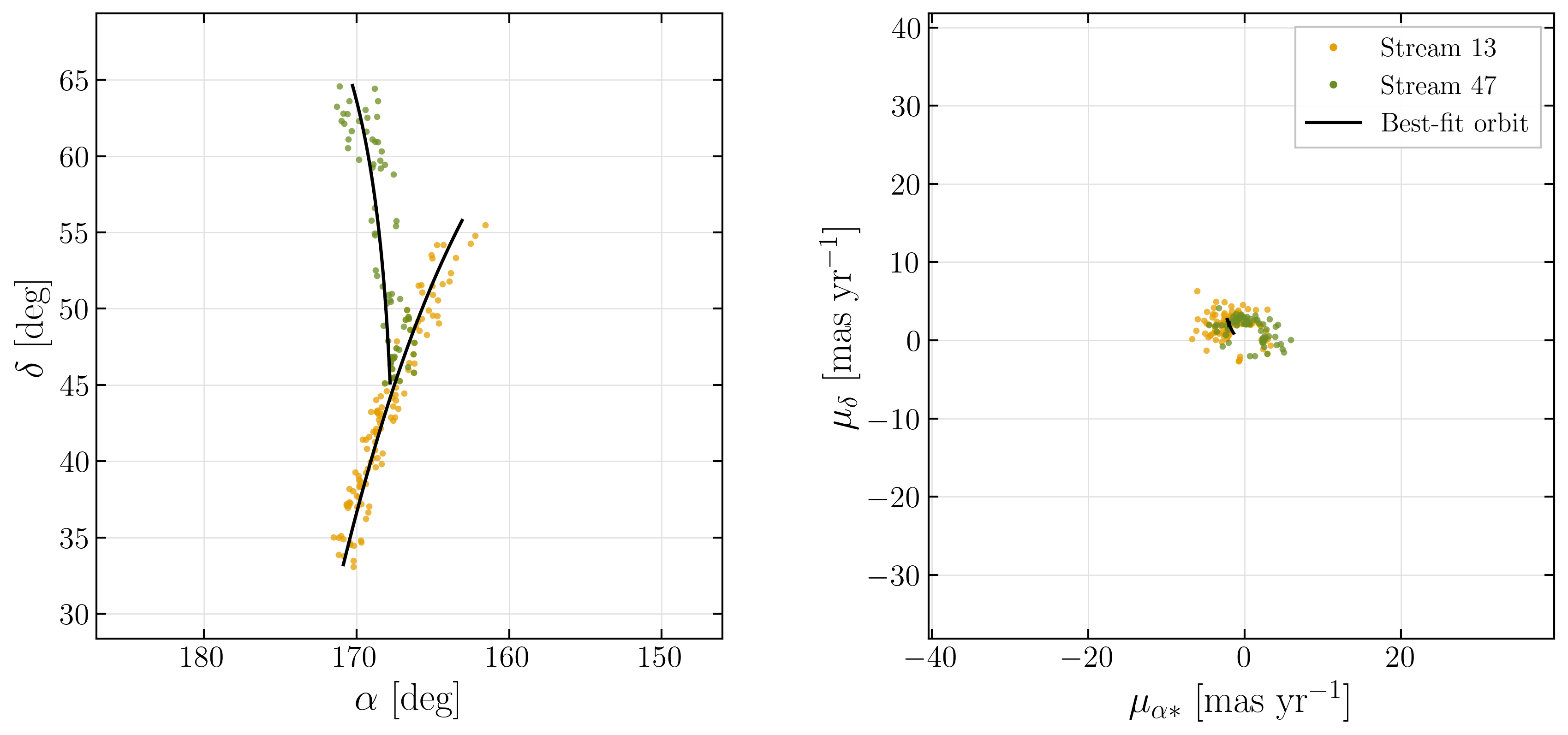}
\caption{\label{fig:streams_13_47} Line stars of VM3-A Candidates 13 and 47 in sky position and proper motion with best-fit orbits overlaid.}
\end{figure}

The best-fit orbit to Candidate 47 is also retrograde, which is notable given its association with Candidate 13 in VM3. Unlike Candidate 13, however, its best-fit orbit is bound in the adopted potential. The orbit predicts a distance range from $8.07$ to $10.67$ kpc and a relatively narrow radial velocity range from $156.48$ to $165.07~\mathrm{km~s^{-1}}$. The shared retrograde orbital sense is consistent with the possibility that Candidates 13 and 47 are related, although their substantially different distance and radial-velocity predictions indicate that this association should still be tested observationally. Figure~\ref{fig:streams_13_47} shows the line stars and separate best-fit orbits for both candidates in sky position and proper motion.

\subsubsection{Stream Candidate 30}
\label{sec:candidate30}

VM3-A Candidate 30 has a stream-level significance of $\sigma_{\mathrm{stream}}=10.44$ and is also recovered by VM3-C. It consists of a single PS with $N_8=8$, indicating that the detection is relatively stable across retrainings.

\begin{figure}[ht!]
\centering
\includegraphics[width=\linewidth]{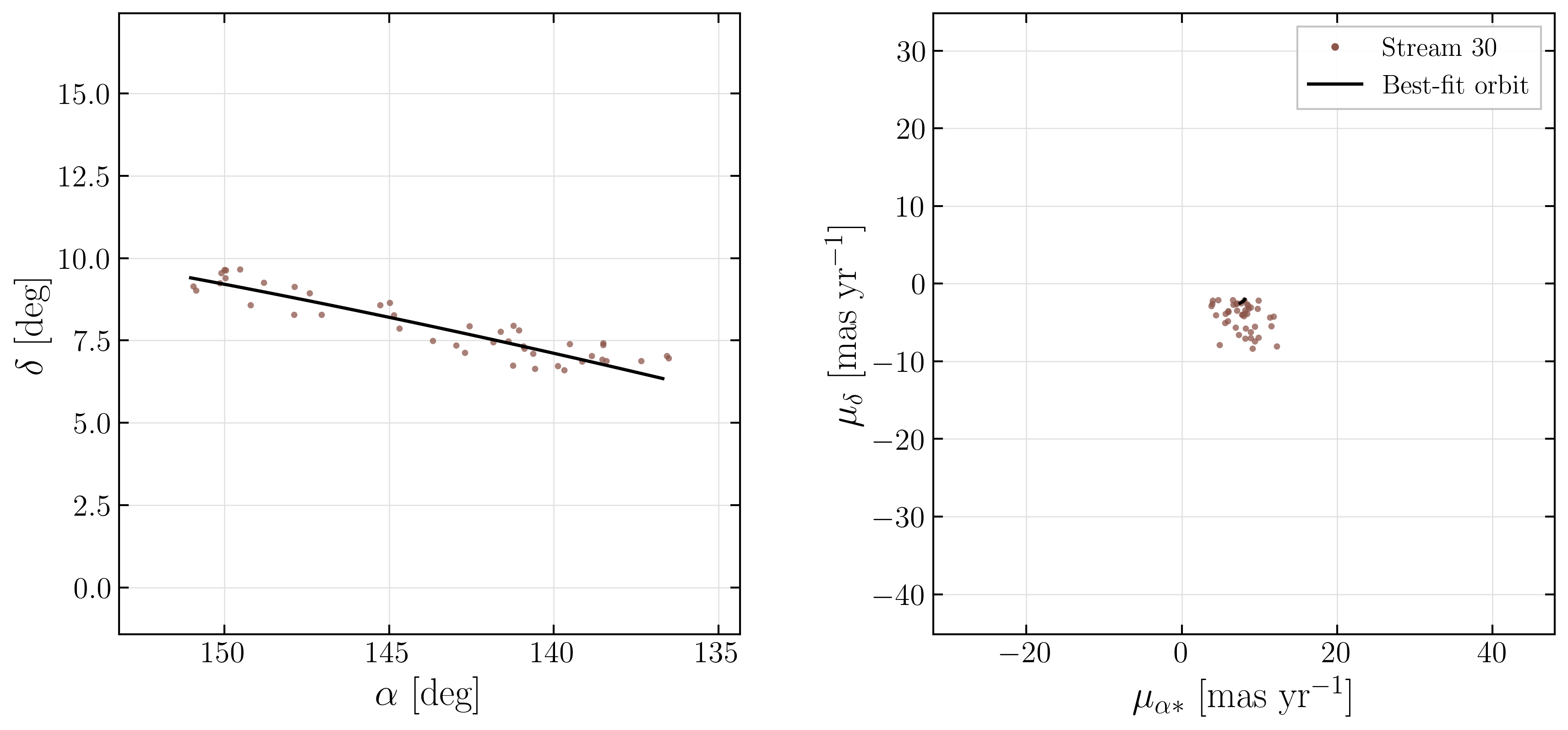}
\caption{\label{fig:stream_30} Line stars of VM3-A Candidate 30 in sky position and proper motion with best-fit orbit overlaid.}
\end{figure}

Its best-fit orbit, shown in Figure~\ref{fig:stream_30}, is bound and prograde in our adopted Milky Way potential, with $\chi^2_\nu=1.278$, making it one of the better orbit fits among the new candidates. Along the observed line stars, the orbit predicts a very narrow distance range from $10.35$ to $10.45$ kpc, while the radial velocity varies from $91.63$ to $167.24~\mathrm{km~s^{-1}}$. The sharply constrained distance prediction makes Candidate 30 a promising target for follow-up.

\subsubsection{Stream Candidate 33}
\label{sec:candidate33}

VM3-A Candidate 33 has a relatively modest stream-level significance of $\sigma_{\mathrm{stream}}=10.18$, but its single constituent PS is recovered consistently across retrainings with $N_8=8$. This stability supports its inclusion in the curated candidate list.

\begin{figure}[H]
\centering
\includegraphics[width=\linewidth]{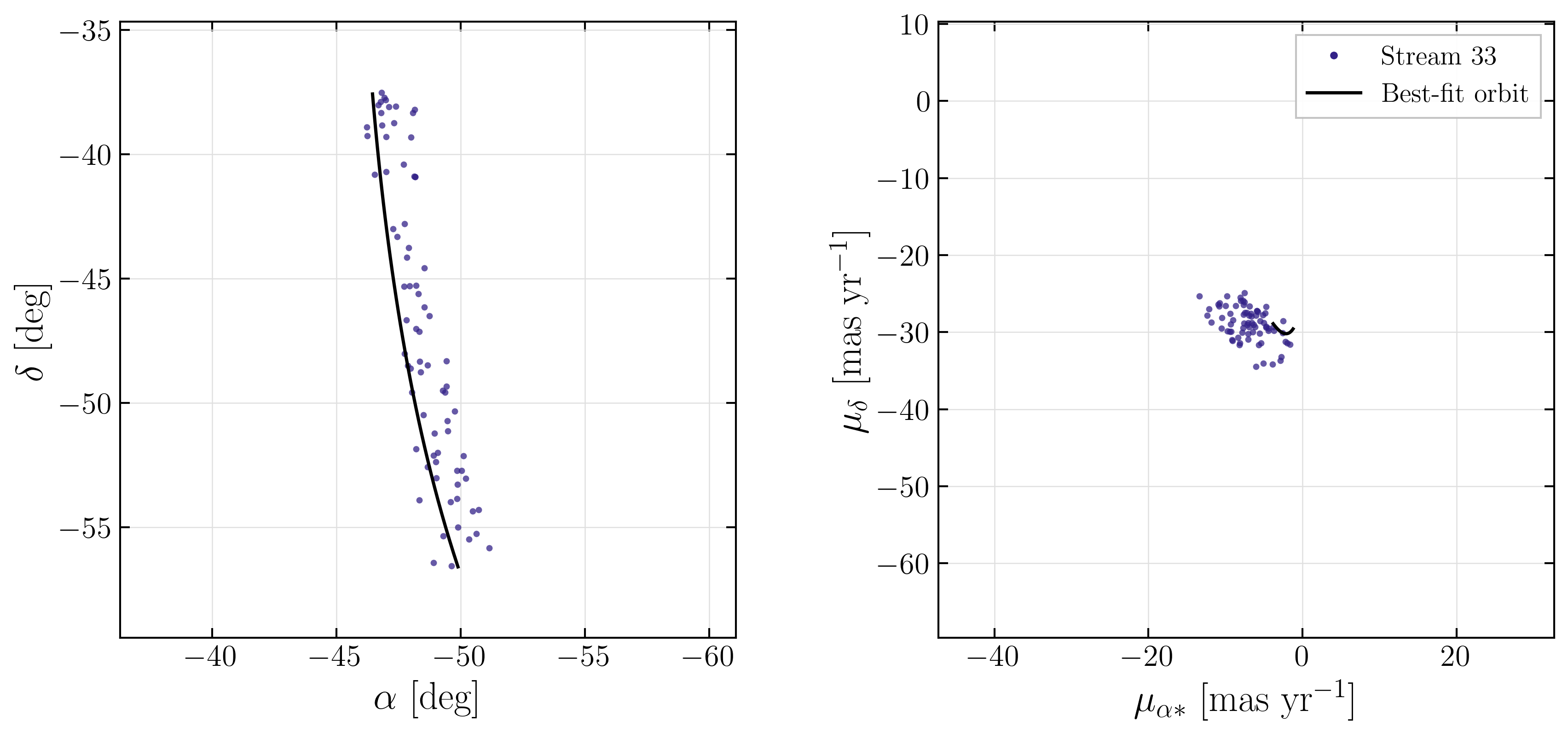}
\caption{\label{fig:stream_33} Line stars of VM3-A Candidate 33 in sky position and proper motion with best-fit orbit overlaid.}
\end{figure}

Its best-fit orbit, shown in Figure~\ref{fig:stream_33}, is bound and prograde in our adopted Milky Way potential, although the fit is somewhat less clean than for several of the stronger candidates in our sample. Along the observed line stars, the orbit predicts a narrow distance range from $4.98$ to $5.05$ kpc, but a much broader radial velocity range from $-98.27$ to $140.67~\mathrm{km~s^{-1}}$. This makes Candidate 33 an interesting target for spectroscopic follow-up, though the broader radial-velocity prediction may make confirmation less straightforward.

\subsubsection{Stream Candidate 25}
\label{sec:candidate25}

VM3-A Candidate 25 consists of two PSs, only one of which satisfies our robustness requirement, with $N_8=4$. Although Candidate 25 is not recovered as consistently across reruns as the strongest candidates in our sample, it has one of the better orbit fits among the new candidates. This candidate is one of two (along with Candidate 53) whose significance is initially greater than the detection threshold of 8.86 but falls below it after removing PSs that do not satisfy $N_8>1$. Candidate 25's significance decreases from 11.60 to 8.11 after the removal of its less robust PS. We do not exclude the candidate on this basis alone: the PS-level robustness requirement $N_8>1$ excludes every \textit{Gaia-Mock} PS, while the stream-level significance threshold of 8.86 was calibrated for the original unpruned candidates and is therefore not applicable to a significance recomputed after PS removal.

\begin{figure}[H]
\centering
\includegraphics[width=\linewidth]{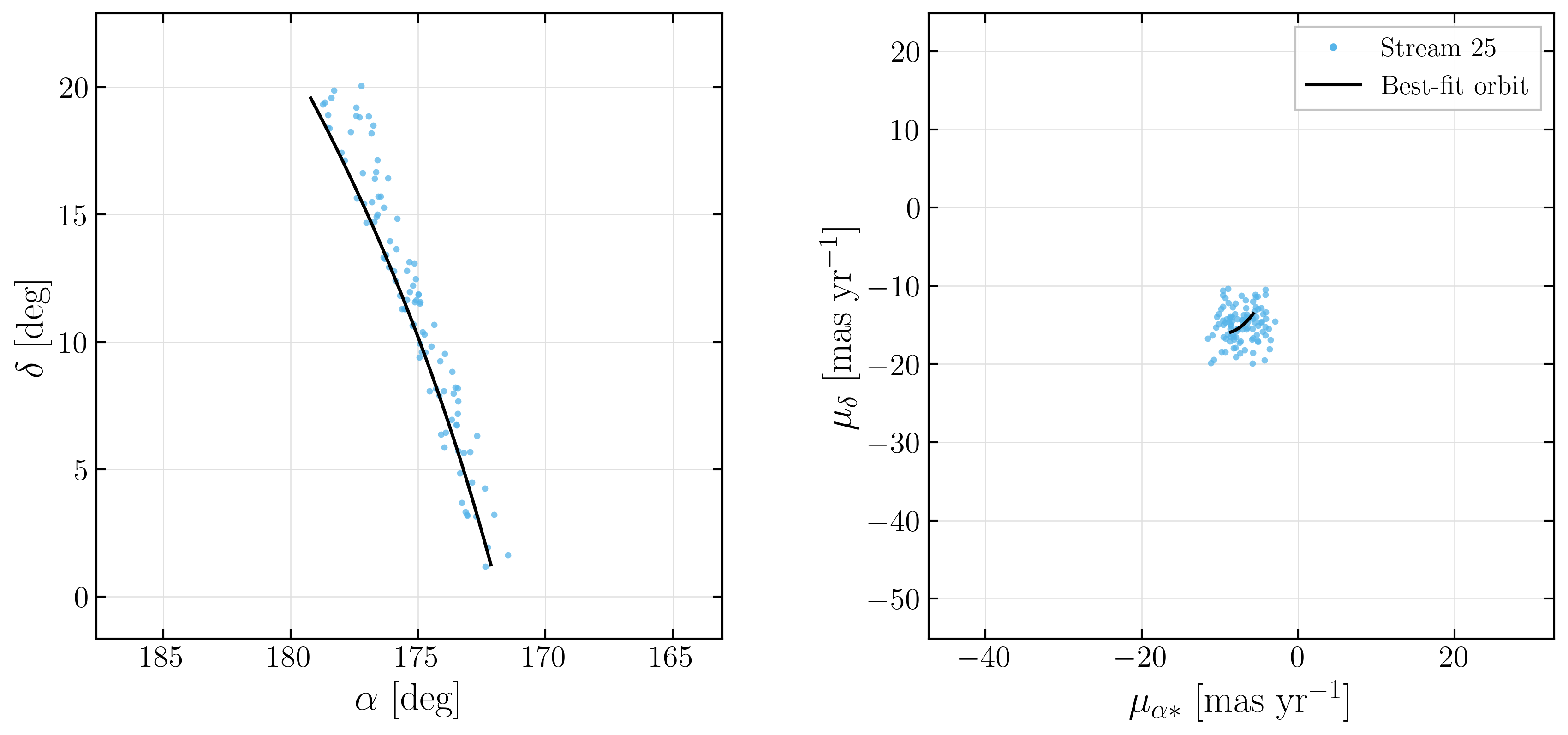}
\caption{\label{fig:stream_25} Line stars of VM3-A Candidate 25 in sky position and proper motion with best-fit orbit overlaid.}
\end{figure}

Stream 25 lies near the Raritan group and may be associated with the same larger structure, as noted in VM3, although there is a noticeable gap between Candidate 25 and the other Raritan components in the clustering. Its best-fit orbit, shown in Figure~\ref{fig:stream_25}, is bound and prograde in our adopted Milky Way potential. The orbit predicts a distance range from $5.03$ to $5.56$ kpc and a radial velocity range from $81.66$ to $194.50~\mathrm{km~s^{-1}}$. If Candidate 25 is physically associated with Raritan, it may trace a dynamically distinct or more separated portion of the same larger structure.

\subsubsection{Stream Candidate 43}
\label{sec:candidate43}

VM3-A Candidate 43 has a stream-level significance of $\sigma_{\mathrm{stream}}=9.74$ and consists of a single PS with $N_8=4$, indicating moderate rerun consistency. It is also recovered by VM3-C, providing additional support for the individual detection.

\begin{figure}[H]
\centering
\includegraphics[width=\linewidth]{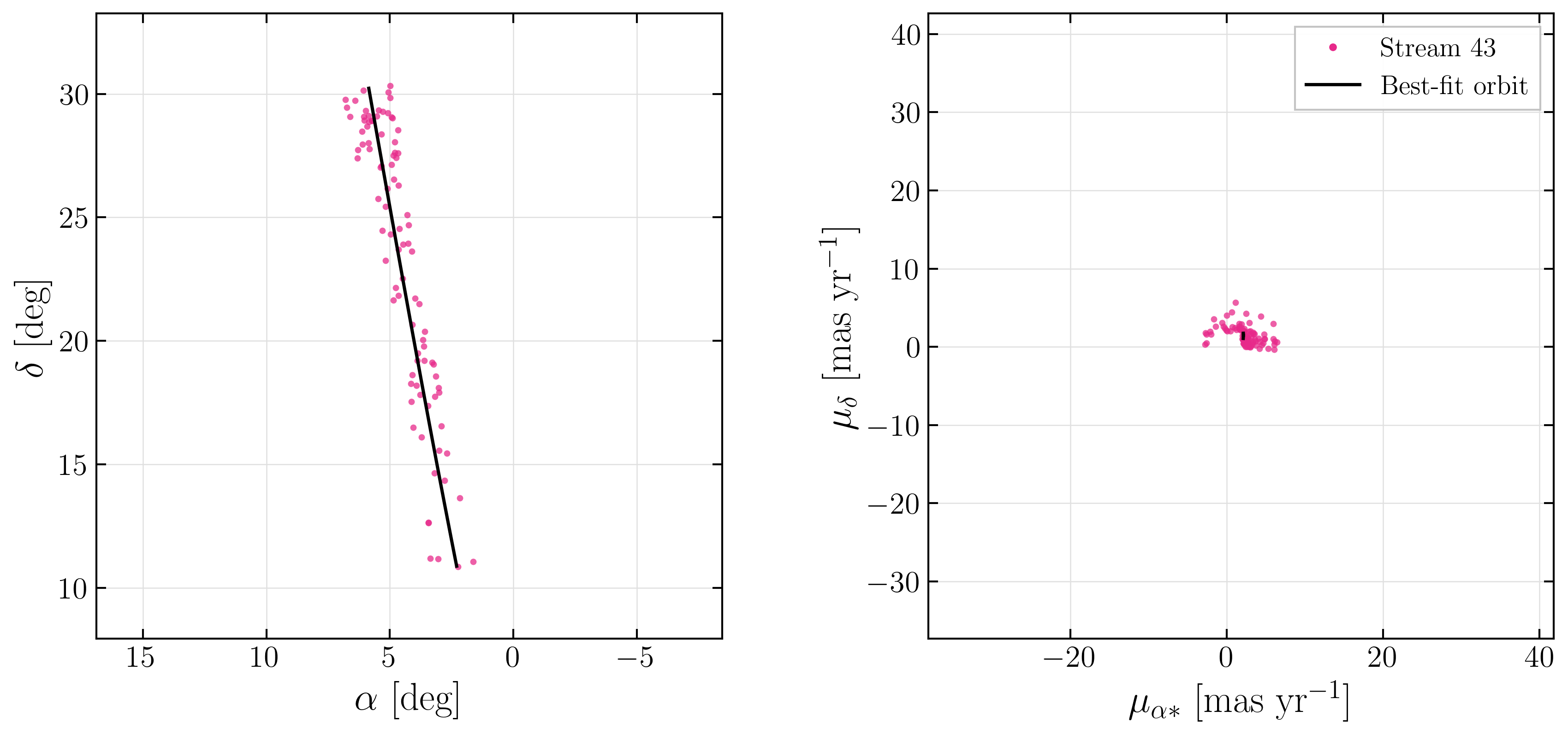}
\caption{\label{fig:streams_43} Line stars of VM3-A Candidate 43 in sky position and proper motion with best-fit orbit overlaid.}
\end{figure}

Its best-fit orbit, shown in Figure~\ref{fig:streams_43}, is bound and prograde in our adopted Milky Way potential. Its normalized orbit score of $\chi^2_\nu=4.087$ indicates a less clean fit than for several of the stronger candidates in our sample. The orbit predicts a narrow distance range from $17.00$ to $17.44$ kpc and an especially narrow radial velocity range from $-180.51$ to $-177.09~\mathrm{km~s^{-1}}$. These tightly constrained predictions make Candidate 43 a particularly interesting target for spectroscopic follow-up.

\subsubsection{Stream Candidate 48}
\label{sec:candidate48}

VM3-A Candidate 48 has a significance of $\sigma_{\mathrm{stream}}=9.54$ and consists of a single PS with $N_8=2$. It therefore satisfies our adopted robustness requirement, although it is recovered less consistently than any of the other new candidates in our priority sample. Its best-fit orbit has $\chi^2_\nu=1.509$, providing additional support for its stream-like morphology. Candidate 48 is not independently recovered by VM3-C.

\begin{figure}[ht!]
\centering
\includegraphics[width=\linewidth]
{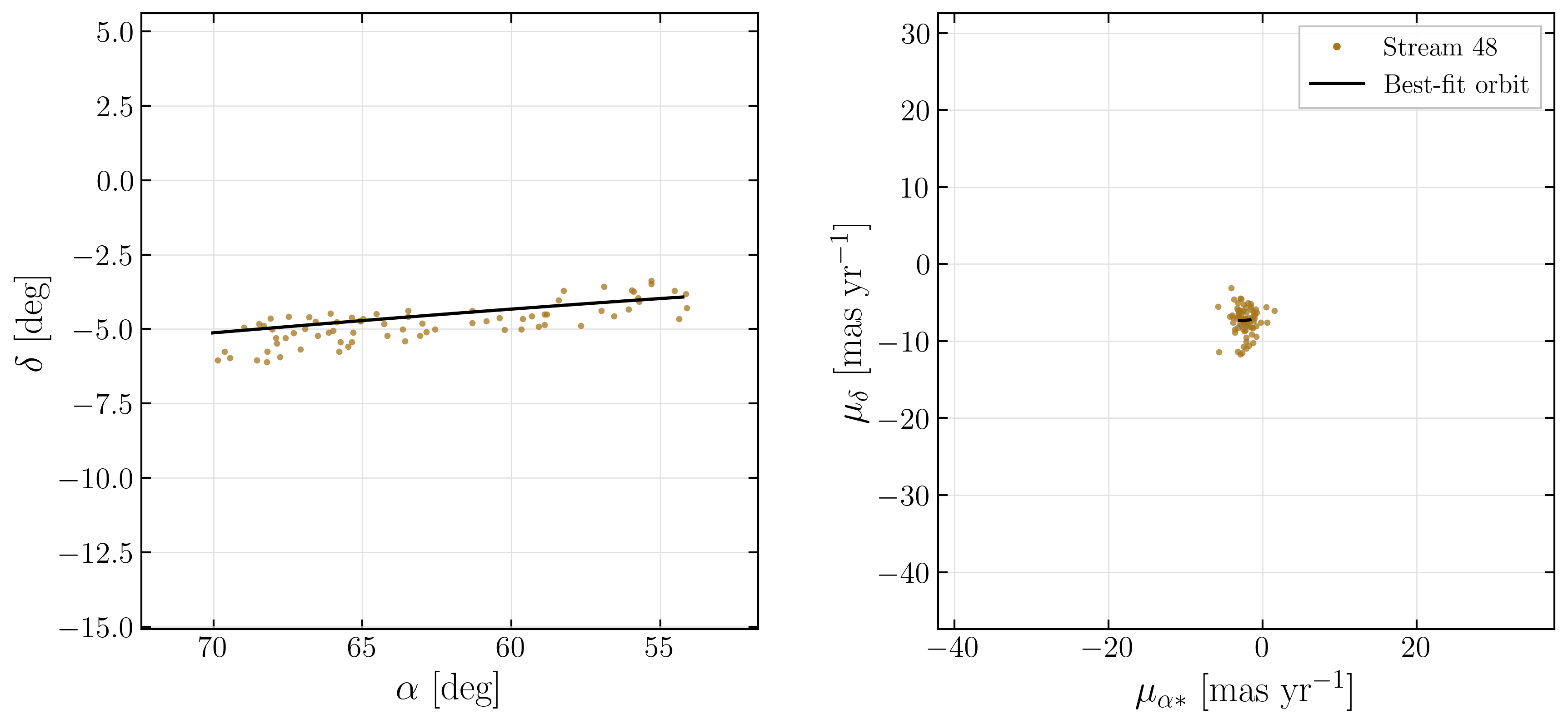}
\caption{\label{fig:stream48}
Line stars of VM3-A Candidate 48 in sky position and proper motion, with the best-fit orbit overlaid.}
\end{figure}

Its best-fit orbit, shown in Figure~\ref{fig:stream48}, is bound and retrograde, with the smallest eccentricity among the best-fit orbits to any of our final candidates at $e=0.04$. Along the observed line stars, the orbit predicts distances from $4.48$ to $4.81$ kpc and a relatively narrow radial-velocity range from $115.98$ to $128.70~\mathrm{km~s^{-1}}$. This compact prediction makes Candidate 48 a useful target for spectroscopic follow-up, although its lower rerun consistency means that observational confirmation is particularly important.

\subsubsection{Stream Candidate 53}
\label{sec:candidate53}

VM3-A Candidate 53 has an original stream-level significance of $\sigma_{\mathrm{stream}}=9.47$ and is also recovered as VM3-C Candidate 27. Of its three constituent PSs, only one survives our robustness cut, with $N_8=3$. Recomputing the stream significance using only this PS gives $\sigma_{\mathrm{stream}}=8.44$, below the original $\sigma_{\mathrm{stream}}>8.86$ threshold. Candidate 53 should therefore be regarded as one of the less secure candidates in the priority sample, although its independent recovery by VM3-C and its strong orbit fit provide additional reasons to retain it for follow-up. As we note in Section~\ref{sec:candidate25}, the drop in stream significance below the original threshold of 8.86 is not reason enough to exclude the candidate given that the same robustness criterion used to remove its less consistent PSs excludes every \textit{Gaia-Mock} PS entirely. 

\begin{figure}[H]
\centering
\includegraphics[width=\linewidth]
{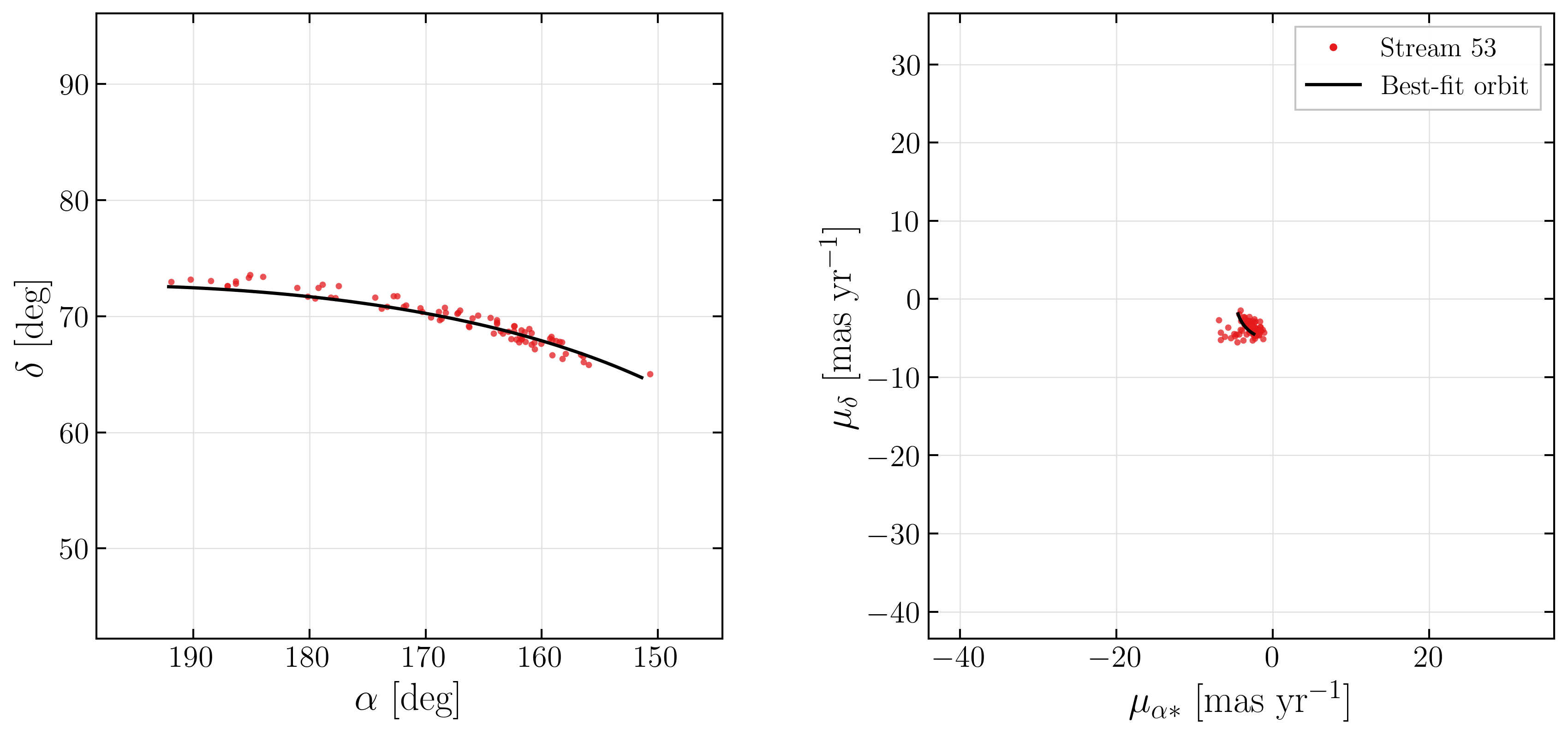}
\caption{\label{fig:stream53}
Line stars of VM3-A Candidate 53 in sky position and proper motion, with the best-fit orbit overlaid.}
\end{figure}

Its best-fit orbit, shown in Figure~\ref{fig:stream53}, has $\chi^2_\nu=0.817$ and is the only orbit with $\chi^2_\nu<1$ among the new candidates considered here. It is a bound, prograde orbit that predicts a narrow distance range from $18.30$ to $18.45$ kpc and radial velocities from $-157.02$ to $-73.75~\mathrm{km~s^{-1}}$ along the observed line stars. The favorable orbit fit and independent \mbox{VM3-C} detection make Candidate 53 a worthwhile spectroscopic target, despite the reduction in significance after removing its less robust PSs.

\subsection{Additional Robustness-Selected Candidates}
\label{sec:additional_candidates}

\begin{figure}[H]
    \centering
    \begin{subfigure}[t]{0.49\textwidth}
    \centering
    \includegraphics[width=\textwidth]
    {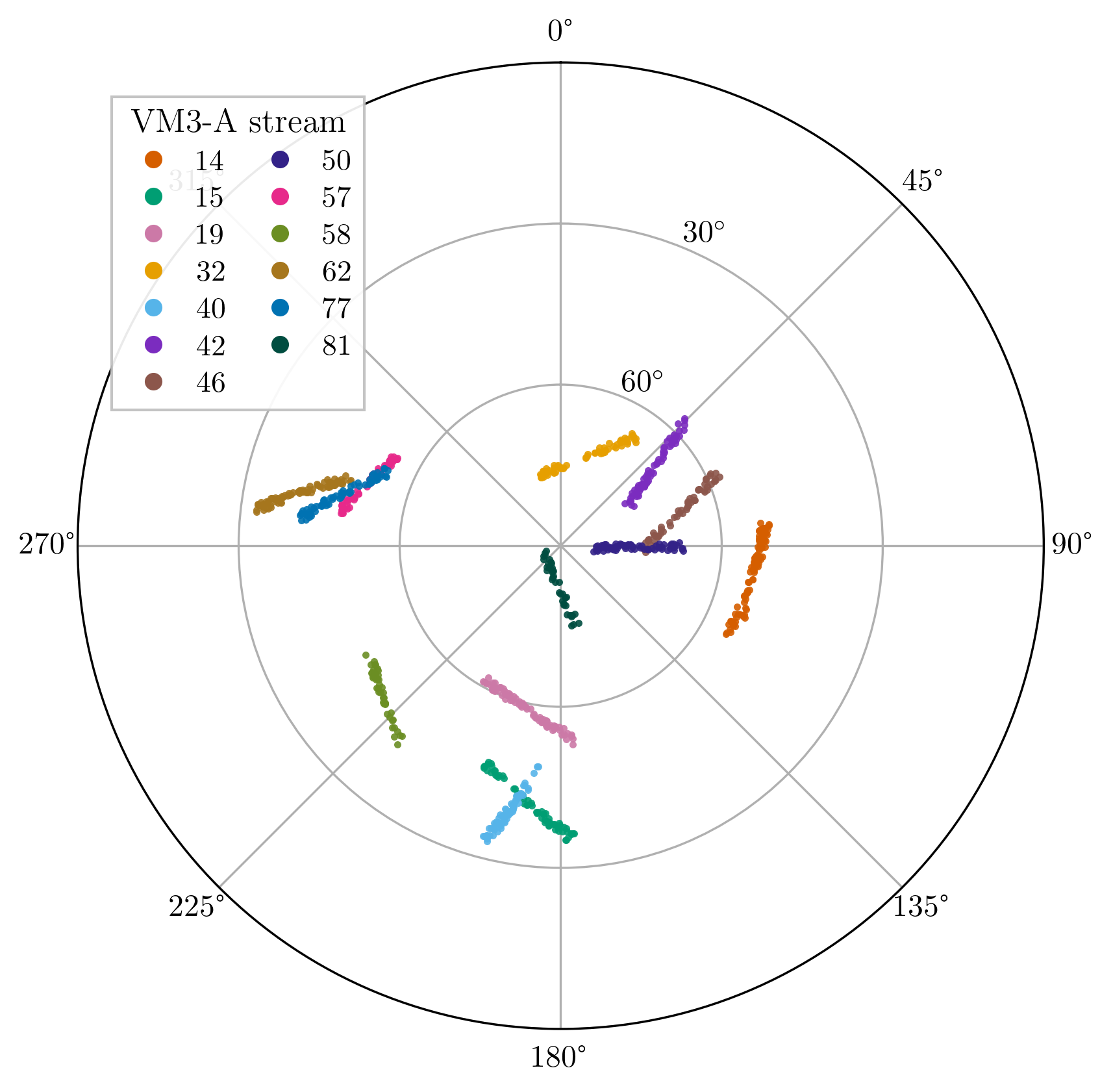}
    \end{subfigure}
    \hfill
    \begin{subfigure}[t]{0.49\textwidth}
    \centering
    \includegraphics[width=\textwidth]
    {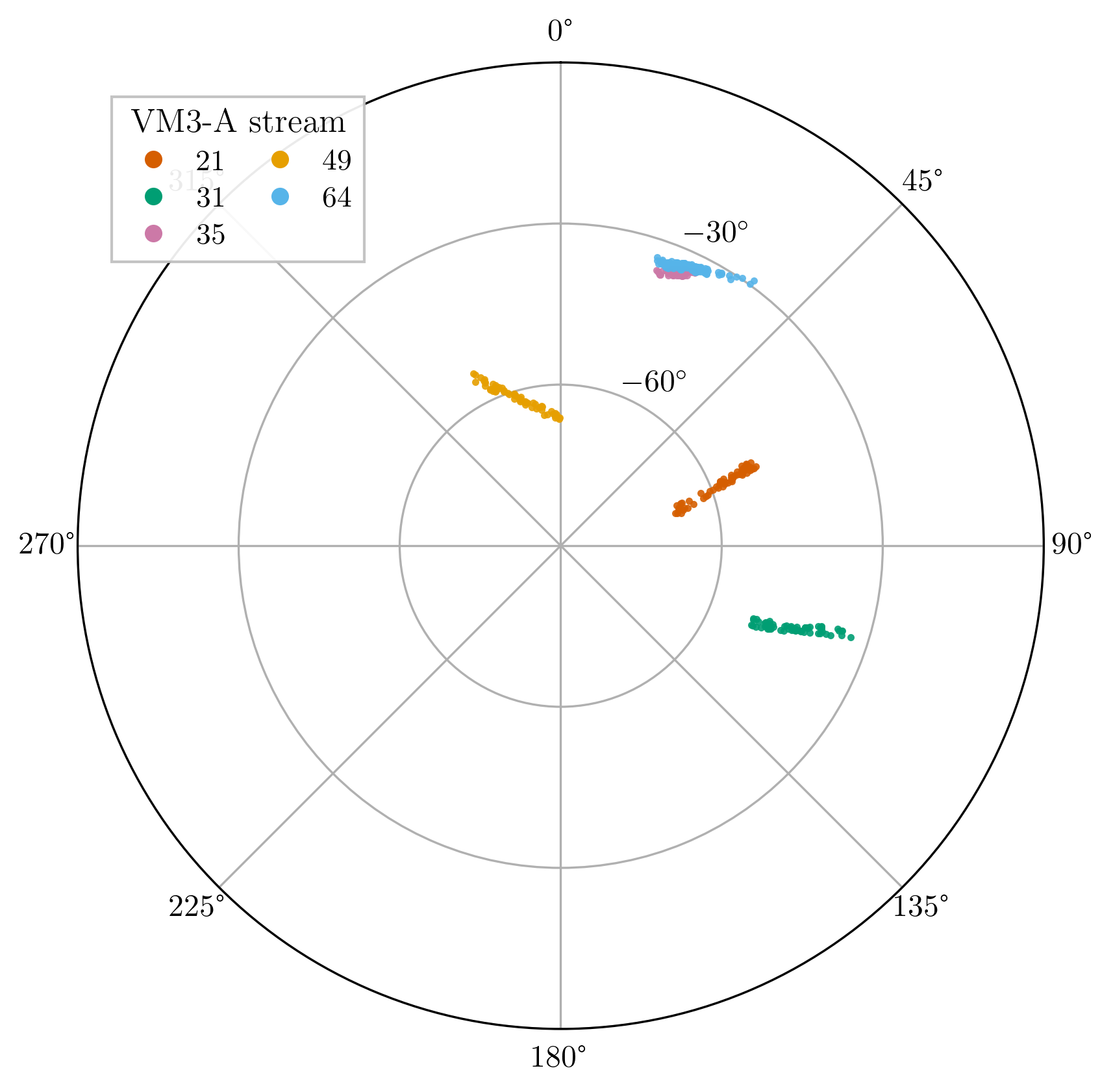}
    \end{subfigure}
    \caption{\label{fig:additional_candidate_map}
    Galactic sky distribution of the 18 additional VM3-A candidates that satisfy the stream-significance and PS-robustness requirements but are not included in the priority sample. Each candidate is color-coded and labeled by its VM3-A candidate number. All 18 candidates were analyzed using the orbit-fitting procedure described in Section~\ref{sec:fittingalg}. Left: northern Galactic hemisphere. Right: southern Galactic hemisphere.}
\end{figure}

The remaining 18 candidates satisfy the stream-significance and PS-robustness requirements but are not included in the priority sample because their orbit-fitting results do not jointly meet our qualitative alignment, numerical goodness-of-fit, and physical-plausibility criteria. This does not imply that they are false detections. A poor orbit fit may result from a real structure that does not closely trace a single orbit, contaminated line-star membership, or limitations of the adopted Galactic potential. Their detection and robustness properties are summarized in Table~\ref{tab:additional_candidates}, and their sky distribution is shown in Figure~\ref{fig:additional_candidate_map}. Together, these 18 candidates and the 26 candidates in the priority sample constitute the full catalog of 44 robustness-selected candidates reported in this work.

Candidate 14 is a notable borderline case. After repeating the optimization over all of its line stars, we obtain a visually satisfactory orbit fit with $\chi^2_\nu=1.973$. However, its optimized seed distance is $2.13~\mathrm{kpc}$, and the fitted orbit predicts distances of approximately $2.13$--$2.50~\mathrm{kpc}$ along the candidate. We therefore retain Candidate 14 in the additional catalog because its fitted distance falls just outside the range adopted for the priority sample, rather than because of poor orbit alignment.


\begin{table}[ht!]
\centering
\scriptsize
\setlength{\tabcolsep}{5pt}
\renewcommand{\arraystretch}{1.05}

\resizebox{0.7\textwidth}{!}{%
\begin{tabular}{|c|c|c|c|c|}
\hline
\multirow{2}{*}{\textbf{VM3-A}} &
\multirow{2}{*}{\textbf{VM3-C}} &
\multirow{2}{*}{\textbf{PSs kept}} &
$\boldsymbol{\sigma_{\mathrm{stream}}}$ &
\multirow{2}{*}{$\boldsymbol{N_8}$} \\
&&&
\textbf{before $\rightarrow$ after} &
\\
\hline

14 & -- & 2/2 &
$13.72\rightarrow13.72$ & $9,9$ \\
\hline
15 & -- & 1/2 &
$13.52\rightarrow9.83$ & $7$ \\
\hline
19 & 21 & 1/2 &
$12.52\rightarrow9.02$ & $3$ \\
\hline
21 & 93 & 1/2 &
$12.44\rightarrow9.20$ & $5$ \\
\hline
31 & -- & 1/1 &
$10.34\rightarrow10.34$ & $8$ \\
\hline
32 & -- & 1/1 &
$10.21\rightarrow10.21$ & $3$ \\
\hline
35 & -- & 1/1 &
$10.12\rightarrow10.12$ & $4$ \\
\hline
40 & 29 & 1/1 &
$9.76\rightarrow9.76$ & $3$ \\
\hline
42 (Raritan) & -- & 1/1 &
$9.76\rightarrow9.76$ & $6$ \\
\hline
46 (Raritan) & -- & 1/1 &
$9.55\rightarrow9.55$ & $6$ \\
\hline
49 & -- & 1/1 &
$9.51\rightarrow9.51$ & $3$ \\
\hline
50 (Raritan) & 59 & 1/1 &
$9.49\rightarrow9.49$ & $2$ \\
\hline
57 & -- & 1/1 &
$9.32\rightarrow9.32$ & $8$ \\
\hline
58 & -- & 1/1 &
$9.31\rightarrow9.31$ & $4$ \\
\hline
62 (Passaic) & 32 & 1/1 &
$9.23\rightarrow9.23$ & $7$ \\
\hline
64 & -- & 1/1 &
$9.19\rightarrow9.19$ & $4$ \\
\hline
77 (Passaic) & 17 & 1/1 &
$8.99\rightarrow8.99$ & $5$ \\
\hline
81 & -- & 1/1 &
$8.94\rightarrow8.94$ & $4$ \\
\hline
\end{tabular}%
}

\caption{\label{tab:additional_candidates}
Detection and robustness properties of the 18 additional VM3-A candidates that satisfy the stream-significance and PS-robustness requirements but are not included in the priority sample. The ``PSs kept'' column gives the fraction of constituent PSs retained after imposing $N_8>1$. The two significance values give the original stream-level significance and the value recomputed in quadrature using only the retained PSs. These candidates remain part of the broader robustness-selected catalog, but their orbit-fitting results do not jointly satisfy the qualitative alignment, numerical goodness-of-fit, and physical-plausibility criteria used to define the priority sample.
}
\end{table}
\clearpage
\flushbottom


\FloatBarrier

\section{Conclusions}

We introduce two complementary tests designed to improve the purity of the VM3-A stellar-stream candidate catalog. First, we measure the robustness of each PS across nine independent retrainings of the \textsc{ANODE} density estimators. We define the consistency metric $N_8$ as the number of reruns in which a PS is recovered with significance greater than 8. Requiring candidates to have an original stream-level significance $\sigma_{\mathrm{stream}}>8.86$ and at least one PS with $N_8>1$ reduces the original set of 202 VM3-A candidates to 44. These cuts remove every candidate found in the smooth \textit{Gaia-Mock} dataset while retaining all 13 candidates associated with previously known streams. Applying the robustness requirement at the PS level also allows inconsistent portions of otherwise promising candidates to be removed without discarding the entire structure.

Second, we develop an orbit-fitting algorithm that tests whether each candidate is consistent with motion through an assumed Milky Way gravitational potential. Because most \textit{Gaia} DR2 stars lack measured distances and radial velocities, we fix the angular position and proper motion of a seed star and optimize its two missing phase-space coordinates. This provides a test that is independent of the VM detection procedure, which does not use a Galactic potential. Of the 44 candidates that pass the significance and robustness cuts, 26 produce sufficiently good orbit solutions and form our priority sample. These include all 13 associated with previously known streams and 13 new candidates.

We present these 13 new candidates as targets for follow-up observations based on their significance, rerun consistency, orbit-fit quality, and relationships to candidates independently recovered by VM3-C. Several appear to form larger structures: Candidates 7, 12, 29, and 56 are associated with Raritan, while Candidates 13 and 47 may trace different portions of another common object. The fitted orbits provide testable predictions for the distances and radial velocities of their constituent line stars. Comparisons with previously known streams show broad agreement with available \textsc{Streamfinder} distance estimates and radial-velocity measurements in many cases, while independent spectroscopic measurements for GD-1 provide an additional validation of the predicted radial-velocity track.

These orbit solutions should not by themselves be interpreted as confirmations of the candidates. The fits use only four observed phase-space coordinates, depend on the adopted Galactic potential, and assume that each candidate locally follows a single orbit. These limitations are especially important for candidates whose optimized solutions are formally unbound, for which the fitted tracks should be treated only as local, model-dependent predictions. Spectroscopic follow-up remains necessary to test whether the candidate stars have coherent radial velocities and chemical abundances and therefore belong to common physical structures. Such observations would provide the most direct test of the candidates presented here and, if they are confirmed, would increase the sample of stellar streams available for studies of the Milky Way's merger history, gravitational potential, and dark matter halo substructure.

\acknowledgments
\enlargethispage{2\baselineskip}

This work was supported by the DOE under grant number DE-SC0010008. AH further acknowledges funding via the SciFM consortium (05D25GU4) funded by the German Federal Ministry of Research, Technology, and Space (BMFTR) in the ErUM-Data action plan, as well as support from the Deutsche Forschungsgemeinschaft (DFG, German Research Foundation) under the German Excellence Initiative -- EXC 2121 Quantum Universe -- 390833306.

This work has made use of data from the European Space Agency (ESA) mission
{\it Gaia} (\url{https://www.cosmos.esa.int/gaia}), processed by the {\it Gaia}
Data Processing and Analysis Consortium (DPAC,
\url{https://www.cosmos.esa.int/web/gaia/dpac/consortium}). Funding for the DPAC
has been provided by national institutions, in particular the institutions
participating in the {\it Gaia} Multilateral Agreement.

Guoshoujing Telescope (the Large Sky Area Multi-Object Fiber Spectroscopic Telescope LAMOST) is a National Major Scientific Project built by the Chinese Academy of Sciences. Funding for the project has been provided by the National Development and Reform Commission. LAMOST is operated and managed by the National Astronomical Observatories, Chinese Academy of Sciences.

This research used data obtained with the Dark Energy Spectroscopic Instrument (DESI). DESI construction and operations is managed by the Lawrence Berkeley National Laboratory. This material is based upon work supported by the U.S. Department of Energy, Office of Science, Office of High-Energy Physics, under Contract No. DE–AC02–05CH11231, and by the National Energy Research Scientific Computing Center, a DOE Office of Science User Facility under the same contract. Additional support for DESI was provided by the U.S. National Science Foundation (NSF), Division of Astronomical Sciences under Contract No. AST-0950945 to the NSF’s National Optical-Infrared Astronomy Research Laboratory; the Science and Technology Facilities Council of the United Kingdom; the Gordon and Betty Moore Foundation; the Heising-Simons Foundation; the French Alternative Energies and Atomic Energy Commission (CEA); the National Council of Humanities, Science and Technology of Mexico (CONAHCYT); the Ministry of Science and Innovation of Spain (MICINN), and by the DESI Member Institutions: www.desi.lbl.gov/collaborating-institutions. The DESI collaboration is honored to be permitted to conduct scientific research on I’oligam Du’ag (Kitt Peak), a mountain with particular significance to the Tohono O’odham Nation. Any opinions, findings, and conclusions or recommendations expressed in this material are those of the author(s) and do not necessarily reflect the views of the U.S. National Science Foundation, the U.S. Department of Energy, or any of the listed funding agencies.

This work made use of Astropy:\footnote{\url{https://www.astropy.org}} a community-developed core Python package and an ecosystem of tools and resources for astronomy \citep{Astropy2013, Astropy2018, Astropy2022}. This work also made use of NumPy \citep{Harris2020} and Matplotlib \citep{Hunter2007}.

The authors acknowledge the Office of Advanced Research Computing (OARC) at Rutgers, The State University of New Jersey for providing access to the Amarel cluster and associated research computing resources that have contributed to the results reported here. (URL: \url{https://it.rutgers.edu/research-computing})

The core analysis code and initial manuscript draft were written by the authors. During later stages of the project, OpenAI's ChatGPT and Codex were used to assist with debugging and developing diagnostic and plotting code and with editing and revising author-written manuscript text. All AI-assisted code, figures, and text were reviewed and validated by the authors, who retain responsibility for the scientific content of this work.

\appendix

\section{Previously Known Stream Results}
\label{sec:known_stream_details}

This appendix presents the individual orbit-fitting results for the 13 VM3-A candidates associated with previously known streams. Where corresponding \textsc{Streamfinder} selections are available, we compare the VM predictions with orbits fitted to the \textsc{Streamfinder} members and with their published radial-velocity and distance measurements. For each named stream, we define $\phi_1$ in a great-circle frame constructed from the corresponding VM3-A line stars and use the same coordinate in both columns of the radial-velocity comparison figures.

\subsection{GD-1 (Candidate 1)}
\label{sec:gd1}

GD-1 is recovered as VM3-A Candidate 1 and is the most significant candidate in our sample, with $\sigma_{\mathrm{stream}}=83.43$. Sixteen of its 17 constituent PSs satisfy $N_8>1$, including 13 with $N_8=9$. Removing the single non-robust PS only slightly reduces the stream-level significance, to 83.04. The adopted VM3-A orbit has $\chi^2_\nu=1.813$ and is a bound, prograde orbit in our adopted Milky Way potential.

\begin{figure*}[ht!]
\centering
\includegraphics[width=0.95\textwidth]{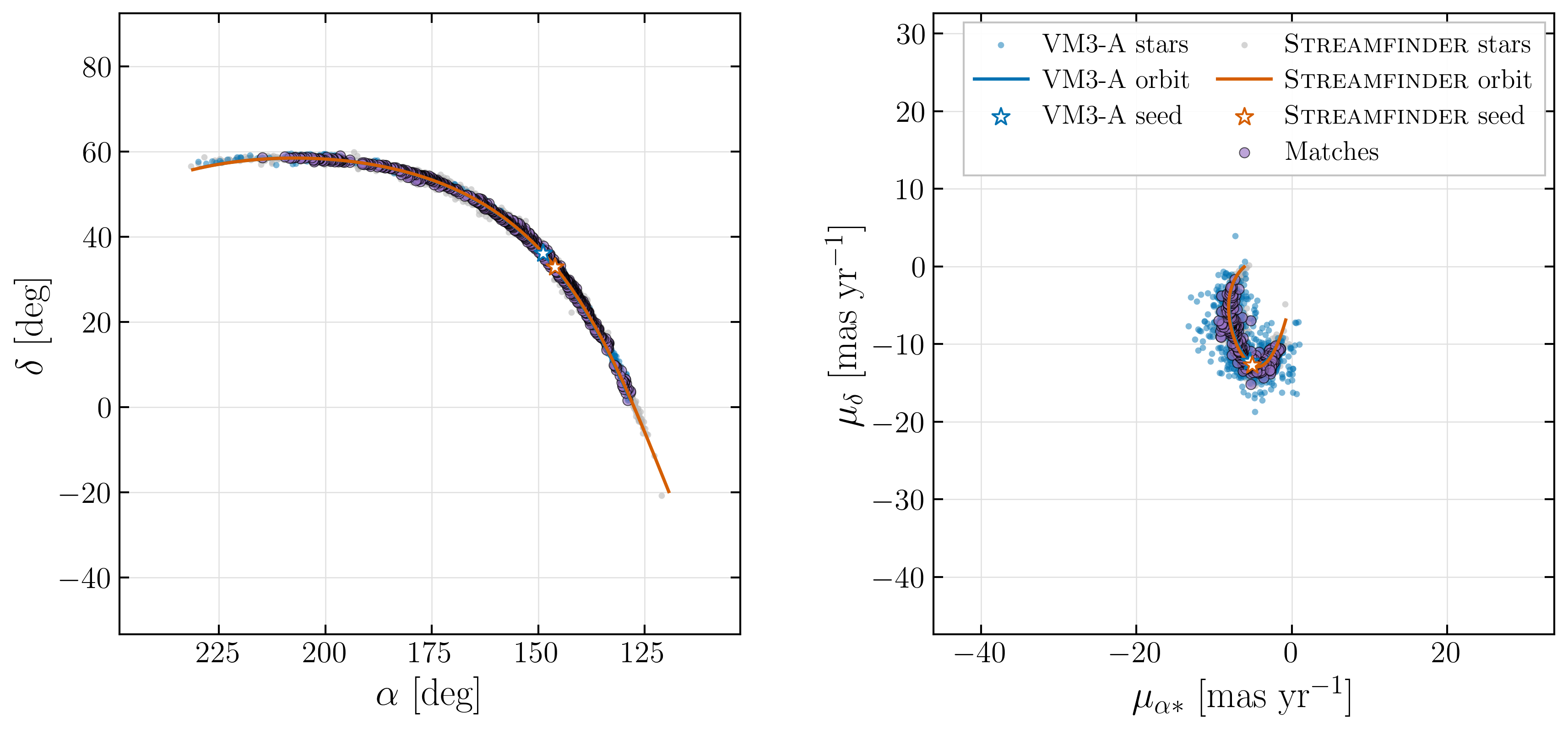}
\caption{\label{fig:gd1_phase_space}VM and \textsc{Streamfinder} members of GD-1 in sky position and proper motion. The blue orbit is fit to the VM3-A line stars, while the orange orbit is obtained by applying our orbit-fitting procedure to the \textsc{Streamfinder} members. Purple points mark stars matched between the two selections. Radial-velocity measurements are not used in either fit.}
\end{figure*}

Figure~\ref{fig:gd1_phase_space} compares the VM and \textsc{Streamfinder} selections in sky position and proper motion. The two selections trace the same extended structure, and the orbits obtained by applying our fitting procedure to each set of stars closely overlap in both projections. Of the 1,468 \textsc{Streamfinder} members, 713 match VM3-A line stars using the DR2-to-DR3 source-identifier mapping described above.

The VM3-A orbit predicts heliocentric distances from $7.56$ to $11.88$ kpc and radial velocities from $-309.82$ to $235.73~\mathrm{km\,s^{-1}}$. The distance range overlaps the $6.5$--$10$ kpc range published by \textsc{Streamfinder}. The fit to the \textsc{Streamfinder} members has $\chi^2_\nu=1.508$ and predicts a similar distance range of $7.41$--$11.94$ kpc.

\begin{figure*}[tbp]
\centering
\includegraphics[width=0.95\textwidth]{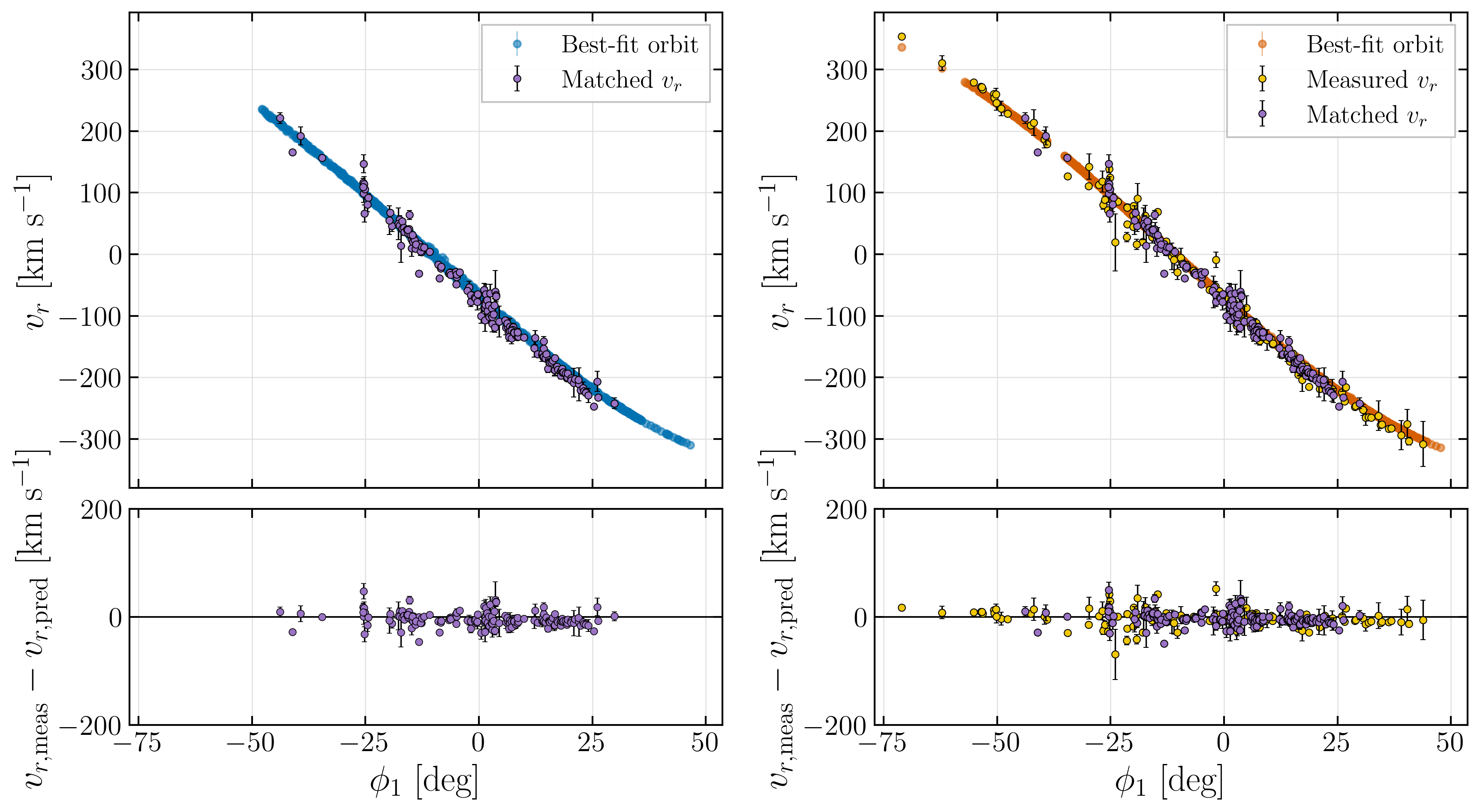}
\caption{\label{fig:gd1_rv_comparison}Radial-velocity predictions and residuals for GD-1. Left: predictions from the VM3-A fit compared with measurements for matched \textsc{Streamfinder} stars. Right: predictions from the fit to all \textsc{Streamfinder} members compared with all available \textsc{Streamfinder} measurements. Purple points show \textsc{Streamfinder} stars with measured radial velocities that match VM3-A line stars, while yellow points show the remaining \textsc{Streamfinder} members with measured radial velocities. The lower panels show $v_{r,\mathrm{meas}}-v_{r,\mathrm{pred}}$. The prediction error bars show the propagated 16th--84th percentile intervals.}
\end{figure*}

Figure~\ref{fig:gd1_rv_comparison} compares the radial-velocity predictions with the \textsc{Streamfinder} measurements. The VM comparison contains the 168 matched stars with measured radial velocities, while the \textsc{Streamfinder}-member comparison contains all 323 members with measurements. Both fits reproduce the strong radial-velocity gradient along GD-1, and the residuals are generally centered near zero, with a limited number of outliers.

As a further test independent of \textsc{Streamfinder}, we crossmatch the GD-1 line stars with spectroscopic catalogs from LAMOST DR9 and the DESI Early Data Release. We obtain heliocentric radial velocities for 190 unique line stars, including 52 from the LAMOST DR9 v2.0 low-resolution catalog \citep{Cui2012,Zhao2012,Luo2015} and 138 from the DESI Early Data Release \citep{DESI2024,Koposov2024}.\footnote{The LAMOST data are from LAMOST DR9 v2.0: \url{https://www.lamost.org/dr9/v2.0/}; dataset DOI: \href{https://doi.org/10.12149/100851}{10.12149/100851}. The DESI measurements are from version 1.0 of the EDR Milky Way Survey value-added catalog: \url{https://data.desi.lbl.gov/public/edr/vac/edr/mws/fuji/v1.0/}.}

\begin{figure}[tbp]
\centering
\includegraphics[width=\linewidth]{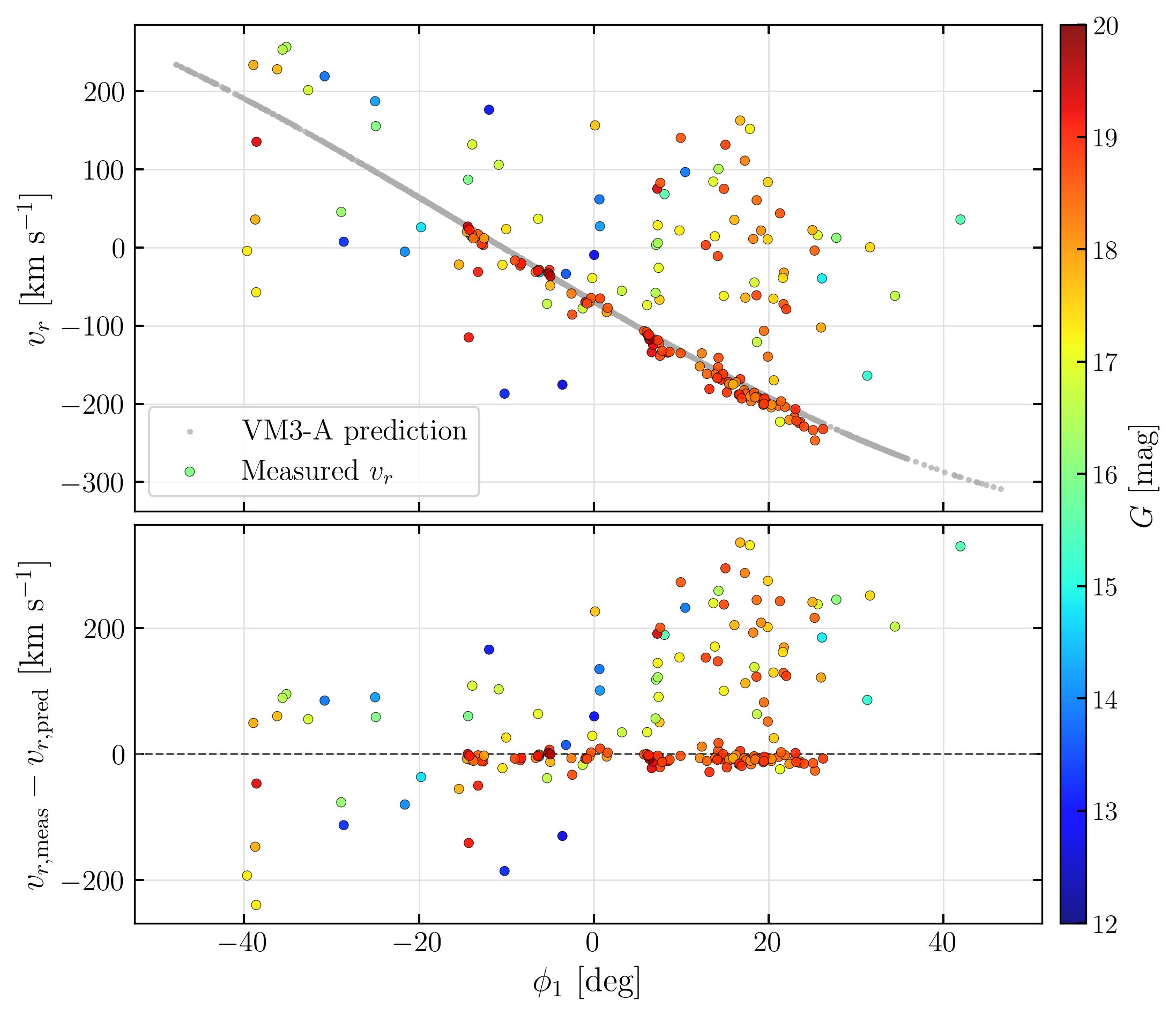}
\caption{\label{fig:gd1_rvel_residuals}Comparison of the VM3-A radial-velocity predictions for GD-1 with independent measurements from LAMOST DR9 and the DESI Early Data Release. The upper panel shows the measured radial velocities and the VM3-A prediction, while the lower panel shows $v_{r,\mathrm{meas}}-v_{r,\mathrm{pred}}$. Points are colored by \textit{Gaia} $G$ magnitude.}
\end{figure}

Figure~\ref{fig:gd1_rvel_residuals} shows that many of these independently measured radial velocities closely follow the VM prediction, although the sample also contains a substantial population of outliers. The agreement depends strongly on apparent magnitude: the fainter crossmatched stars, particularly those with $G\gtrsim18$, are much more tightly concentrated around the predicted track. Because the available spectroscopic crossmatches are biased toward brighter stars, targeted spectroscopy of the fainter VM3-A line stars would provide a more representative test of the predicted radial-velocity track.

\FloatBarrier
\subsection{Gaia-1 (Candidate 2)}
\label{sec:gaia1}

\begin{figure}[tbp]
\centering
\includegraphics[width=\linewidth]{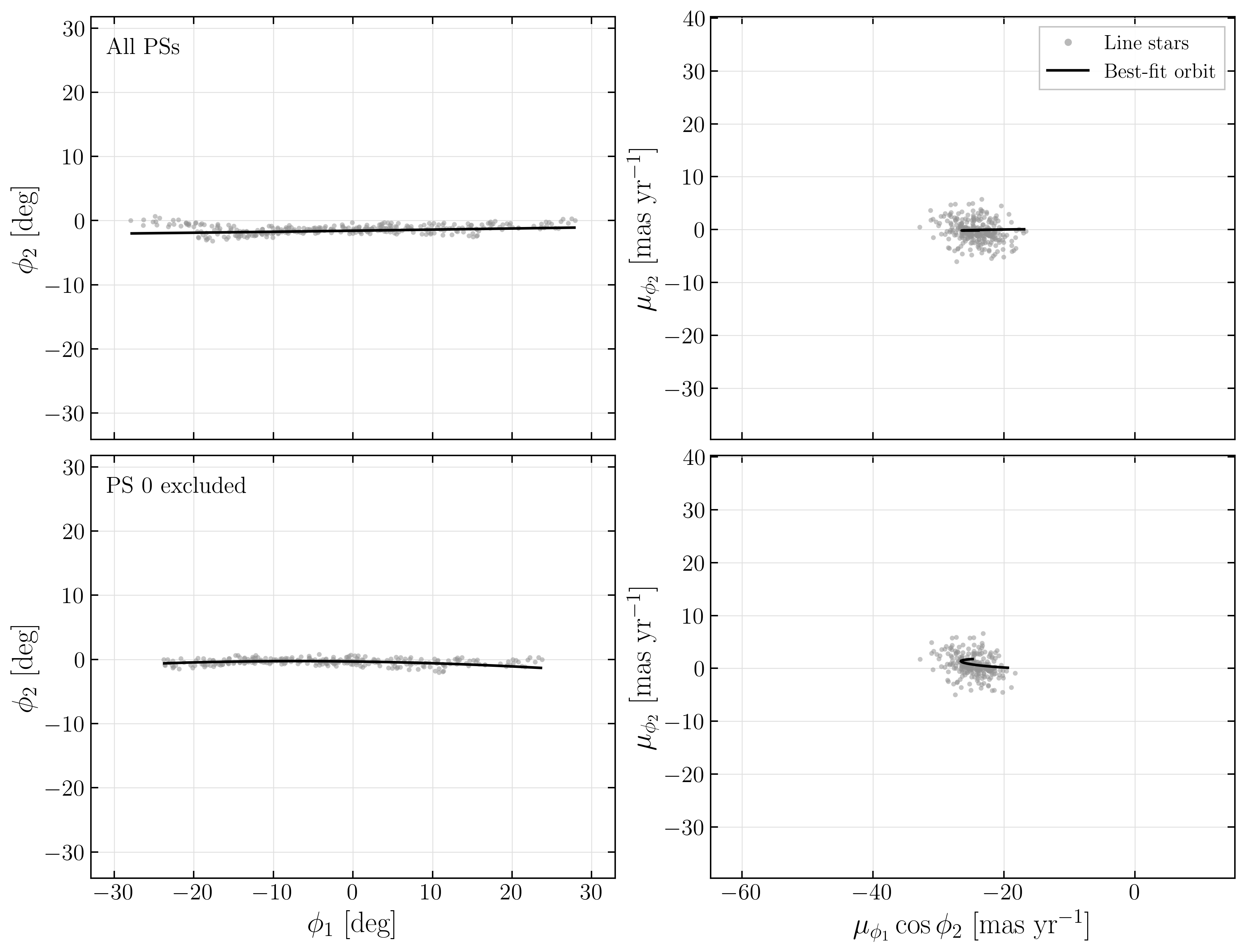}
\caption{\label{fig:stream2orbitcomparison} Comparison of the Gaia-1 orbit fits using all seven PSs (upper panels) and the six-PS selection (lower panels). The latter fit reduces the normalized orbit score from $\chi^2_\nu=3.639$ to $2.990$ and produces a heliocentric distance range consistent with the published \textsc{Streamfinder} estimate.}
\end{figure}

VM3-A Candidate 2 corresponds to Gaia-1 and is the second-most significant candidate in our sample, with $\sigma_{\mathrm{stream}}=48.69$. It contains seven PSs, all with $N_8=9$. Despite this uniformly high robustness, we identify one PS as having a disproportionate effect on the fitted orbit. The fit using all seven PSs is formally unbound and predicts a heliocentric distance range of $10.91$--$13.24$ kpc, substantially larger than the $5$--$6$ kpc range reported by \textsc{Streamfinder}. Excluding this PS reduces the candidate's significance to $\sigma_{\mathrm{stream}}=46.92$, while improving the normalized orbit score from $\chi^2_\nu=3.639$ to $2.990$ and producing a bound, physically plausible solution with a predicted distance range of $5.59$--$6.38$ kpc. Figure~\ref{fig:stream2orbitcomparison} compares the two fits. We therefore adopt the six-PS fit for the remainder of the Gaia-1 analysis.

\begin{figure*}[tbp]
\centering
\includegraphics[width=0.95\textwidth]{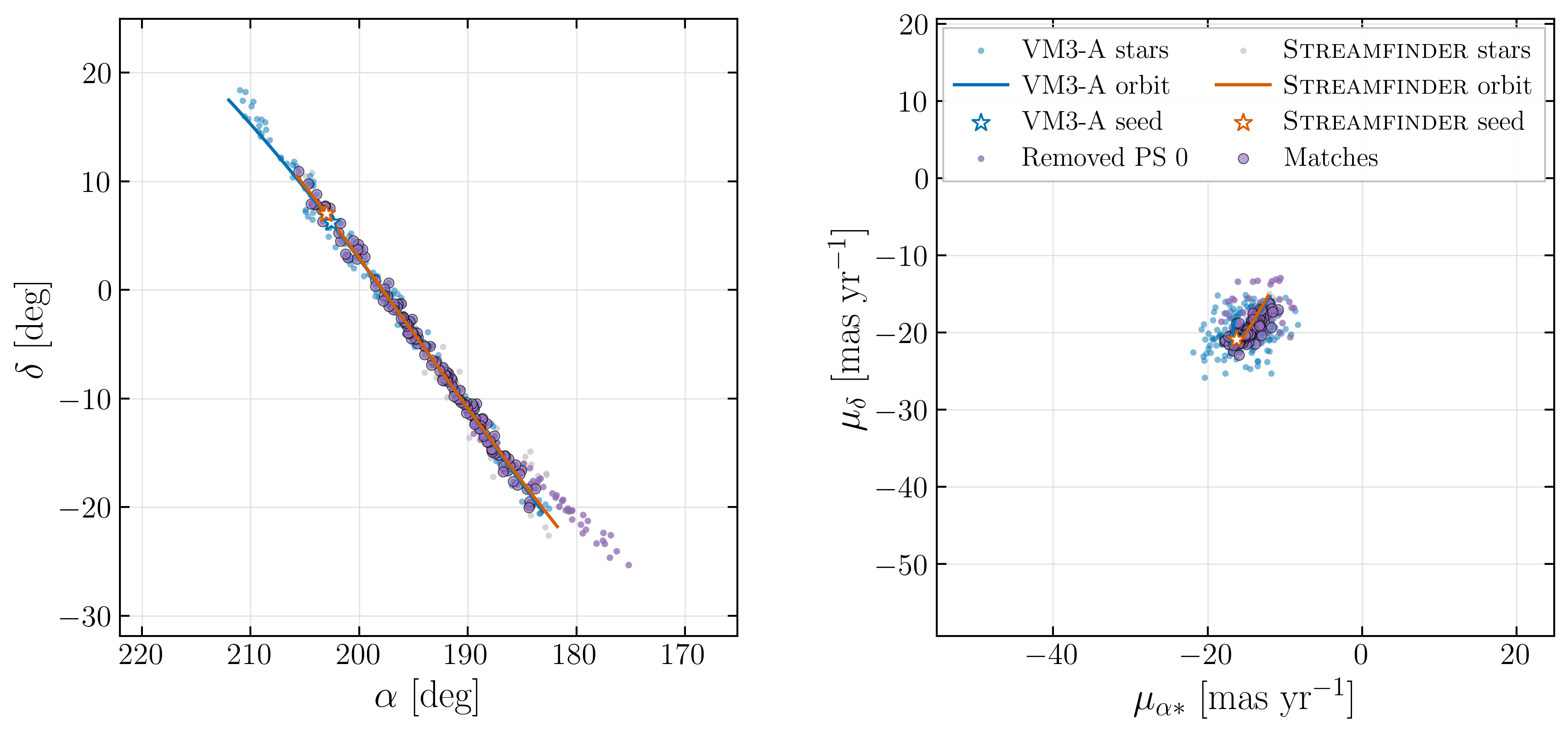}
\caption{\label{fig:gaia1_phase_space} Sky position and proper motion of Gaia-1. The blue points show the VM3-A line stars included in the adopted fit, while the purple points show the excluded PS 0. The blue and orange lines show the best-fit orbits obtained from the VM and \textsc{Streamfinder} stars, respectively, and the star symbols mark their seed stars. Purple points identify stars matched between the VM and \textsc{Streamfinder} samples. The \textsc{Streamfinder} orbit is fit using only the sky positions and proper motions of its member stars; their measured radial velocities are not used in the fit.}
\end{figure*}

Figure~\ref{fig:gaia1_phase_space} shows that the adopted VM3-A orbit follows the retained line stars closely in both sky position and proper motion. Of the 200 \textsc{Streamfinder} members associated with Gaia-1, 134 match retained VM3-A line stars using the DR2-to-DR3 source-identifier mapping described above. The adopted VM3-A orbit predicts heliocentric distances from $5.59$ to $6.38$ kpc along the candidate, overlapping the published \textsc{Streamfinder} distance range of approximately $5$--$6$ kpc. The orbit fit to all \textsc{Streamfinder} members has $\chi^2_\nu=1.628$ and predicts a somewhat larger distance range of $6.61$ to $7.54$ kpc.

\begin{figure*}[tbp]
\centering
\includegraphics[width=0.95\textwidth]{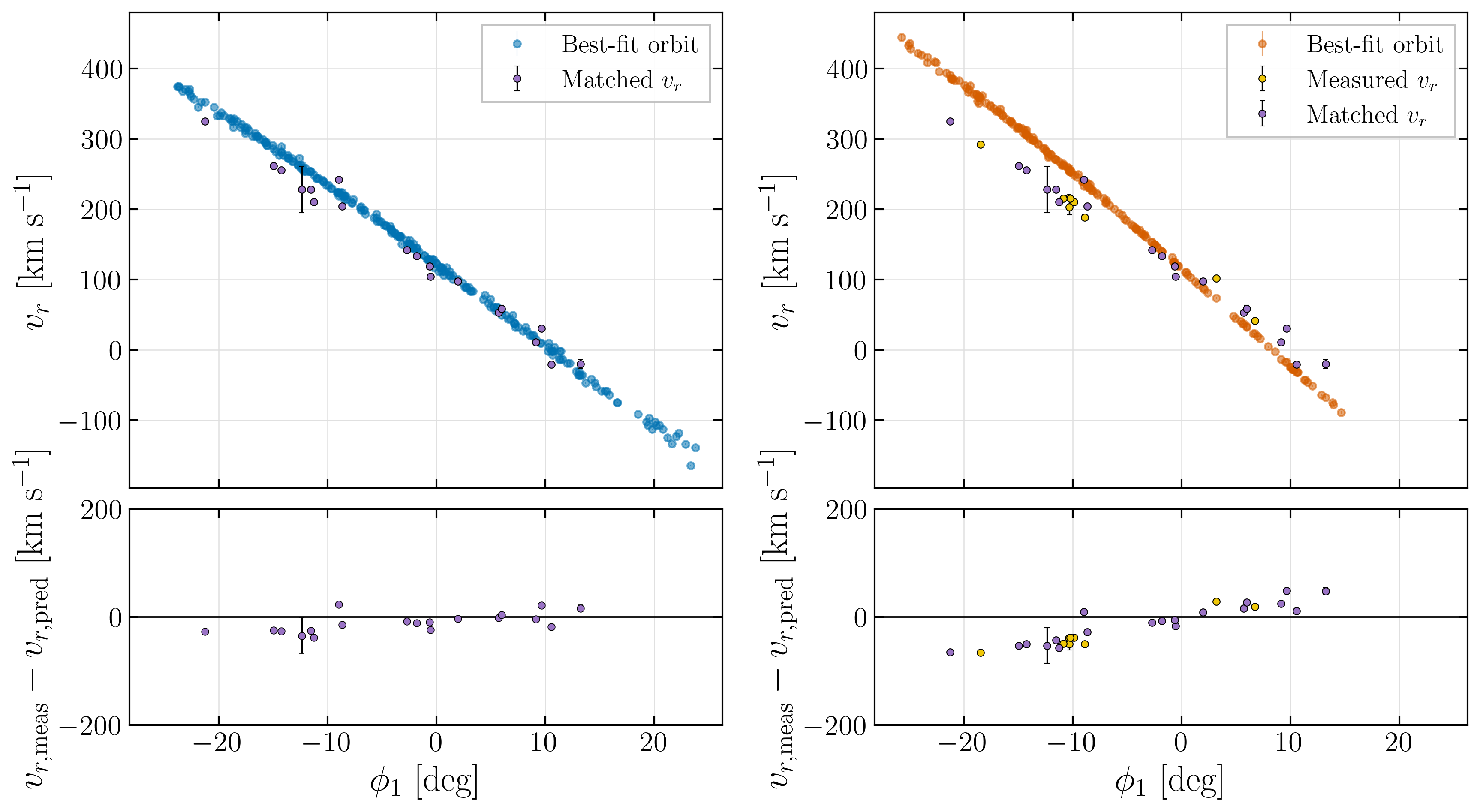}
\caption{\label{fig:gaia1_rv} Radial-velocity predictions for Gaia-1. Left: predictions from the adopted VM3-A orbit compared with the 19 exact VM--\textsc{Streamfinder} matches having measured radial velocities. Right: predictions from the orbit fit to all \textsc{Streamfinder} members compared with all 28 members having measured radial velocities. Purple points show \textsc{Streamfinder} stars with measured radial velocities that match VM3-A line stars, while yellow points show the remaining \textsc{Streamfinder} members with measured radial velocities. The lower panels show residuals defined as $v_{r,\mathrm{meas}}-v_{r,\mathrm{pred}}$. Vertical intervals on the predictions contain the 16th--84th percentile range obtained by propagating the uncertainty in the fitted initial conditions.}
\end{figure*}

The VM3-A fit predicts radial velocities from approximately $-159$ to $376~\mathrm{km\,s^{-1}}$ along the retained line stars. As shown in Figure~\ref{fig:gaia1_rv}, these predictions agree well with the 19 matched \textsc{Streamfinder} measurements, with most residuals lying within approximately $40~\mathrm{km\,s^{-1}}$ of zero. The orbit fit to the full \textsc{Streamfinder} membership reproduces the overall radial-velocity trend without using any radial-velocity information during optimization, although its residuals show a systematic variation along the stream.

\subsection{Leiptr (Candidate 3)}
\label{sec:leiptr}

VM3-A Candidate 3 corresponds to Leiptr and has a stream significance of $\sigma_{\mathrm{stream}}=29.18$. It consists of three PSs, all of which are recovered in every rerun with $N_8=9$. Its best-fit VM3-A orbit has $\chi^2_\nu=2.775$ and is bound and prograde in our adopted Milky Way potential.

\begin{figure*}[ht!]
\centering
\includegraphics[width=0.95\textwidth]{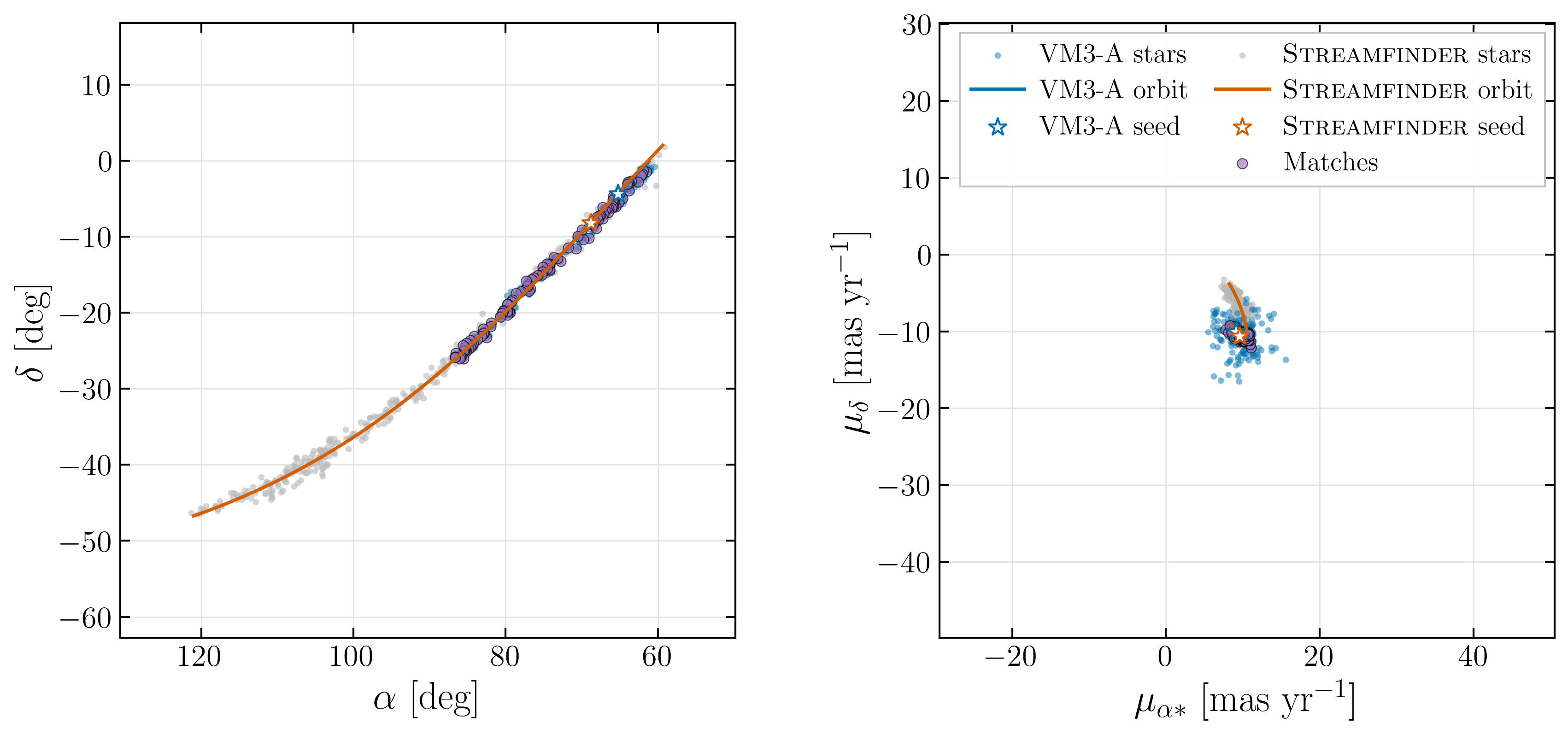}
\caption{\label{fig:leiptr_phase_space} Sky position and proper motion of Leiptr. The blue and gray points show the VM3-A line stars and \textsc{Streamfinder} members, respectively. The blue and orange lines show the best-fit orbits obtained from the VM and \textsc{Streamfinder} stars, and the star symbols mark their seed stars. Purple points identify stars matched between the two samples. The \textsc{Streamfinder} orbit is fit using only the sky positions and proper motions of its member stars; their measured radial velocities are not used in the fit.}
\end{figure*}

As shown in Figure~\ref{fig:leiptr_phase_space}, both orbit solutions closely follow their respective stellar samples in sky position and proper motion. We identify 111 matches between the VM3-A line stars and the 412 \textsc{Streamfinder} members. The VM3-A fit predicts heliocentric distances from $5.82$ to $7.11$ kpc, while the fit to the \textsc{Streamfinder} members predicts distances from $6.36$ to $7.71$ kpc. Both are broadly consistent with the published \textsc{Streamfinder} anchor-point distance of $7.39$ kpc.

\begin{figure*}[tbp]
\centering
\includegraphics[width=0.95\textwidth]{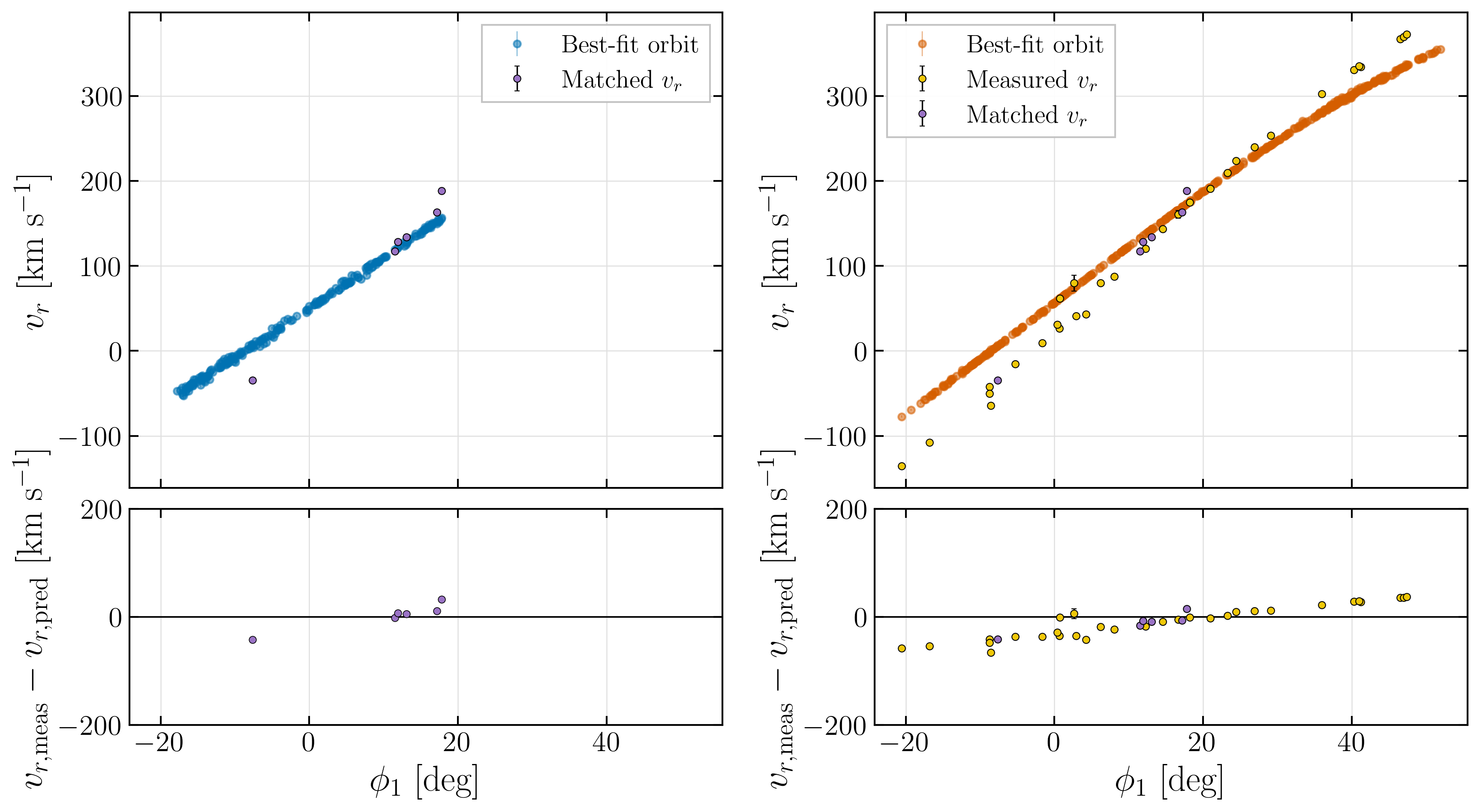}
\caption{\label{fig:leiptr_rv} Radial-velocity predictions for Leiptr. Left: predictions from the VM3-A orbit compared with the six exact VM--\textsc{Streamfinder} matches having measured radial velocities. Right: predictions from the orbit fit to all \textsc{Streamfinder} members compared with all 37 members having measured radial velocities. Purple points show \textsc{Streamfinder} stars with measured radial velocities that match VM3-A line stars, while yellow points show the remaining \textsc{Streamfinder} members with measured radial velocities. The lower panels show residuals defined as $v_{r,\mathrm{meas}}-v_{r,\mathrm{pred}}$. Vertical intervals on the predictions contain the 16th--84th percentile range obtained by propagating the uncertainty in the fitted initial conditions.}
\end{figure*}

The VM3-A orbit predicts radial velocities from approximately $-50$ to $156~\mathrm{km\,s^{-1}}$ along its line stars. Figure~\ref{fig:leiptr_rv} shows that these predictions follow the six matched \textsc{Streamfinder} measurements reasonably well. The orbit fit to the full \textsc{Streamfinder} membership has $\chi^2_\nu=1.702$ and reproduces the overall radial-velocity trend without using the measurements during optimization, although its residuals show a systematic variation across the full angular extent of the stream.

\subsection{Jhelum (Candidate 4)}
\label{sec:jhelum}

VM3-A Candidate 4 corresponds to Jhelum and has an original stream significance of $\sigma_{\mathrm{stream}}=29.07$. Five of its seven constituent PSs satisfy the robustness requirement; four have $N_8=9$, while one has $N_8=4$. Removing the two PSs that do not pass this requirement reduces the stream significance only slightly, to $\sigma_{\mathrm{stream}}=27.91$. The best-fit VM3-A orbit has $\chi^2_\nu=1.246$, making it one of the best numerical fits among the known streams, and is bound and retrograde in our adopted Milky Way potential.

\begin{figure*}[tbp]
\centering
\includegraphics[width=0.95\textwidth]{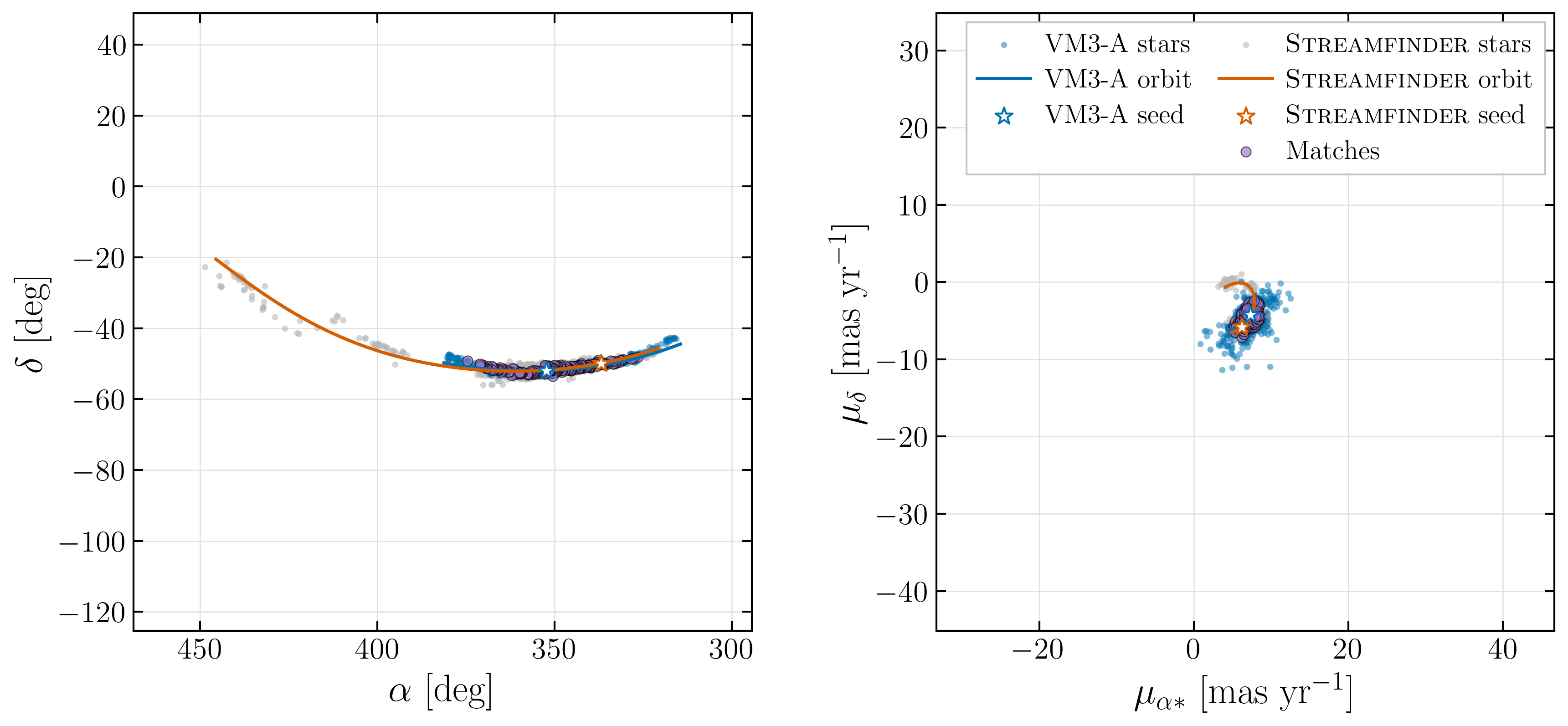}
\caption{\label{fig:jhelum_phase_space} Sky position and proper motion of Jhelum. The blue and gray points show the VM3-A line stars and \textsc{Streamfinder} members, respectively. The blue and orange lines show the best-fit orbits obtained from the VM and \textsc{Streamfinder} stars, and the star symbols mark their seed stars. Purple points identify stars matched between the two samples. The \textsc{Streamfinder} orbit is fit using only the sky positions and proper motions of its member stars; their measured radial velocities are not used in the fit.}
\end{figure*}

Figure~\ref{fig:jhelum_phase_space} shows that both orbit solutions follow their respective stellar samples in sky position and proper motion. We identify 196 matches between the VM3-A line stars and the 986 \textsc{Streamfinder} members. The VM3-A orbit predicts heliocentric distances from $11.16$ to $13.18$ kpc, while the fit to the \textsc{Streamfinder} members predicts distances from $10.43$ to $12.27$ kpc. Both overlap the published \textsc{Streamfinder} distance range of $11.7$--$15$ kpc.

\begin{figure*}[tbp]
\centering
\includegraphics[width=0.95\textwidth]{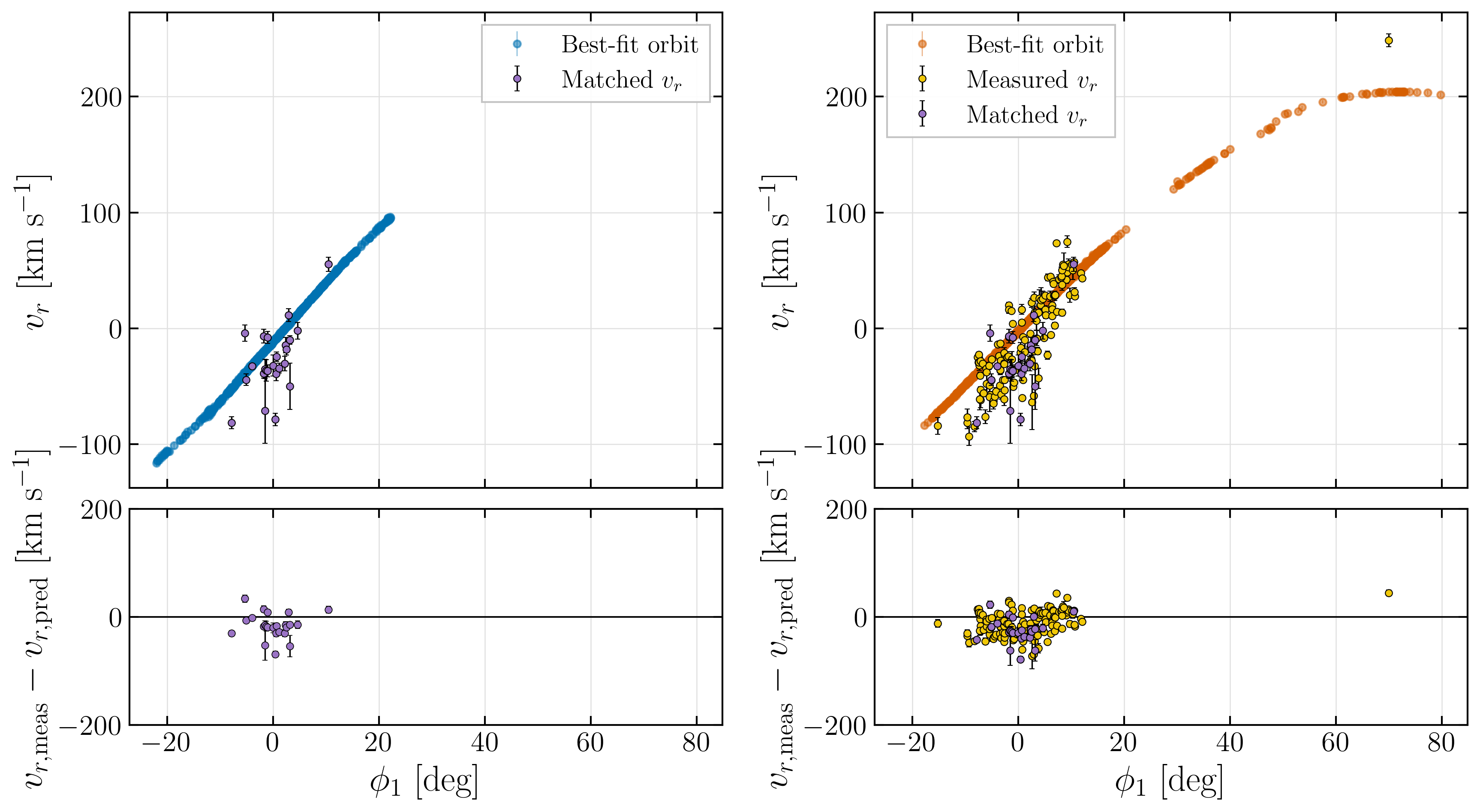}
\caption{\label{fig:jhelum_rv} Radial-velocity predictions for Jhelum. Left: predictions from the VM3-A orbit compared with the 24 exact VM--\textsc{Streamfinder} matches having measured radial velocities. Right: predictions from the orbit fit to all \textsc{Streamfinder} members compared with all 160 members having measured radial velocities. Purple points show \textsc{Streamfinder} stars with measured radial velocities that match VM3-A line stars, while yellow points show the remaining \textsc{Streamfinder} members with measured radial velocities. The lower panels show residuals defined as $v_{r,\mathrm{meas}}-v_{r,\mathrm{pred}}$. Vertical intervals on the predictions contain the 16th--84th percentile range obtained by propagating the uncertainty in the fitted initial conditions.}
\end{figure*}

The VM3-A orbit predicts radial velocities from approximately $-118$ to $94~\mathrm{km\,s^{-1}}$ along its line stars. Figure~\ref{fig:jhelum_rv} shows that the 24 matched \textsc{Streamfinder} measurements follow the same overall radial-velocity trend, although several stars have residuals of several tens of $\mathrm{km\,s^{-1}}$. The orbit fit to the full \textsc{Streamfinder} membership has $\chi^2_\nu=0.820$ and also reproduces the overall trend without using the radial-velocity measurements during optimization, but its residuals are systematically negative over much of the measured portion of the stream.

\FloatBarrier
\subsection{Fj\"orm (Candidate 5)}
\label{sec:fjorm}

VM3-A Candidate 5 corresponds to Fj\"orm and has an original stream significance of $\sigma_{\mathrm{stream}}=22.63$. Five of its six constituent PSs satisfy the robustness requirement, with $N_8$ values of 9, 8, 5, 2, and 2. Removing the PS that does not pass this requirement reduces the stream significance to $\sigma_{\mathrm{stream}}=20.62$. The best-fit VM3-A orbit has $\chi^2_\nu=3.113$ and is bound and retrograde in our adopted Milky Way potential.

\begin{figure*}[ht!]
\centering
\includegraphics[width=0.95\textwidth]{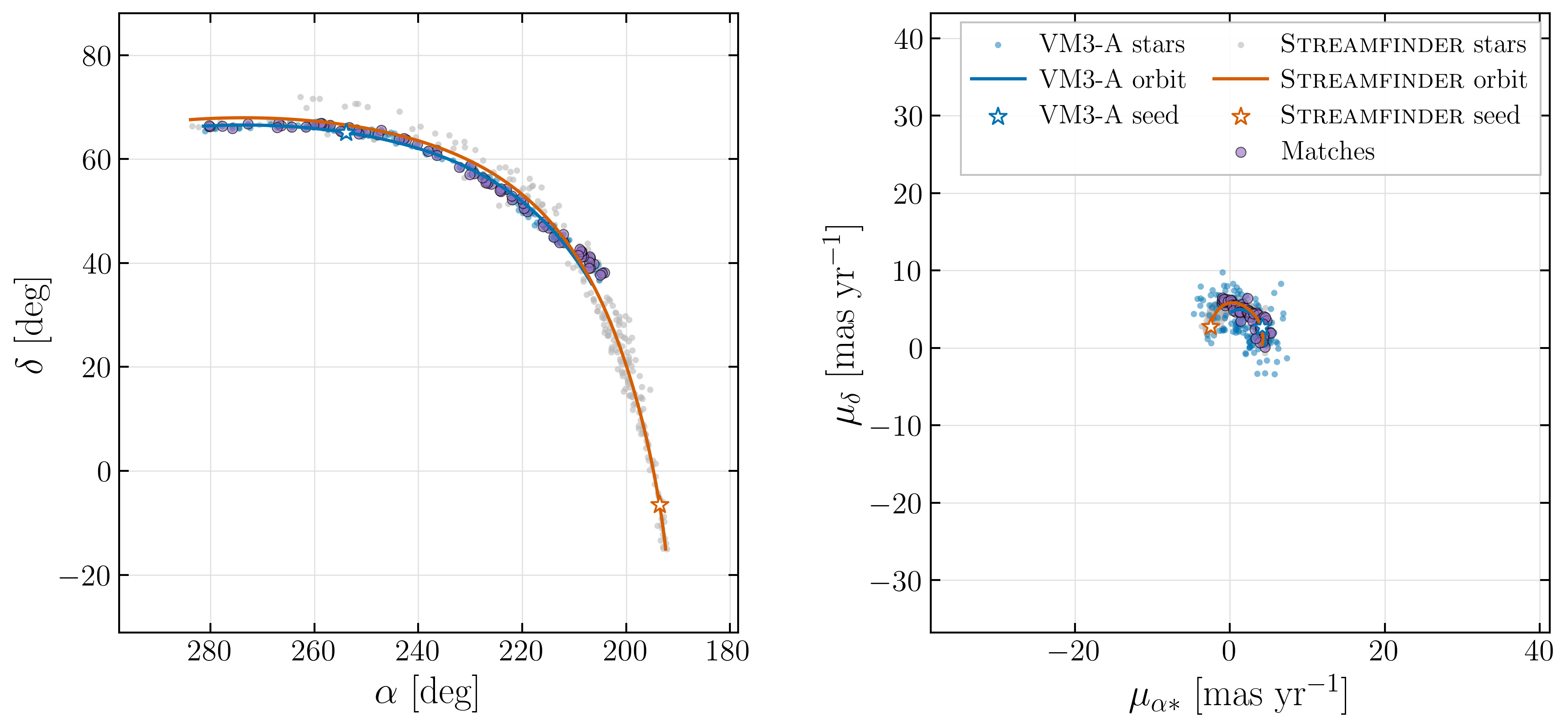}
\caption{\label{fig:fjorm_phase_space} Sky position and proper motion of Fj\"orm. The blue and gray points show the VM3-A line stars and \textsc{Streamfinder} stars, respectively. The blue and orange lines show the best-fit orbits obtained from the VM and \textsc{Streamfinder} stars, and the star symbols mark their seed stars. Purple points identify stars matched between the two samples. The \textsc{Streamfinder} orbit is fit using only the sky positions and proper motions of its member stars; their measured radial velocities are not used in the fit.}
\end{figure*}

Figure~\ref{fig:fjorm_phase_space} shows that both orbit solutions follow their respective stellar samples in sky position and proper motion. We identify 73 matches between the VM3-A line stars and the 297 \textsc{Streamfinder} members. The VM3-A orbit predicts heliocentric distances from $7.97$ to $10.12$ kpc, which are larger than the published \textsc{Streamfinder} anchor-point distance of $6.42$ kpc. The orbit fit to the \textsc{Streamfinder} members predicts a broader distance range from $6.08$ to $9.61$ kpc that includes the published value.

\begin{figure*}[tbp]
\centering
\includegraphics[width=0.95\textwidth]{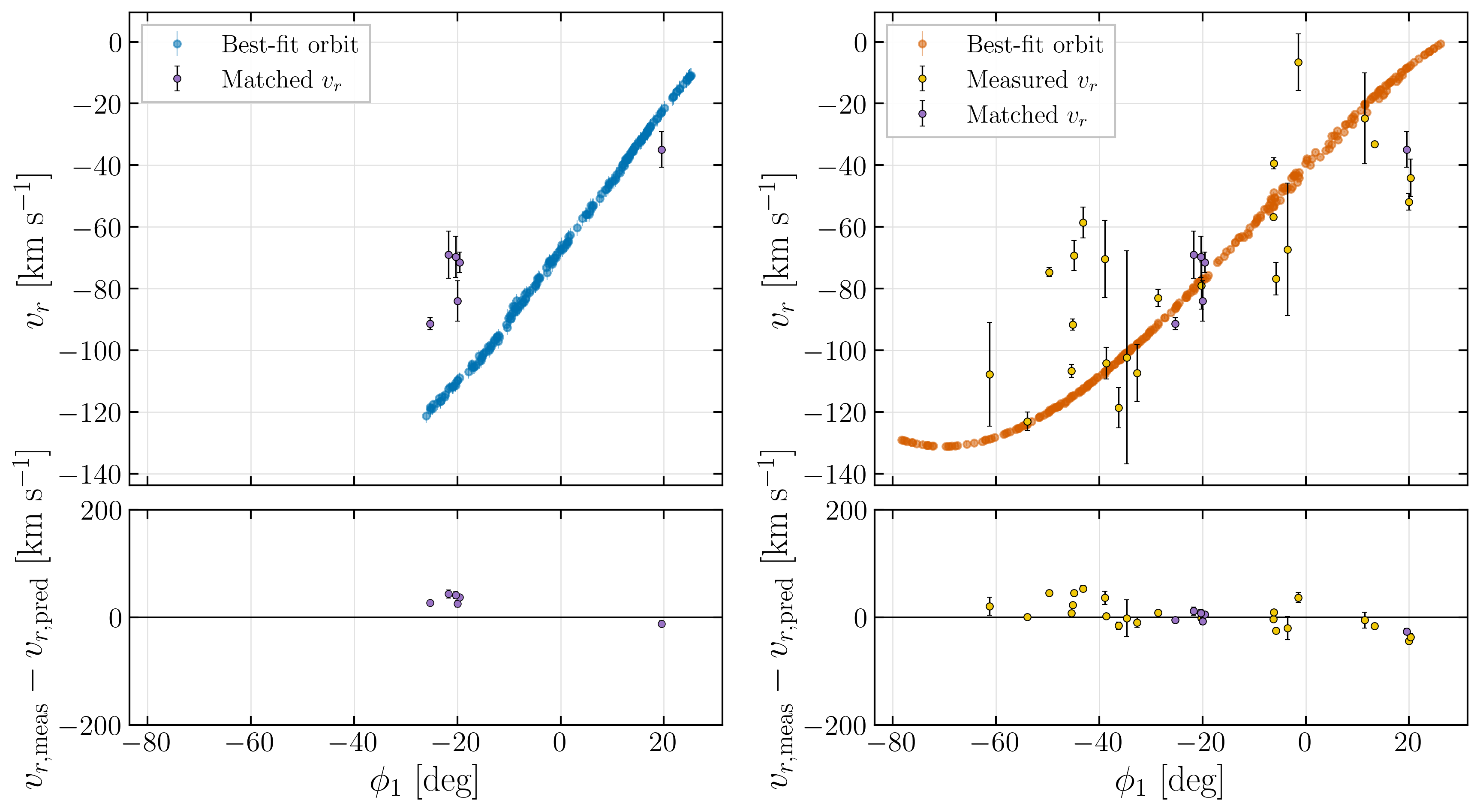}
\caption{\label{fig:fjorm_rv} Radial-velocity predictions for Fj\"orm. Left: predictions from the VM3-A orbit compared with the six exact VM--\textsc{Streamfinder} matches having measured radial velocities. Right: predictions from the orbit fit to all \textsc{Streamfinder} members compared with all 29 members having measured radial velocities. Purple points show \textsc{Streamfinder} stars with measured radial velocities that match VM3-A line stars, while yellow points show the remaining \textsc{Streamfinder} members with measured radial velocities. The lower panels show residuals defined as $v_{r,\mathrm{meas}}-v_{r,\mathrm{pred}}$. Vertical intervals on the predictions contain the 16th--84th percentile range obtained by propagating the uncertainty in the fitted initial conditions.}
\end{figure*}

The VM3-A orbit predicts radial velocities from approximately $-123$ to $-11~\mathrm{km\,s^{-1}}$ along its line stars. As shown in Figure~\ref{fig:fjorm_rv}, the six matched \textsc{Streamfinder} measurements broadly follow the same radial-velocity trend, with residuals ranging from approximately $-12$ to $44~\mathrm{km\,s^{-1}}$ and a median residual of $32~\mathrm{km\,s^{-1}}$. The orbit fit to the full \textsc{Streamfinder} membership has $\chi^2_\nu=0.744$ and provides closer agreement with the 29 measured radial velocities, despite those measurements being withheld during the fit.

\FloatBarrier
\subsection{Ylgr (Candidate 6)}
\label{sec:ylgr}

\begin{figure*}[tbp]
\centering
\includegraphics[width=0.95\linewidth]{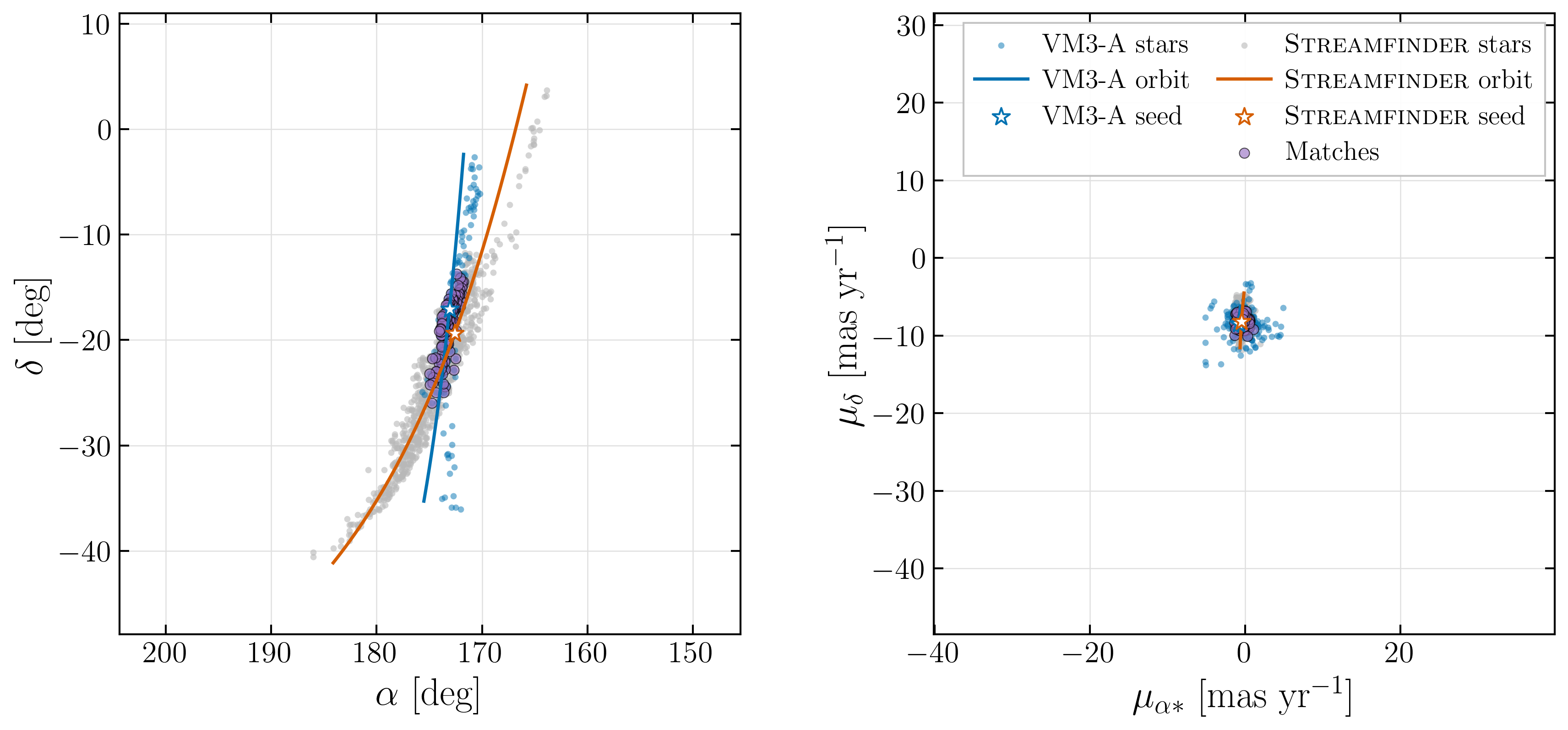}
\caption{\label{fig:ylgr_orbit_fits} VM and \textsc{Streamfinder} stars and best-fit orbits for Ylgr in sky position (left) and proper motion (right). Purple points indicate exact matches between the two stellar selections. The blue and orange tracks show the VM and \textsc{Streamfinder}-member orbit fits, respectively.}
\end{figure*}

VM3-A Candidate 6 corresponds to the previously known stream Ylgr. It has an original and post-removal significance of $\sigma_{\mathrm{stream}}=22.49$ and consists of four PSs, all of which are retained in the orbit fit, with $N_8$ values of 7, 7, 5, and 2. The VM best-fit orbit has $\chi^2_\nu=2.033$ and follows the candidate in both sky position and proper motion, as shown in Figure~\ref{fig:ylgr_orbit_fits}. We identify 121 exact matches between the VM3-A line stars and the \textsc{Streamfinder} Ylgr members.

The VM best-fit orbit is prograde and formally unbound in our adopted Milky Way potential, with a pericentric radius of $16.87$ kpc. We therefore treat it primarily as a local phase-space fit rather than as a reliable description of Ylgr's long-term dynamics. Along the VM3-A line stars, the orbit predicts heliocentric distances from $15.18$ to $17.73$ kpc and radial velocities from $140.61$ to $446.95~\mathrm{km\,s^{-1}}$. The published \textsc{Streamfinder} anchor-point distance of $9.72$ kpc lies outside the VM range. By comparison, fitting an orbit to all 919 \textsc{Streamfinder} Ylgr members gives $\chi^2_\nu=0.891$ and predicts distances from $8.41$ to $12.73$ kpc and radial velocities from $179.84$ to $376.64~\mathrm{km\,s^{-1}}$.

\begin{figure*}[tbp]
\centering
\includegraphics[width=0.95\linewidth]{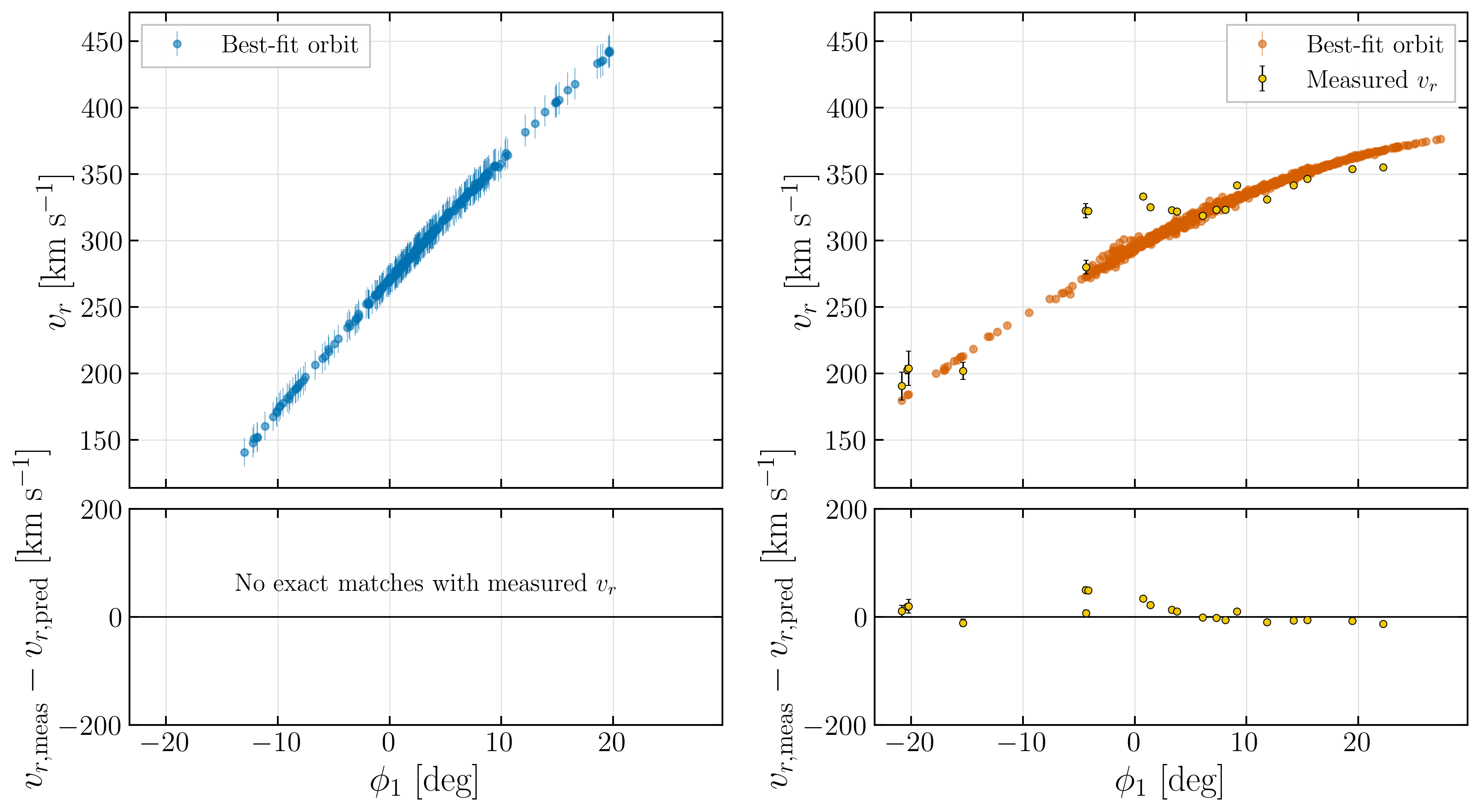}
\caption{\label{fig:ylgr_rv} Radial-velocity predictions for Ylgr as a function of the along-stream coordinate $\phi_1$. The left panels show the VM predictions and residuals, while the right panels show the predictions from the orbit fit to the \textsc{Streamfinder} members. None of the 121 exact VM--\textsc{Streamfinder} matches has a measured radial velocity, so a direct residual comparison is unavailable for the VM3-A fit. The 20 published \textsc{Streamfinder} radial velocities are withheld from the \textsc{Streamfinder}-member fit and shown only for comparison in yellow.}
\end{figure*}

As shown in Figure~\ref{fig:ylgr_rv}, the orbit fitted to the \textsc{Streamfinder} members agrees reasonably well with their 20 measured radial velocities, with a median residual of $8.7~\mathrm{km\,s^{-1}}$ and an rms residual of $20.5~\mathrm{km\,s^{-1}}$. The lack of measured radial velocities among the exact matches prevents an equivalent direct test of the VM prediction and leaves the discrepancy between the VM and \textsc{Streamfinder} distance scales unresolved.

We also compared Ylgr with Gaia-3, an earlier \textsc{Streamfinder} candidate occupying an overlapping region of stream-coordinate and proper-motion space. This overlap suggests that Gaia-3 may trace another portion of the same larger structure. The numerical \textsc{Streamfinder} results reported here nevertheless use only the stars classified as Ylgr in the 2024 catalog; Gaia-3 was not added as a separate component of the orbit fit.
\FloatBarrier
\subsection{Sagittarius (Candidates 9, 17, and 41)}
\label{sec:sagittarius}

VM3-A candidates 9, 17, and 41 are identified as separate portions of the Sagittarius stream. Candidate 9 originally contains three PSs, of which one is retained with $N_8=8$, reducing its stream significance from $\sigma_{\mathrm{stream}}=16.83$ to 10.34. Candidate 17 retains one of its two PSs, with $N_8=6$, and its significance decreases from 12.88 to 9.07. Candidate 41 consists of a single PS with $N_8=3$ and retains its original significance of 9.76. Thus, all three remain above the adopted stream-significance threshold after removing the less robust PSs.

\begin{figure*}[tbp]
\centering
\includegraphics[width=0.95\linewidth]{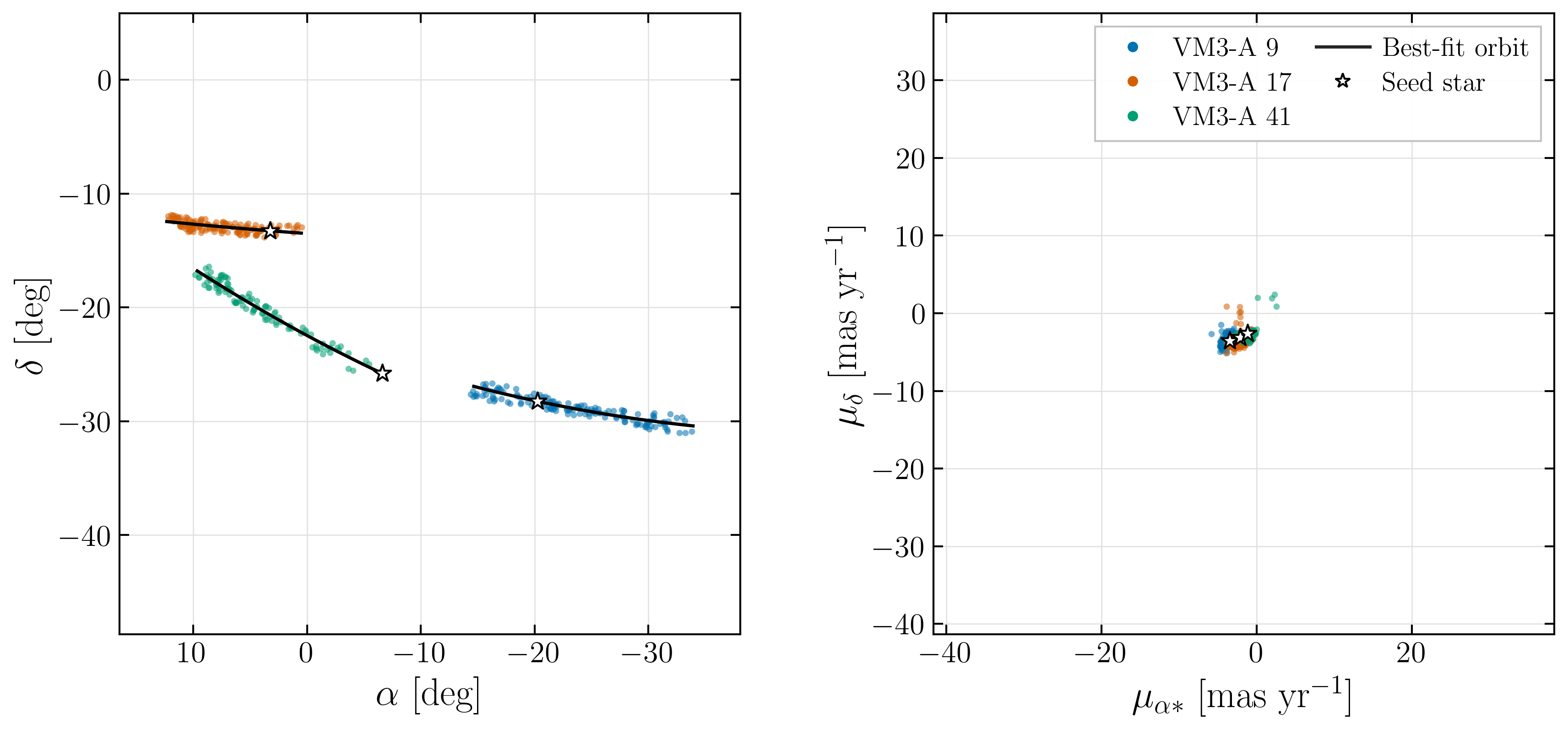}
\caption{\label{fig:sagittarius_orbit_fits} VM3-A line stars and best-fit orbits for the three VM3-A candidates associated with Sagittarius in sky position (left) and proper motion (right). Candidates 9, 17, and 41 are shown separately because each candidate is fitted independently. Star symbols indicate the orbit seed stars.}
\end{figure*}

The three candidates have satisfactory orbit fits, with $\chi^2_\nu=0.290$, 0.635, and 1.299 for Candidates 9, 17, and 41, respectively. Figure~\ref{fig:sagittarius_orbit_fits} shows that each fitted orbit closely follows its corresponding line stars in both sky position and proper motion. The candidates occupy distinct portions of the sky, but their similar proper motions and their independent identification with Sagittarius support treating them as separate portions of the same larger tidal structure.

All three best-fit orbits are bound and retrograde in our adopted Milky Way potential, although their inferred long-term properties differ substantially. Candidate 9 has $r_{\rm peri}=16.92$ kpc, $r_{\rm apo}=235.72$ kpc, and eccentricity $e=0.87$. Candidate 17 has $r_{\rm peri}=10.89$ kpc, $r_{\rm apo}=43.37$ kpc, and $e=0.60$, while Candidate 41 has $r_{\rm peri}=27.71$ kpc, $r_{\rm apo}=94.53$ kpc, and $e=0.55$. These differences indicate that the independently fitted local tracks should not be interpreted as a single global orbit for the Sagittarius system.

Along their observed line stars, Candidate 9 predicts heliocentric distances from $18.90$ to $20.77$ kpc and radial velocities from $36.05$ to $118.02~\mathrm{km\,s^{-1}}$. Candidate 17 predicts distances from $15.02$ to $15.93$ kpc and radial velocities from $-139.45$ to $-132.53~\mathrm{km\,s^{-1}}$, while Candidate 41 predicts distances from $28.24$ to $28.97$ kpc and radial velocities from $-38.28$ to $16.85~\mathrm{km\,s^{-1}}$. These candidates do not have corresponding entries in the \textsc{Streamfinder} sample used for our known-stream comparison, so we cannot perform the same star-by-star radial-velocity test applied to the other known structures.
\FloatBarrier
\subsection{Gaia-8 (Candidates 10, 11, and 16)}
\label{sec:gaia8_known}

VM3-A candidates 10, 11, and 16 correspond to different portions of the known stream Gaia-8. Candidate 10 retains two of its three PSs, with $N_8=8$ and $4$, reducing its significance from $\sigma_{\mathrm{stream}}=16.80$ to 14.68. Candidate 11 retains both of its PSs, with $N_8=9$ and $7$, and its significance remains 16.56. Candidate 16 consists of a single PS with $N_8=9$ and a significance of 13.10.

\begin{figure*}[tbp]
\centering
\includegraphics[width=0.95\linewidth]{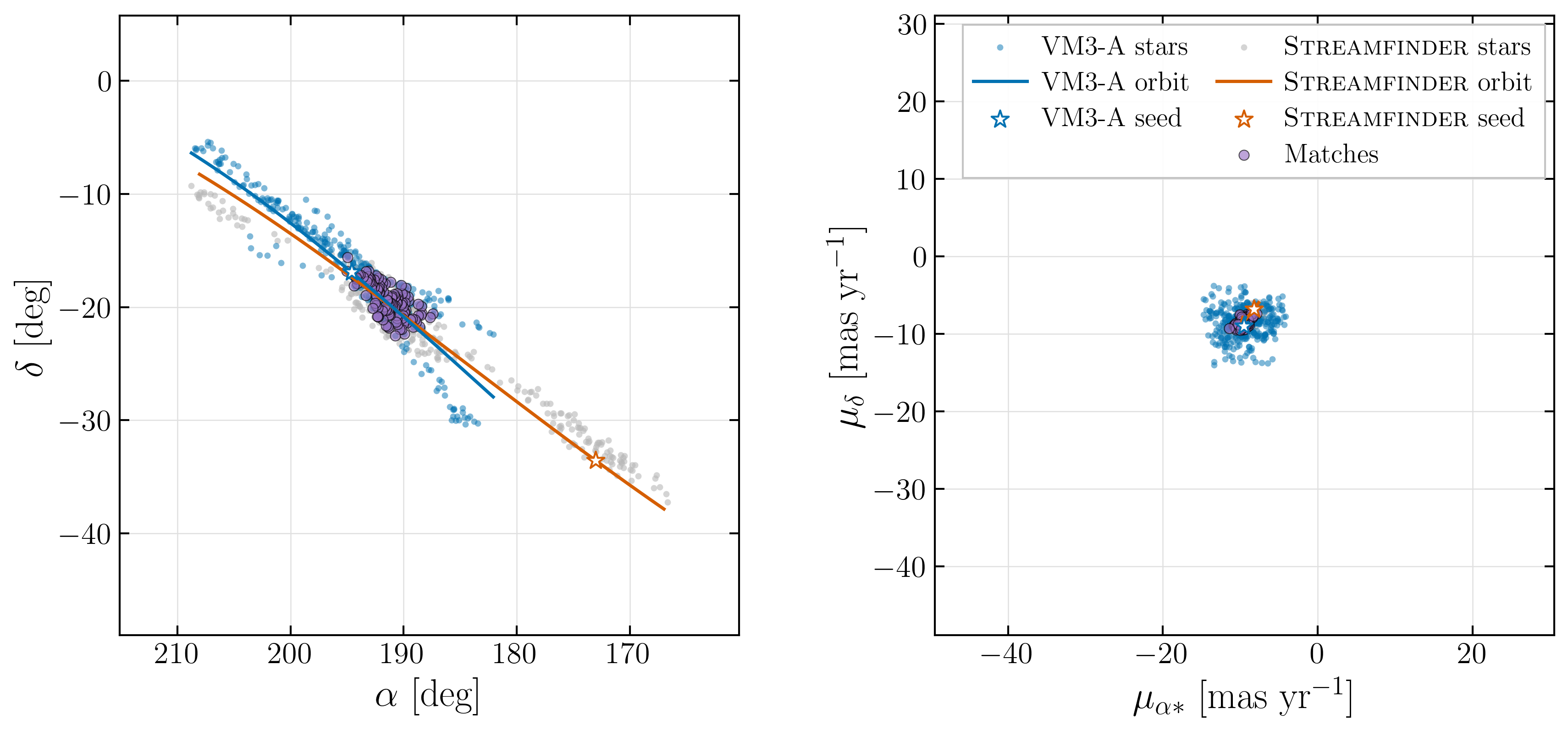}
\caption{\label{fig:gaia8_orbit_fits}Sky-position (left) and proper-motion (right) distributions and best-fit orbits for Gaia-8. The blue points show the combined VM3-A line-star selection from Candidates 10, 11, and 16, and the blue track shows the adopted combined VM3-A orbit. The gray points and orange track show the \textsc{Streamfinder} members and the orbit obtained by applying our fitting procedure to them. Purple points indicate matches between the VM and \textsc{Streamfinder} selections.}
\end{figure*}

The three candidates were initially fitted independently, producing $\chi^2_\nu=3.519$, $2.402$, and $2.891$ for Candidates 10, 11, and 16, respectively. Because they correspond to different portions of the same known structure, we also fit a single orbit to their combined line-star selection and adopt this combined solution for the Gaia-8 dynamical results presented below. The combined fit has $\chi^2_\nu=4.522$ and is bound and prograde in our adopted Milky Way potential, with $r_{\rm peri}=7.12$ kpc, $r_{\rm apo}=11.52$ kpc, eccentricity $e=0.24$, and $z_{\rm max}=11.28$ kpc. Although its normalized orbit score is higher than those of the three local fits, the combined solution provides a single continuous distance and radial-velocity track for Gaia-8. Figure~\ref{fig:gaia8_orbit_fits} compares the adopted combined VM3-A fit with the orbit obtained by applying our fitting procedure to the \textsc{Streamfinder} members.

We do not perform equivalent combined fits for Sagittarius, whose VM3-A candidates trace spatially separated portions of a much larger system, or for tentative groupings of new candidates, including Raritan and Candidates 13 and 47, whose identification as single continuous structures is less secure.

\begin{figure*}[tbp]
\centering
\includegraphics[width=0.95\linewidth]{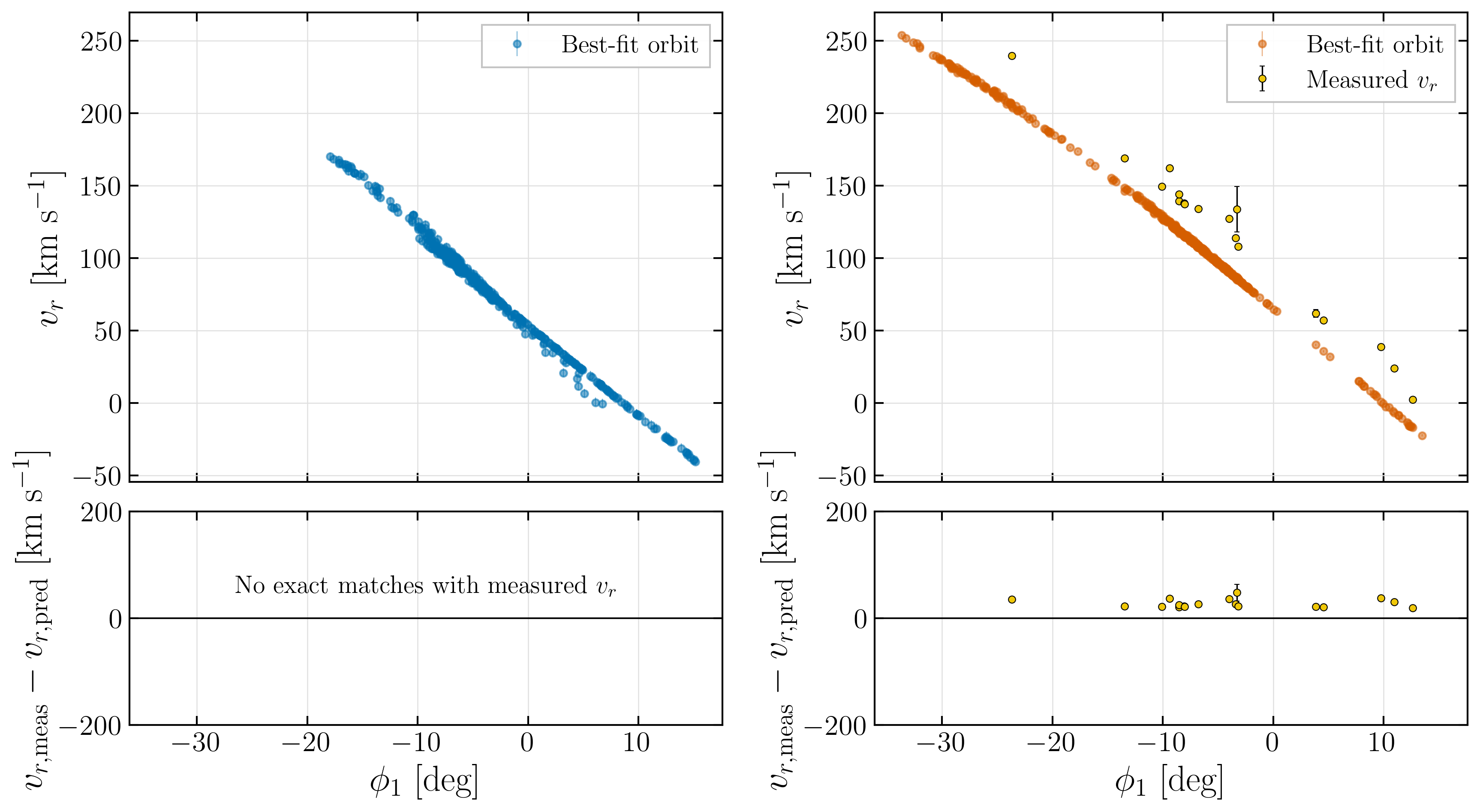}
\caption{\label{fig:gaia8_rv}Radial-velocity predictions for Gaia-8 as a function of the along-stream coordinate $\phi_1$. The left panel shows the predictions from the adopted combined VM3-A fit to Candidates 10, 11, and 16. Because none of the VM--\textsc{Streamfinder} matches has a measured radial velocity, no VM residuals are shown. The right panels show predictions and residuals obtained by applying our orbit-fitting procedure to all \textsc{Streamfinder} Gaia-8 members, with withheld radial-velocity measurements shown in yellow.}
\end{figure*}

The adopted combined VM3-A orbit predicts heliocentric distances from $6.76$ to $7.92$ kpc, close to the published \textsc{Streamfinder} distance of approximately $7$ kpc, and radial velocities from $-39.47$ to $170.58~\mathrm{km\,s^{-1}}$. We identify 46 matches between the VM and \textsc{Streamfinder} stellar selections, but none has a published radial-velocity measurement. Consequently, the measured \textsc{Streamfinder} radial velocities cannot be used to evaluate the VM predictions through a direct star-by-star comparison. Figure~\ref{fig:gaia8_rv} compares the radial-velocity predictions from the combined VM3-A fit and the fit to the \textsc{Streamfinder} members.

The orbit fitted to all 453 \textsc{Streamfinder} members has $\chi^2_\nu=0.819$ and predicts distances from $7.21$ to $8.05$ kpc and radial velocities from $-22.15$ to $253.96~\mathrm{km\,s^{-1}}$. Its predicted radial-velocity track follows the overall trend of the 18 published measurements, although it systematically underpredicts them by a median of approximately $24~\mathrm{km\,s^{-1}}$. The agreement of both the combined VM3-A fit and the \textsc{Streamfinder}-member fit with the published distance scale supports interpreting Candidates 10, 11, and 16 as portions of the same structure.

\FloatBarrier
\subsection{Gaia-9 (Candidate 45)}
\label{sec:gaia9_known}

\begin{figure*}[ht!]
\centering
\includegraphics[width=0.95\linewidth]{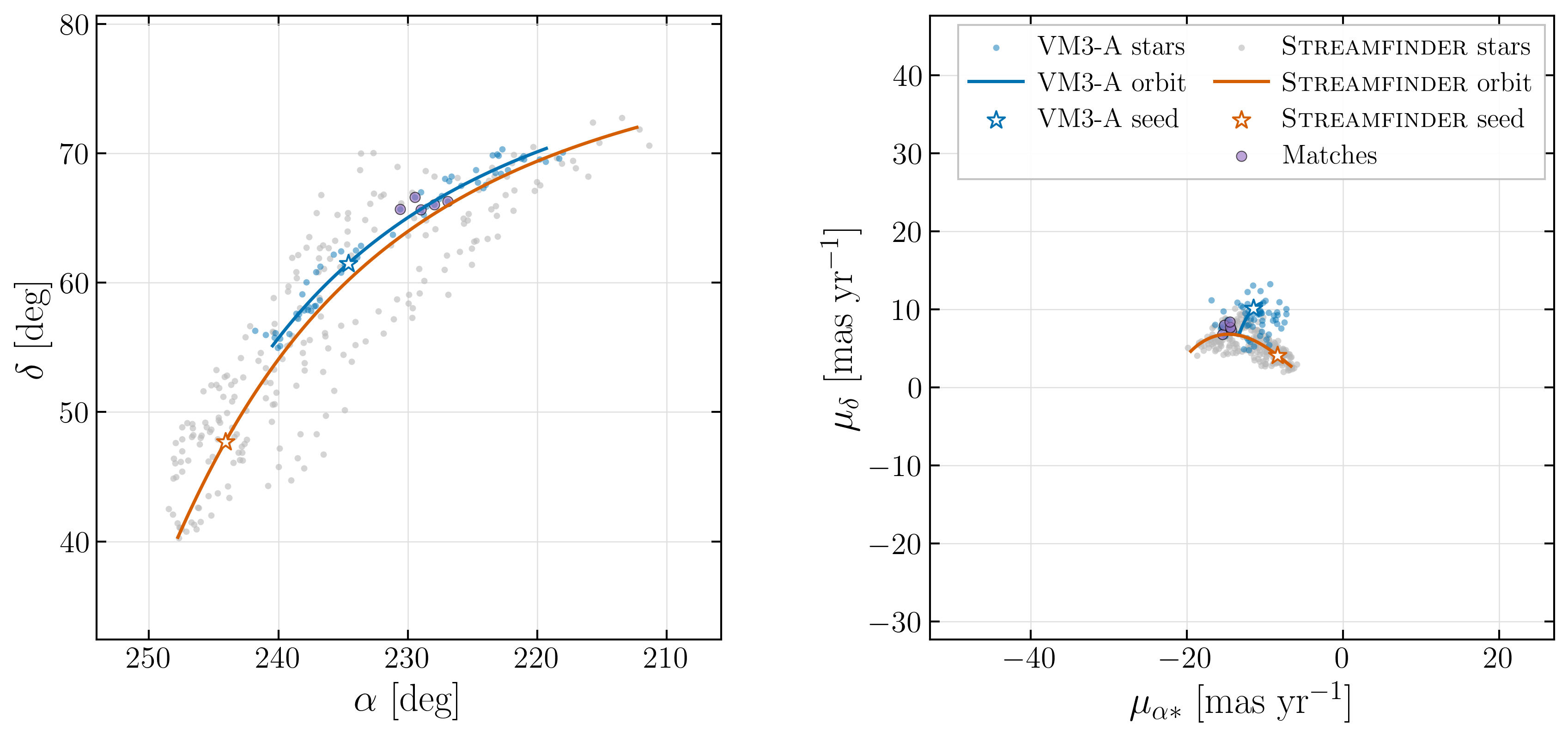}
\caption{\label{fig:gaia9_orbit_fits} VM and \textsc{Streamfinder} stars and best-fit orbits for Gaia-9 in sky position (left) and proper motion (right). Purple points indicate the five exact matches between the two stellar selections. The blue and orange tracks show the VM and \textsc{Streamfinder}-member orbit fits, respectively.}
\end{figure*}

VM3-A Candidate 45 corresponds to the previously known stream Gaia-9. It consists of a single PS with $N_8=2$, so its stream significance remains unchanged at $\sigma_{\mathrm{stream}}=9.57$. Its VM best-fit orbit has $\chi^2_\nu=2.169$ and follows the line stars in both sky position and proper motion, as shown in Figure~\ref{fig:gaia9_orbit_fits}.

The VM best-fit orbit is bound and prograde in our adopted Milky Way potential, with $r_{\rm peri}=5.47$ kpc, $r_{\rm apo}=137.83$ kpc, and eccentricity $e=0.92$. Along the VM3-A line stars, it predicts heliocentric distances from $6.81$ to $7.13$ kpc and radial velocities from $-177.88$ to $-45.00~\mathrm{km\,s^{-1}}$. The distance range overlaps the upper end of the published \textsc{Streamfinder} estimate of $3$--$7$ kpc, but the radial-velocity prediction differs substantially from the \textsc{Streamfinder} measurements.

\begin{figure}[ht!]
\centering
\includegraphics[width=0.95\linewidth]{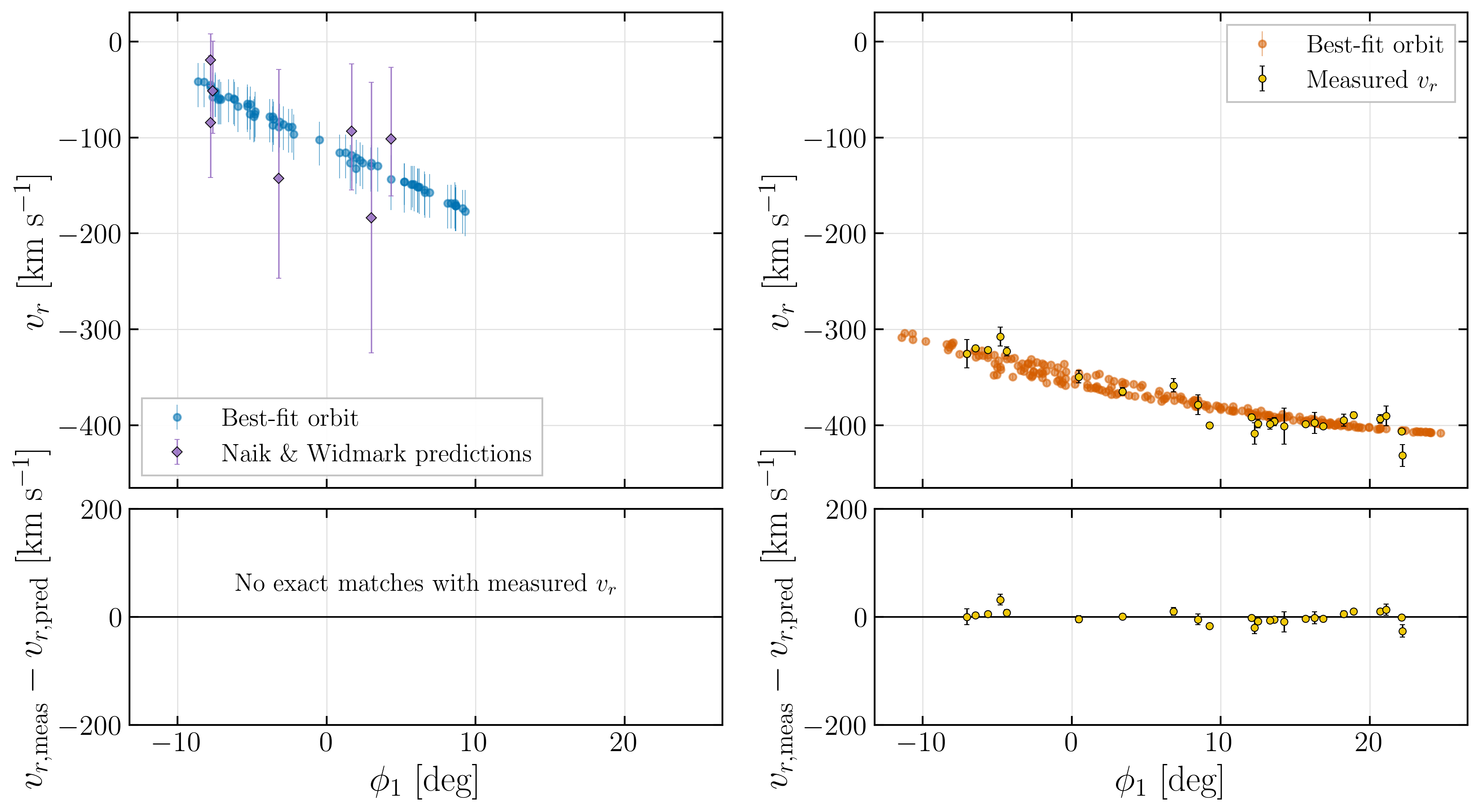}
\caption{\label{fig:gaia9_rv} Radial-velocity predictions for Gaia-9 as a function of the along-stream coordinate $\phi_1$. The left panels compare the VM best-fit orbit predictions with the data-driven predictions of \citet{Naik2024}. None of the exact VM--\textsc{Streamfinder} matches has a measured radial velocity, so no VM residuals are shown. The right panels show predictions and residuals from fitting an orbit to all \textsc{Streamfinder} Gaia-9 members, with withheld radial-velocity measurements shown in yellow.}
\end{figure}

We identify five exact matches between the VM and \textsc{Streamfinder} stellar selections, but none has a published radial-velocity measurement. The measured \textsc{Streamfinder} stars therefore cannot be used to calculate residuals from the VM prediction directly. As shown in Figure~\ref{fig:gaia9_rv}, the data-driven radial-velocity predictions of \citet{Naik2024} for eight VM3-A line stars are generally consistent with the VM3-A orbit prediction within their comparatively broad uncertainties. These independent predictions therefore favor substantially less negative radial velocities than those measured for the separate \textsc{Streamfinder} stars.

An orbit fitted to all 233 \textsc{Streamfinder} members has $\chi^2_\nu=0.854$ and predicts distances from $3.80$ to $6.77$ kpc and radial velocities from $-408.65$ to $-304.76~\mathrm{km\,s^{-1}}$. This track agrees closely with the 25 published \textsc{Streamfinder} radial velocities, which span approximately $-432$ to $-308~\mathrm{km\,s^{-1}}$. The residuals have a median of $-1.7~\mathrm{km\,s^{-1}}$ and an rms of $11.4~\mathrm{km\,s^{-1}}$, despite the measurements being withheld from the fit. The close agreement shows that the \textsc{Streamfinder} radial velocities are internally consistent with the orbit fitted to its stellar selection. However, because none of the measured \textsc{Streamfinder} stars matches a VM3-A line star, this comparison cannot determine whether the discrepancy arises from the VM3-A orbit or from differences between the stellar populations selected by the two methods.

\begin{figure*}[tbp]
\centering
\includegraphics[width=\textwidth]{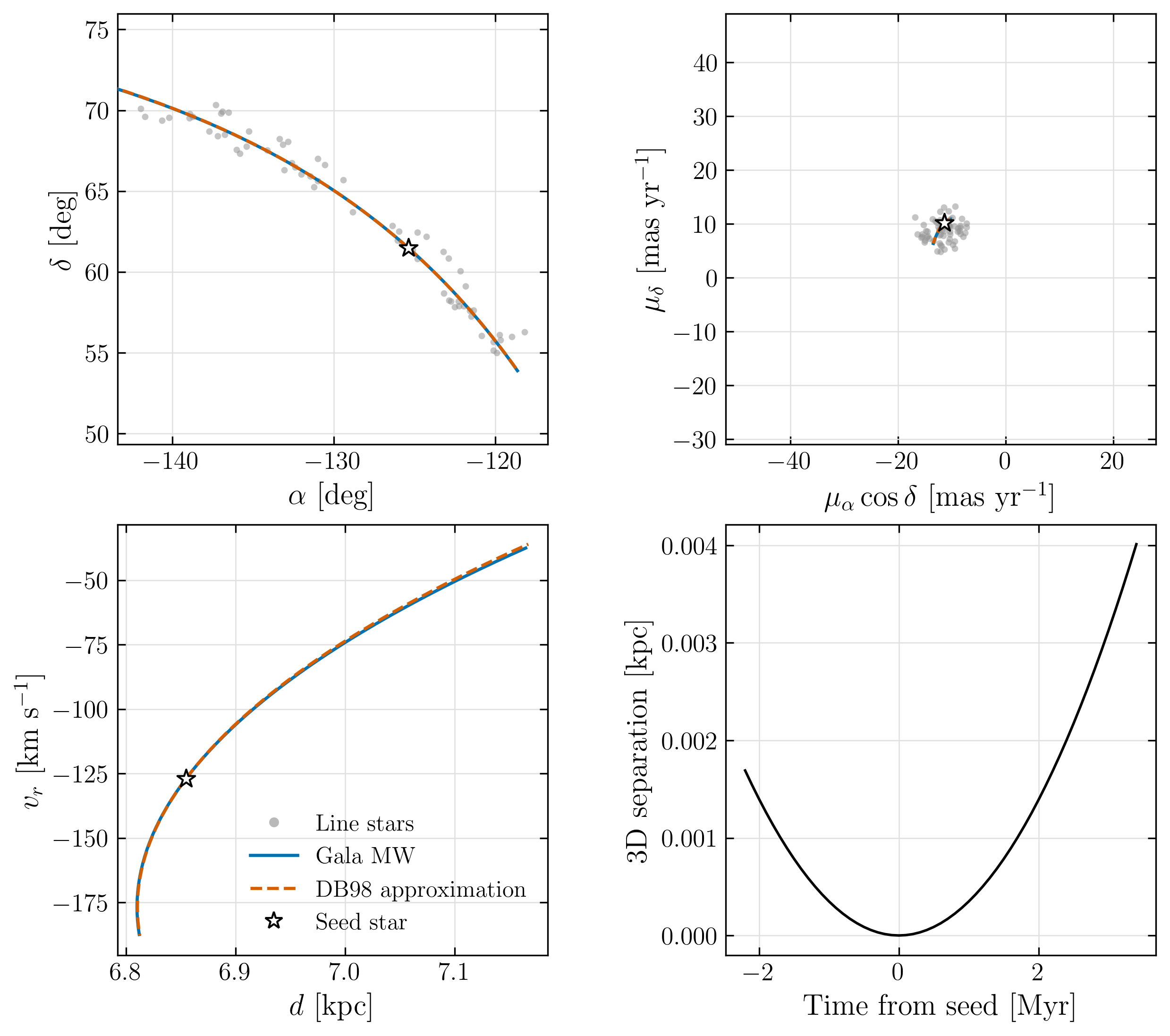}
\caption{\label{fig:stream45db98}The VM best-fit orbit for Gaia-9 integrated from identical initial conditions in the \textsc{Gala} MilkyWayPotential and the DB98 approximation to the potential adopted by \textsc{Streamfinder}. The bottom-right panel shows the separation between the two integrations as a function of time from the seed.}
\end{figure*}

We also test whether the discrepancy could result from the different Galactic potentials adopted by the two studies. We do not implement the exact GalPot potential used by \textsc{Streamfinder}, but instead construct an analytic approximation based on the Dehnen \& Binney model and parameters described by \citet{Dehnen1998}. We integrate the VM best-fit initial conditions in both this DB98 approximation and the \textsc{Gala} MilkyWayPotential using identical integration parameters. As shown in Figure~\ref{fig:stream45db98}, the resulting tracks differ only slightly. Within the limitations of this approximation, the difference between the two static Milky Way potentials therefore does not appear sufficient to explain the radial-velocity discrepancy.

\begin{figure}[tbp]
\centering
\includegraphics[width=0.5\linewidth]{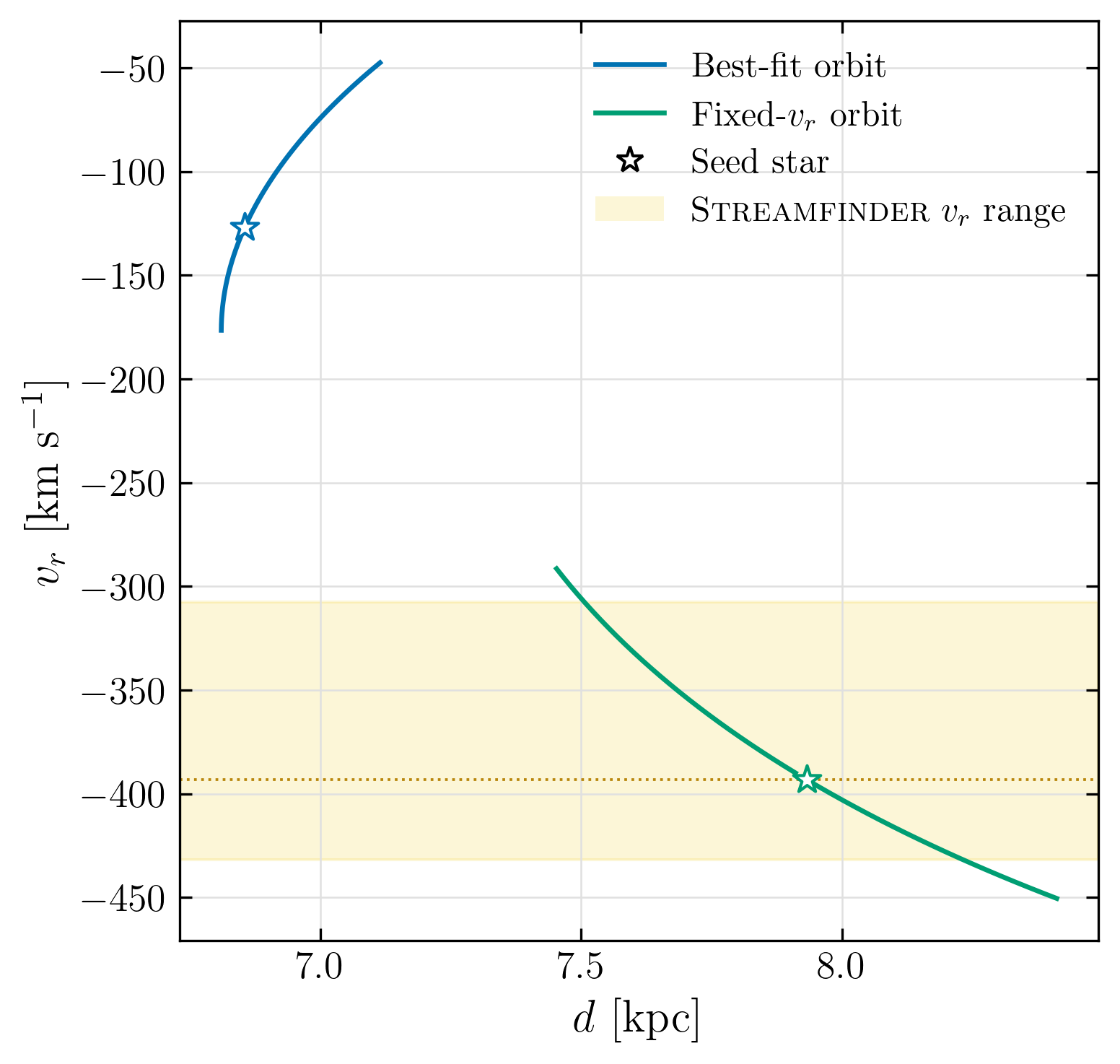}
\caption{\label{fig:stream45fixedvrtrack}Distance--radial-velocity tracks for the adopted Gaia-9 best-fit orbit and the restricted fit in which the seed radial velocity is fixed to the median of the \textsc{Streamfinder} measurements and only its distance is optimized. Stars mark the optimized initial conditions. The yellow band shows the range of the measured \textsc{Streamfinder} radial velocities.}
\end{figure}

\begin{figure*}[tbp]
\centering
\includegraphics[width=0.95\linewidth]{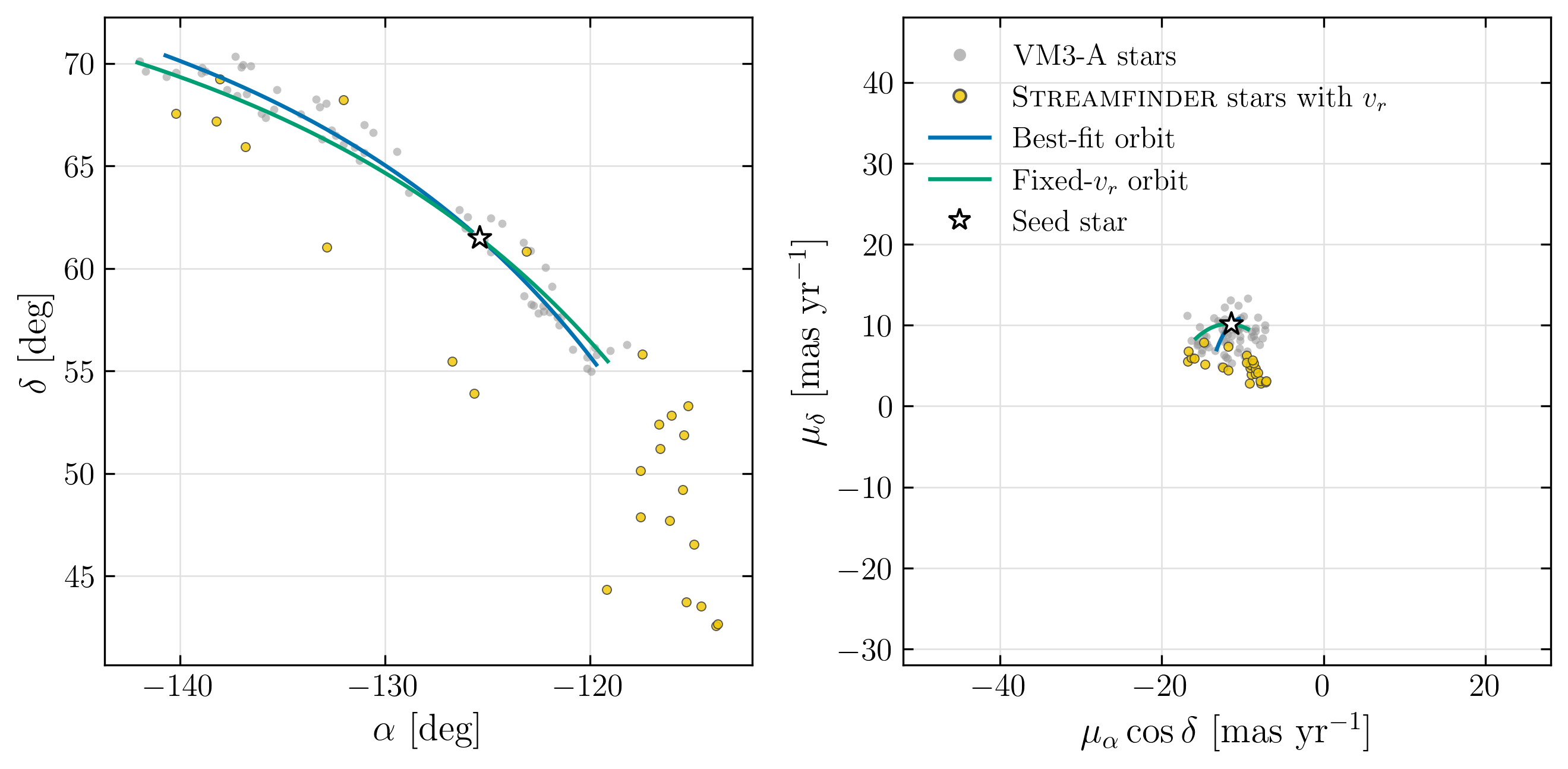}
\caption{\label{fig:stream45fixedvralignment}The adopted Gaia-9 best-fit orbit and the restricted fixed-$v_r$ orbit in sky position (left) and proper motion (right). Gray points show the VM3-A stars, while yellow points show the \textsc{Streamfinder} stars with measured radial velocities. The star marks the common seed star, whose measured sky position and proper motion are fixed in both optimizations.}
\end{figure*}

Finally, we test whether an orbit following the VM stellar selection can reproduce the \textsc{Streamfinder} radial-velocity scale. We repeat the optimization in the \textsc{Gala} MilkyWayPotential with the seed radial velocity fixed to the median of the \textsc{Streamfinder} measurements and vary only its distance. 
Figure~\ref{fig:stream45fixedvrtrack} compares the resulting distance--radial-velocity track with the adopted best-fit orbit, while Figure~\ref{fig:stream45fixedvralignment} shows both solutions in sky position and proper motion. 
Although the constrained orbit differs substantially from the adopted solution, its predicted distances do not overlap the $3$--$7$ kpc range reported by \textsc{Streamfinder}. We therefore do not find an orbit that simultaneously reproduces the VM3-A stellar selection, the \textsc{Streamfinder} radial velocities, and the published \textsc{Streamfinder} distance range under this restricted optimization.

\clearpage

\section{Orbit-Fit Initial Condition Contours}
\label{sec:orbitplots}

\begin{figure*}[ht!]
    \centering
    \begin{subfigure}{\textwidth}
        \centering
        \includegraphics[width=\linewidth]{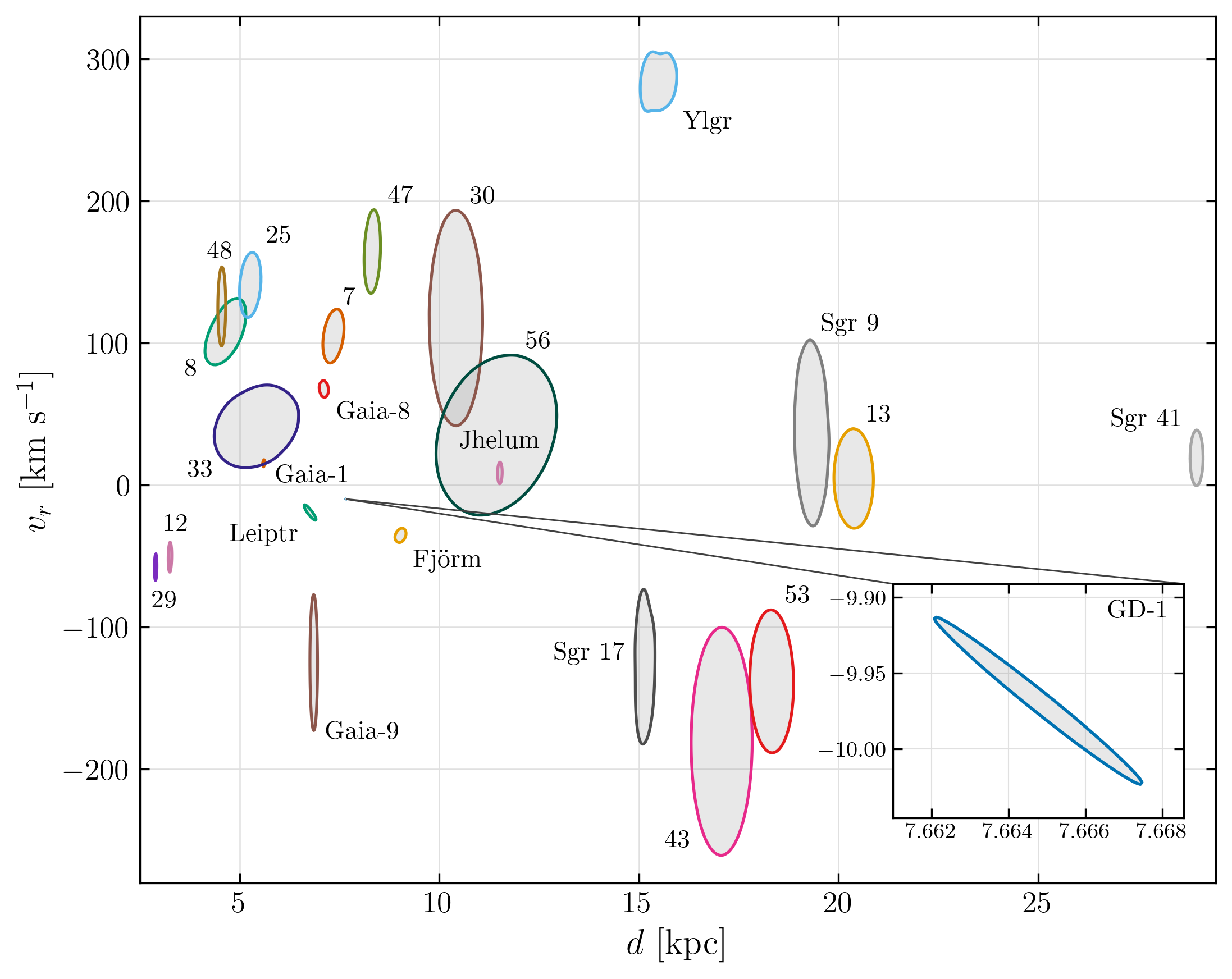}
    \end{subfigure}

    \caption{$1\sigma$ confidence regions in seed-star distance and radial velocity for the adopted orbit solutions. Contours are drawn at $\Delta\chi^2=2.3$, corresponding to a $1\sigma$ confidence region for a two-parameter fit. Candidates 10, 11, and 16 are represented by the combined Gaia-8 fit. Sagittarius is abbreviated Sgr.}
    \label{fig:allcontours}
\end{figure*}

Figure~\ref{fig:allcontours} shows the $1\sigma$ confidence regions in seed-star distance and radial velocity obtained from the grid scans described in Section~\ref{sec:orbit_uncertainties}. The sizes and orientations of the contours illustrate the variation in how strongly the two unobserved initial conditions are constrained by each candidate's sky position and proper-motion distribution.

\clearpage

\bibliographystyle{aa}
\bibliography{references}

\end{document}